\documentclass[
    aps,
    prd,
    reprint,
    showkeys,
    amsmath,
    amssymb,
    superscriptaddress,
    nofootinbib,
    nobibnotes,
    floatfix
]{revtex4-2}
\usepackage[T1]{fontenc}
\usepackage{lmodern}
\usepackage{microtype}
\usepackage[utf8]{inputenc}
\usepackage{graphicx}
\usepackage{bm}
\usepackage{mathrsfs}
\usepackage{silence}
\usepackage{hyperref}
\hypersetup{colorlinks=true,citecolor=blue,linkcolor=blue,urlcolor=blue}
\newcommand{\rt}{\widetilde\rho}
\newcommand{\pr}{\widetilde p_r}
\newcommand{\pt}{\widetilde p_t}
\newcommand{\dd}{\mathrm d}

\makeatletter
\let\auto@bib@innerbib\@empty
\let\write@bibliographystyle\relax
\let\@bibdataout@init\@empty
\let\@bibdataout@rev\@empty
\makeatother
\begin{document}
\title{On the physics of successive gravitational decouplings in general relativity}
\author{J. Andrade}
\email[Corresponding author: ]{julio.andrade@espoch.edu.ec}
\affiliation{Facultad de Ciencias, Escuela Superior Polit\'ecnica de Chimborazo (ESPOCH), Riobamba 060155, Ecuador}
\author{D. Santana}
\affiliation{Facultad de Ciencias, Escuela Superior Polit\'ecnica de Chimborazo (ESPOCH), Riobamba 060155, Ecuador}
\author{Sebastian S. Chicaiza-Medina}
\affiliation{Colegio de Ciencias e Ingenier\'ias, Universidad San Francisco de Quito USFQ, Quito, Ecuador}
\date{December 24, 2026}

\begin{abstract}
In this work we study static and spherically symmetric configurations obtained by successive extended gravitational decouplings. At each step we take the density of the additional source to be proportional to the total density of the preceding configuration and assume an affine equation of state for its radial pressure. We find that the mass function and the surface redshift are independent of the order in which the sources are introduced, whereas the radial pressure and the interior redshift generally depend on it. For equal radial slopes, a change in the order may lead to a violation of the dominant energy condition by one of the sources without modifying the geometry. When the physical acceptability conditions are imposed only on the effective matter, the range of compactness is independent of the number $N$ of additions. For the Tolman IV family, requiring each source to satisfy these conditions in every permutation yields a sharp upper bound on $2M/R$ which decreases from approximately $0.666450445$ for $N=2$ to a limiting value of approximately $0.632494039$ as $N\to\infty$. The tangential pressure of the last source restricts the compactness even when its contribution to the mass becomes arbitrarily small. Under these conditions, configurations with $N\geq2$ admit no circular null orbits. Such orbits may occur for a prescribed order or upon relaxing the monotonicity of the individual tangential pressures. We also show that the strict decrease need not persist upon optimization over a family of anisotropic seeds. Finally, the interaction currents describe an exchange of radial momentum without energy transfer in the common static frame.
\end{abstract}
\maketitle
\setlength{\abovedisplayskip}{5pt plus 2pt minus 2pt}
\setlength{\belowdisplayskip}{5pt plus 2pt minus 2pt}
\setlength{\belowdisplayshortskip}{4pt plus 2pt minus 1pt}
\setlength{\jot}{2pt}
\setlength{\textfloatsep}{10pt plus 2pt minus 2pt}
\setlength{\dbltextfloatsep}{10pt plus 2pt minus 2pt}

\section{Introduction}
Relativistic compact objects provide a means of studying matter under extreme physical conditions. Neutron stars are of particular interest for the study of matter at densities above nuclear saturation~\cite{LattimerPrakash2004,LattimerPrakash2001}. At these densities, the composition of the core and the occurrence of phase transitions remain open questions~\cite{Chamel2013}. Measurements of stellar masses and radii constrain the equation of state~\cite{Demorest2010,Riley2021}. Let $M$ and $R$ denote the gravitational mass and areal radius of a star, respectively. We use geometrized units ($G=c=1$) and are interested in what these two quantities can tell us about the matter distribution.

Let us consider a static, spherically symmetric star surrounded by vacuum. Its exterior geometry is determined by $M$, whereas the interior solution of Einstein's field equations must account for the distribution of both density and pressure. A simple example is the Schwarzschild interior solution~\cite{Schwarzschild1916}. Although the density is constant, the pressure decreases from its central value to zero at the surface. For a compressible fluid, one may prescribe an equation of state and integrate the equations of hydrostatic equilibrium~\cite{OV1939}. Alternatively, following Tolman~\cite{Tolman1939}, one may impose a relation between the metric potentials and determine the matter variables from the field equations.

The latter procedure has led to several methods for generating exact solutions~\cite{Lake2003,HerreraOspino2008}. However, obtaining an exact solution does not ensure that it can describe the interior of a compact object. Of the 127 candidate perfect-fluid solutions examined by Delgaty and Lake~\cite{DelgatyLake1998}, only 16 satisfied all their tests. The physical analysis becomes more involved when the radial and tangential pressures are allowed to differ~\cite{Suarez2023}.

Local anisotropy may arise from magnetic fields~\cite{PerezMartinez2010,Bordbar2022,Yazadjiev2012}, phase transitions~\cite{Nelmes2012} or stresses in solid regions of the star~\cite{Ruderman1972,HerreraSantos1997}. An initially isotropic fluid may also develop anisotropy as it departs from equilibrium~\cite{Herrera2020}. At areal radius $r$, let $\pr$ and $\pt$ denote the total radial and tangential pressures. The anisotropic term in the equation of hydrostatic equilibrium is $2(\pt-\pr)/r$. For $\pt>\pr$ this term acts outwards and reduces the magnitude of the radial pressure gradient needed to balance gravity. For $\pt<\pr$ it acts inwards. This difference affects the compactness and surface redshift that a given matter distribution can sustain~\cite{BowersLiang1974,DevGleiser2002,HerreraBarreto2013}.

Regularity requires $\pt(0)=\pr(0)$. At the surface, however, matching to the Schwarzschild exterior without a thin shell requires $\pr(R)=0$, while $\pt(R)$ may remain finite and nonzero. This distinction is particularly relevant when several sources contribute to the pressure. The matching conditions constrain the total radial pressure. They do not determine how the tangential stress at the surface is shared among the sources.

Several constituents may participate in stellar equilibrium~\cite{AnderssonComer2021}. Examples include neutron stars containing dark matter~\cite{Leung2011,Maurya2026} and mixed fermion--boson stars~\cite{Valdez2013}. Entrainment can misalign the momenta and currents of superfluid constituents~\cite{RauWasserman2020}, while magnetic stresses couple the motion of charged and neutral components~\cite{Mendell1998}. Phase conversion at an interface can also affect stellar pulsations~\cite{Pereira2018}. In models supported by fields, the matter content is specified differently. For instance, Chicaiza-Medina and Degollado~\cite{ChicaizaMedina2026} studied families of Hayward boson stars by varying the charge parameter and the central value of the complex scalar field.

Let us consider, for instance, a distribution of perfect fluids having the same four-velocity. In this case the resulting fluid is also perfect~\cite{Letelier1980}, irrespective of the number of constituents. In what follows we allow each source to be anisotropic. Although the contributions to the energy--momentum tensor add linearly, the field equations for the metric potentials are nonlinear. Moreover, given the density and the radial and tangential pressures throughout the star, how much of each of these quantities can we attribute to a particular source?

To address this question we employ gravitational decoupling (GD). Starting from a known interior solution, we introduce the sources successively and determine, at each step, the changes in the metric potentials and in the matter distribution. Here GD should not be confused with the dynamical decoupling of self-gravitating cloud cores from turbulent flows in star formation~\cite{KetoField2005}.

Minimal geometric deformation (MGD) originated in braneworld models~\cite{Ovalle2008,MGDReview2017,OvalleCasadio2020}. In this approach only the radial metric component is deformed. This restriction has consequences for the choice of the additional source. For instance, Santana et al.~\cite{SantanaQuark2026} showed that, if the material variables of a regular neutral seed are kept fixed, a purely radial deformation cannot generate a nontrivial electric field as the sole additional source.

The complexity factor introduced by Herrera~\cite{HerreraComplexity2018} relates the density gradient to the anisotropy of the pressures. Casadio et al.~\cite{CasadioComplexity2019} used MGD to study isotropization and to construct anisotropic extensions of Tolman IV with unchanged or vanishing complexity. Andrade and Contreras~\cite{AndradeContreras2021} constructed stellar models from different seed solutions by prescribing a complexity factor of the Tolman IV type. Siza et al.~\cite{SizaEtAl2024} used a complexity factor of the Wyman IIa type to obtain an anisotropic extension of the Kohler--Chao--Tikekar solution.

It is also possible to keep the radial metric component fixed and deform only the temporal one. In Ref.~\cite{AndradeTGD2022}, this procedure, called temporal geometric deformation (TGD), was used to obtain isotropic and anisotropic stellar solutions by imposing a vanishing complexity factor. Since the radial metric component fixes the mass enclosed within a sphere of radius $r$, the density profile remains unchanged, although the pressures can change.

Extended gravitational decoupling (EGD) deforms both metric potentials~\cite{CasadioOvalle2015,Ovalle2019}. Contreras and Stuchlik~\cite{ContrerasStuchlik2022} developed a protocol to construct solutions with vanishing complexity through EGD, using the Tolman IV and Tolman VII solutions as isotropic seeds. Le\'on and Las Heras~\cite{LeonLasHeras2023} examined the restrictions that regularity at the center imposes on these deformations when the complexity factor is kept fixed. The temporal deformation changes the force balance of the original matter, allowing individual tensors to have nonzero divergences while their sum remains conserved. In the successive deformations considered here, the mass changes at each step. We shall see, however, that interchanging two steps can change the interior redshift while leaving the final mass profile unaltered.

In $2+1$ dimensions, Contreras et al.~\cite{ContrerasBTZ2019} obtained anisotropic interior solutions for a BTZ vacuum through MGD. Contreras and Bargue\~no~\cite{ContrerasEGD2019} studied EGD for two circularly symmetric sources in $2+1$ dimensions, while Estrada and Prado~\cite{EstradaPrado2019} extended GD to higher dimensions. For stellar interiors in four dimensions, GD has been used to construct anisotropic solutions~\cite{Ovalle2018,MoralesTello2018,Gabbanelli2018} and charged spheres~\cite{MoralesCharged2018,MauryaCharged2021,NaseerEGD2026}. The effects of the deformation on the mass profile and the regularity of the anisotropy were examined in Refs.~\cite{Arias2020,Abellan2020}, while both metric potentials were deformed in Refs.~\cite{Sharif2020,MauryaCGD2020}. Applications to particular matter models include polytropes~\cite{Santana2022}, extensions of the Einstein static universe~\cite{AndradeSantana2022}, dark stars~\cite{TelloOrtiz2020}, superfluid stars on fluid branes~\cite{daRocha2021} and configurations with prescribed equations of state~\cite{NaseerMGD2026}. Pradhan et al.~\cite{Pradhan2026} studied parameter restrictions for a family of minimally deformed seeds. For a Tolman IV temporal potential, Santana et al.~\cite{SantanaPulsations2026} considered an affine radial equation of state for the total matter and studied radial pulsations. Here we impose an affine relation on each added source. The rational profiles of Tolman IV allow us to test the resulting inequalities throughout the star.

GD has also been applied to Schwarzschild and hairy black holes~\cite{OvalleBH2018,OvalleHair2021}, rotating spacetimes~\cite{ContrerasRotating2021} and wormholes~\cite{ContrerasInverse2018}. Examples include Einstein--Klein--Gordon black holes in $2+1$ dimensions~\cite{AriasKG2022} and charged black holes satisfying a nonlocal equation of state~\cite{TelloCharged2024}. In a dynamical setting, the generalized Vaidya solution of Vertogradov and Misyura~\cite{VertogradovVaidya2022} contains three sources, namely null dust, a null perfect fluid and an additional field. For a Schwarzschild seed, the same radial deformation can give rise to a black hole or a wormhole branch as the coupling varies~\cite{TelloBranches2026}.

For hairy black holes, thermodynamic studies have considered rotation~\cite{Mahapatra2023}, phase transitions in anti-de Sitter spacetime~\cite{AbbasAdS2024} and the energy cost of erasing information at the horizon~\cite{AndradeLandauer2026}. Gul et al.~\cite{GulEGD2026} studied particle motion and thermodynamics in a charged-like geometry obtained by EGD. Other studies have addressed quasinormal modes and greybody bounds~\cite{YangQNM2023}, black hole images~\cite{LiangImages2024} and strong gravitational lensing~\cite{MustafaLensing2024}. Of particular interest here is the relation between light rings and wave absorption studied by Ribeiro et al.~\cite{RibeiroRings2025}.

Beyond these stellar and black hole models, applications of GD include Dirac stars on fluid branes~\cite{daRochaDirac2020} and acoustic analogues of hairy black holes in a de Laval nozzle~\cite{CasadioAerodynamics2024}. Casadio et al.~\cite{CasadioQuantum2025} have also studied quantum corrections to the effective density and pressures of anisotropic configurations obtained from Tolman IV. The method is not restricted to general relativity and has been considered in $f(\mathscr{R})$~\cite{SharifAslam2021}, $f(\mathscr{R},T)$~\cite{MauryaModified2022,SharifNaseer2023}, $f(\mathcal{G},T)$~\cite{HassanSharif2023}, five-dimensional Einstein--Gauss--Bonnet~\cite{MauryaGaussBonnet2021} and Rastall gravity~\cite{MauryaTelloRastall2020}. In the latter case, Tolman IV was also employed as the seed. Here $\mathscr{R}$ denotes the Ricci scalar, $\mathcal{G}$ the Gauss--Bonnet invariant and $T$ the trace of the matter energy--momentum tensor.

Returning to the interaction between the sources in EGD, studies of energy exchange include a polytrope coupled to a generic source~\cite{Ovalle2022}, Tolman VII~\cite{Contreras2022} and extensions of the Einstein universe~\cite{AndradeSantana2022,AndradeEtAl2025,AndradeEtAl2026}. Other studies have examined the effect of gravitational cracking on this exchange~\cite{ChicaizaCracking2025} and the interaction of stellar matter with a dark matter component described by an Einasto spike profile~\cite{MauryaSpike2025}. The exchange is characterized by the divergence of each tensor~\cite{Berkimbayev2026}. We project it onto the common static frame to distinguish radial momentum exchange from local energy transfer.

The extension of MGD to several gravitational sources was discussed in Refs.~\cite{Ovalle2017,Ovalle2018,LasHeras2018}. For the Durgapal--Fuloria solution, Gabbanelli, Rinc\'on and Rubio~\cite{Gabbanelli2018} showed that reversing the order of two anisotropic deformations can lead to different physically acceptable configurations. Las Heras and Le\'on~\cite{LasHeras2021} studied consecutive temporal and spatial deformations and examined their dependence on the order of application. A two-step construction was also applied to the Heintzmann IIa solution~\cite{Andrade2022Heintzmann}. The composition of transformations has been studied for perfect-fluid spheres~\cite{Boonserm2005}. More recently, Giusti~\cite{Giusti2026} examined the algebraic structure of geometric deformations and characterized them as a groupoid of partial transformations within a class of static spherical geometries.

In this work we use the extended geometric deformation to study the restrictions on stellar equilibrium that arise when the decoupling is applied successively. In particular, we distinguish the admissibility of the effective matter distribution from that of the individual sources. Even when two orders yield the same final geometry, the stresses assigned to the individual sources need not satisfy the same acceptability conditions. 

Classical bounds on compactness $u=2M/R$ and surface redshift constrain the total matter distribution~\cite{Buchdahl1959,Ivanov2002,Andreasson2008,KarageorgisStalker2008}. We investigate how these bounds change when the physical acceptability conditions are imposed on each source separately, and how the maximum compactness depends on the number and order of the additions.

We denote the number of additions to the seed by $N$. In our construction the density assigned to each source depends on the matter already present. A physical prescription may select a particular order. We call a list \emph{simultaneously admissible} if the seed and every added sector satisfy the static conditions in every permutation. We show that the distinction between a prescribed order and simultaneous admissibility can decide whether a star with $R<3M$ is allowed.

Examples of ultracompact configurations obtained by MGD include the anisotropic Schwarzschild star of Ovalle, Posada and Stuchl\'ik~\cite{OvalleUltra2019} and the models with polynomial complexity of Carrasco-Hidalgo and Contreras~\cite{CarrascoUltra2021}. For a Schwarzschild exterior, the stellar surface coincides with the photon sphere at $u=2/3$. The existence of interior circular null orbits also depends on the pressure profile~\cite{Cardoso2014,Cunha2017,Hod2018}. We therefore examine whether the conditions imposed on the individual sources allow circular null orbits inside the matter distribution, and whether requiring the total tangential pressure to decrease has the same optical consequences as imposing this condition on each source.

The paper is organized as follows. Sections~\ref{sec:egd-framework}--\ref{sec:order} present the field equations, the extension of Tolman IV by two sources and the generalization to $N$ successive additions, including matching and interaction currents. Sections~\ref{sec:main-merge}--\ref{sec:optical} examine the compactness bounds, their asymptotic limit and the optical properties of the resulting configurations. In Sec.~\ref{sec:seed-dependence} we study the dependence on the seed. Sections~\ref{sec:physical-discussion} and~\ref{sec:conclusions} contain the physical discussion and conclusions, respectively.

Appendix~\ref{ap:surface-optical} gives the surface inequalities and optical tests. Appendices~\ref{ap:finite} and~\ref{ap:uniform} establish the finite-sequence bounds and their asymptotic limit, respectively. Appendix~\ref{ap:seeds} extends the analysis to general seeds. The algebraic and interval methods~\cite{BasuPollackRoy2006,Farouki2012,Moore2009} are described in Appendix~\ref{app:methods}. Appendices~\ref{ap:main-derivations} and~\ref{ap:additional-details} contain the remaining derivations and material tests. Appendix~\ref{ap:figure-inputs} provides the parameters used to reproduce the figures. The connectedness of the admissible parameter sets is not addressed here~\cite{Hardt1980}.

\section{Einstein field equations and extended gravitational decoupling}
\label{sec:egd-framework}
\subsection{Static spherical configurations}
We adopt geometrized units $G=c=1$ and set $k^2=8\pi$. Denoting the Einstein tensor by $G_{\mu\nu}$ and the total energy--momentum tensor by $\widetilde T_{\mu\nu}$, we write $G_{\mu\nu}=k^2\widetilde T_{\mu\nu}$. With signature $(+,-,-,-)$ and areal radius $r$, the static metric is
\begin{equation}
\dd s^2=e^{\nu(r)}\dd t^2-e^{\lambda(r)}\dd r^2-r^2\dd\Omega^2,
\label{eq:generic-metric}
\end{equation}
where $\dd\Omega^2$ is the unit two-sphere metric. Let $\rt$ be the total energy density. In the static frame with four-velocity $U^\mu=e^{-\nu/2}\delta^\mu_t$ the total stress tensor is
\begin{equation}
\widetilde T^\mu{}_\nu=\operatorname{diag}(\rt,-\pr,-\pt,-\pt).
\end{equation}
Primes denote derivatives with respect to $r$. The independent field equations are
\begin{align}
k^2\rt&=\frac{1}{r^2}+e^{-\lambda}
 \left(\frac{\lambda'}{r}-\frac{1}{r^2}\right),\label{eq:densitymaster}\\
k^2\pr&=-\frac{1}{r^2}+e^{-\lambda}
 \left(\frac{\nu'}{r}+\frac{1}{r^2}\right),\label{eq:egd-radial-master}\\
k^2\pt&=\frac{e^{-\lambda}}{4}\left[
2\nu''+\nu'^2-\lambda'\nu'+\frac{2}{r}(\nu'-\lambda')\right].
\label{eq:egd-angular-master}
\end{align}
Introducing the Misner--Sharp mass~\cite{MisnerSharp1964,Hayward1996} through $e^{-\lambda}=1-2m(r)/r$, we obtain
\begin{align}
m'(r)&=4\pi r^2\rt,\label{eq:egd-massmaster}\\
\nu'&=\frac{2(m+4\pi r^3\pr)}{r(r-2m)}.
\label{eq:egd-lapsemaster}
\end{align}
Thus density fixes $m$ through $m(0)=0$, while radial pressure also contributes to the temporal potential.

Radial conservation gives the anisotropic Tolman--Oppenheimer--Volkoff equation~\cite{OV1939,BowersLiang1974,HerreraSantos1997},
\begin{equation}
\pr'=-\frac{(\rt+\pr)(m+4\pi r^3\pr)}{r(r-2m)}
+\frac{2(\pt-\pr)}{r}.
\end{equation}
Solving for the tangential pressure gives
\begin{equation}
\pt=\pr+\frac{r}{2}\pr'+\frac{r\nu'}4(\rt+\pr).
\label{eq:egd-angular-bianchi}
\end{equation}
This recovers Eq.~\eqref{eq:egd-angular-master} when the first two field equations hold. Five profiles and three independent equations leave two conditions to be specified~\cite{Lake2003,HerreraOspino2008}.

\subsection{Exact splitting of the field equations}
Let $\xi$ and $\mu$ be the temporal and radial potentials of a seed with mixed tensor $T^\mu{}_\nu=\mathrm{diag}(\rho,-p_r,-p_t,-p_t)$. EGD~\cite{CasadioOvalle2015,Ovalle2019} holds these components fixed. With coupling $\alpha$ and additional tensor $\theta^\mu{}_\nu$, the added stresses are $\alpha\theta^\mu{}_\nu=\mathrm{diag}(\rho_\theta,-p_{r\theta},-p_{t\theta},-p_{t\theta})$. We denote the temporal and radial deformations by $g(r)$ and $f(r)$, respectively, so that
\begin{align}
\nu&=\xi+\alpha g,\nonumber\\
e^{-\lambda}&=e^{-\mu}+\alpha f.
\label{eq:egd-map}
\end{align}
Subtracting the seed equations for coupling $\alpha\ne0$ gives~\cite{Sharif2020,MauryaCGD2020,MauryaCharged2021,NaseerEGD2026}
\begin{align}
k^2\theta^0{}_0&=-\frac{f}{r^2}-\frac{f'}{r},\label{eq:egd-Srho}\\
k^2\theta^1{}_1&=-f\left(\frac{1}{r^2}+\frac{\nu'}{r}\right)
-\frac{e^{-\mu}g'}{r},\label{eq:egd-Spr}\\
k^2\theta^2{}_2&=-\frac{f}{4}\left(2\nu''+\nu'^2+\frac{2\nu'}{r}\right)
\nonumber\\
&\quad-\frac{f'}{4}\left(\nu'+\frac{2}{r}\right)
\nonumber\\
&\quad-\frac{e^{-\mu}}{4}\left[2g''+\alpha g'^2
\right.\nonumber\\
&\qquad\left.+\left(2\xi'-\mu'+\frac{2}{r}\right)g'\right].
\label{eq:egd-Spt}
\end{align}
These exact equations retain the quadratic term in $g'$ and the full $\nu'$ multiplying $f$ and $f'$. For $g'=0$ a constant rescaling of time recovers MGD~\cite{Ovalle2017,Ovalle2018,MoralesTello2018}. The density then fixes $f$ by regularity and Eq.~\eqref{eq:egd-Spr} fixes the radial pressure. EGD allows an independent radial equation of state~\cite{MauryaCGD2020,MauryaCharged2021,Santana2022,NaseerMGD2026}.

\subsection{Conservation in the deformed geometry}
Let $\nabla_\mu$ denote the covariant derivative of the final metric and $\delta^r_\nu$ the radial component of the Kronecker delta. Changing the metric replaces $\xi'$ by $\nu'$ in the radial balance of the seed. Conservation of the sum then gives
\begin{align}
\nabla_\mu T^\mu{}_\nu
&=-\frac{\alpha g'}{2}(\rho+p_r)\delta^r_\nu,\label{eq:egd-Qb}\\
\alpha\nabla_\mu\theta^\mu{}_\nu
&=\frac{\alpha g'}{2}(\rho+p_r)\delta^r_\nu.
\label{eq:egd-QS}
\end{align}
The radial deformation does not contribute to the divergence~\cite{Ovalle2019,Ovalle2022,Contreras2022,AndradeEtAl2025}. For $\rho+p_r>0$ and $\alpha\ne0$, the sources are separately conserved if and only if $g'=0$.

Note that both currents have vanishing projection along $U^\nu$. The outward force density on the seed, measured in the static orthonormal frame, is $e^{-\lambda/2}\alpha g'(\rho+p_r)/2$. Thus the interaction transfers radial momentum while the local comoving energy transfer vanishes.

\subsection{Reconstruction from the density and radial pressure}
For a regular center, Eq.~\eqref{eq:egd-Srho} integrates to
\begin{equation}
\alpha f(r)=-\frac{k^2}{r}\int_0^r \rho_\theta(q)q^2\dd q.
\label{eq:egd-reconstruct-F}
\end{equation}
Once $p_{r\theta}$ is specified, Eq.~\eqref{eq:egd-radial-master} gives
\begin{equation}
\alpha g'=\frac{e^\lambda[1+k^2r^2(p_r+p_{r\theta})]-1}{r}-\xi'.
\label{eq:egd-reconstruct-H}
\end{equation}
Matching fixes the time normalization. Equation~\eqref{eq:egd-Spt} or the difference of Eq.~\eqref{eq:egd-angular-bianchi} between stages gives $p_{t\theta}$.

Let $\eta$ denote the ratio of the added density to the seed density and $w$ the slope of the radial equation of state (EOS) of the added source. We impose
\begin{align}
\rho_\theta&=\eta\rho,\nonumber\\
p_{r\theta}&=w[\rho_\theta(r)-\rho_\theta(R)].
\label{eq:egd-closure}
\end{align}
Let $m_0$ denote the seed mass function, so that $e^{-\mu}=1-2m_0/r$. The density ratio $\eta$ and radial slope $w$ fix the physical increments independently of the normalization of $\alpha$. Thus
\begin{align}
e^{-\lambda}&=1+(1+\eta)(e^{-\mu}-1),\nonumber\\
m&=(1+\eta)m_0,\nonumber\\
\pr&=p_r+\eta w[\rho(r)-\rho(R)].
\label{eq:egd-one-step}
\end{align}
For smooth profiles, regularity at the center requires $f=\mathcal O(r^2)$ and $g'=\mathcal O(r)$. At the other end of the distribution, the subtraction of the surface density in the radial equation of state gives $p_{r\theta}(R)=0$ even if the density there is finite and nonzero. Each new step uses the preceding total density.

\section{Anisotropic extension of the Tolman IV solution with two additional sources}\label{sec:three-source}
\subsection{Metric, sources, and seed}
Let us start with the Tolman IV perfect fluid, $p_r=p_t=p$, and add two sources in succession. We denote the second source by $\psi^\mu{}_\nu$ and its coupling by $\beta$. The total energy-momentum tensor is
\begin{equation}
\widetilde T^\mu{}_\nu=T^\mu{}_\nu+\alpha\theta^\mu{}_\nu+\beta\psi^\mu{}_\nu.
\end{equation}
The second source contributes $\rho_\psi=\beta\psi^0{}_0$, $p_{r\psi}=-\beta\psi^1{}_1$ and $p_{t\psi}=-\beta\psi^2{}_2$. The subscripts 1 and 2 on $f$ and $g$ indicate successive deformations. We obtain
\begin{align}
\nu&=\xi+\alpha g_1+\beta g_2,\nonumber\\
e^{-\lambda}&=e^{-\mu}+\alpha f_1+\beta f_2.
\end{align}
With length scales $A,C$ and time normalization $B$, the Tolman IV solution reads
\begin{align}
e^\xi&=B^2(1+r^2/A^2),\\
e^{-\mu}&=\frac{(C^2-r^2)(A^2+r^2)}{C^2(A^2+2r^2)},\label{eq:seedmetric}\\
k^2\rho&=\frac{3A^4+A^2(3C^2+7r^2)+2r^2(C^2+3r^2)}{C^2(A^2+2r^2)^2},\\
k^2p&=\frac{C^2-A^2-3r^2}{C^2(A^2+2r^2)}.
\end{align}
The seed is isotropic. A common boundary $p(R)=0$ fixes $C^2=A^2+3R^2$. Its surface density $\rho_s=\rho(R)$ is nonzero.

\subsection{Density mimic constraints and radial equations of state}
Let $m_0(r)$ be the mass enclosed within a sphere of areal radius $r$ in the Tolman IV solution. From Eq.~\eqref{eq:seedmetric}, with $C^2=A^2+3R^2$, we obtain
\begin{align}
 m_0(r)&=\frac{r^3(2A^2+3R^2+r^2)}
 {2(A^2+3R^2)(A^2+2r^2)},\\
 k^2p(r)&=\frac{3(R^2-r^2)}{(A^2+3R^2)(A^2+2r^2)},\\
 k^2\rho_s&=\frac{6(A^2+R^2)}{(A^2+2R^2)(A^2+3R^2)}.
\end{align}
In particular, the mass of the seed is $m_0(R)=R^3/(A^2+3R^2)$.

Let $w_1,w_2$ be the respective radial slopes and $\rho_{\psi s}=\rho_\psi(R)$. The two successive closures are
\begin{align}
\rho_\theta&=\rho,&p_{r\theta}&=w_1(\rho-\rho_s),\\
\rho_\psi&=\rho+\rho_\theta,&p_{r\psi}&=w_2(\rho_\psi-\rho_{\psi s}).\label{eq:eos}
\end{align}
Here the surface offsets are constants. The second mimic condition is imposed on the complete first-stage density. Thus $\rho_\psi=2\rho$ and $\rho_{\psi s}=2\rho_s$. An equation of state for the tangential pressure is not imposed.

Write $m_1$ and $\lambda_1$ for the mass function and radial metric potential after the first addition. The mass doubles at each step, $m_1=2m_0$ and $m=4m_0$, with $e^{-\lambda_1}=1-4m_0/r$ and $e^{-\lambda}=1-8m_0/r$. Hence $\rt=4\rho$ and $\pr=p+(w_1+2w_2)(\rho-\rho_s)$.
For $A^2=35R^2$, $w_1=1/2$ and $w_2=9/10$, the compactness is $2m(R)/R=4/19$. Interchanging the slopes changes the coefficient of $\rho-\rho_s$ from $2.3$ to $1.9$ while leaving the whole mass distribution unchanged.

\begin{figure*}[!tp]
\centering
\includegraphics[width=0.826\textwidth]{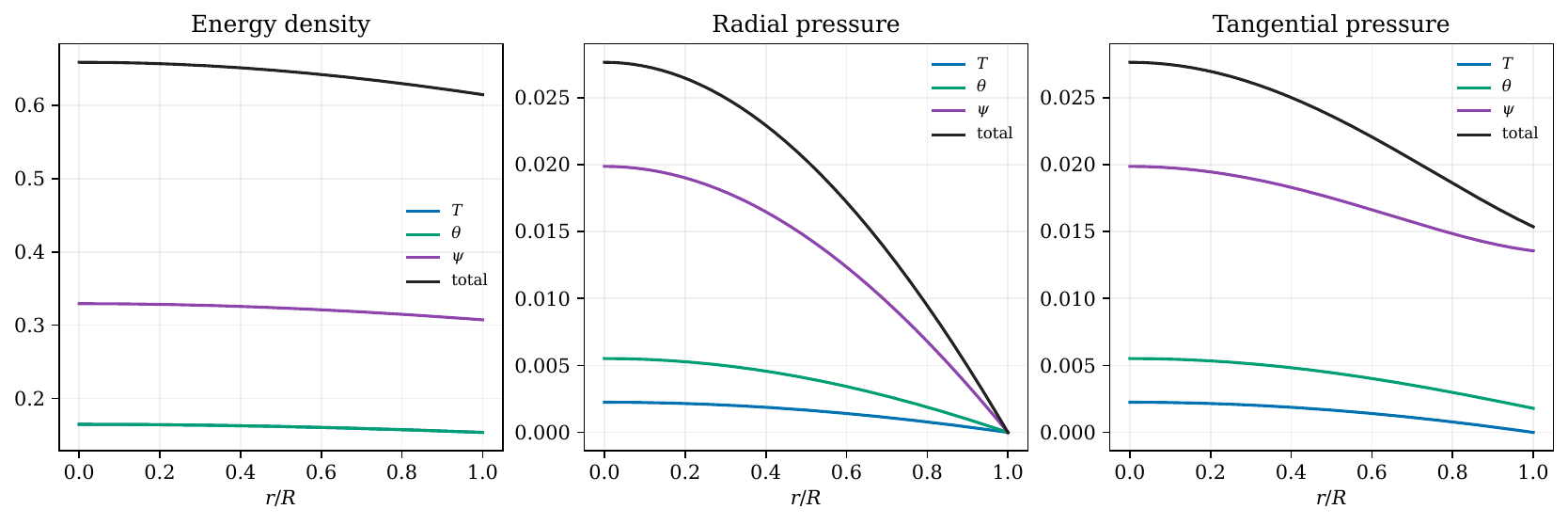}
\caption{The Tolman IV seed, the two added sectors, and the total equilibrium. All quantities are multiplied by $k^2R^2$. Every radial pressure decreases to zero at the same boundary. The tangential pressures are determined by the angular Einstein equations, not imposed as additional equations of state.}
\label{fig:equilibrium}
\end{figure*}

\begin{figure*}[!tp]
\centering
\includegraphics[width=0.826\textwidth]{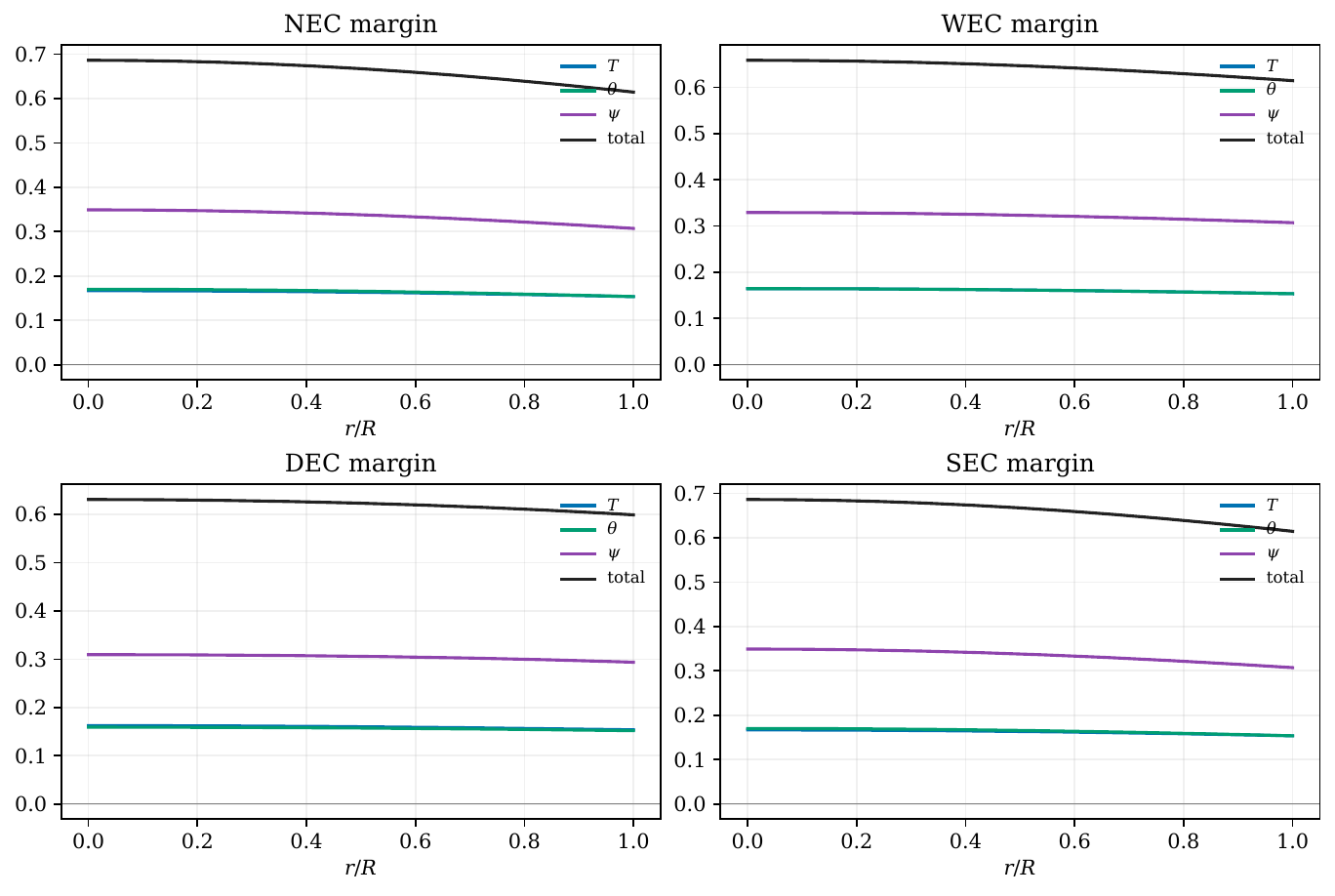}
\caption{Energy-condition margins for each sector and the total. The plotted quantities are the minimum of the inequalities defining each condition at a given radius, so a nonnegative curve means that all constituent inequalities hold there. For a density $\rho$ and principal pressures $p_i$, the NEC requires $\rho+p_i\ge0$. The WEC adds $\rho\ge0$ to the NEC, the DEC requires $\rho\ge |p_i|$, and the SEC adds $\rho+p_r+2p_t\ge0$ to the NEC. These plots are corroborated by the exact equilibrium checks.}
\label{fig:energy-margins}
\end{figure*}

In the following two figures, $T$, $\theta$ and $\psi$ label the seed and the two added sources, respectively. Figure~\ref{fig:equilibrium} shows that the seed and first source have equal densities but different radial pressures. Both added tangential pressures remain finite and nonzero at $R$, where every radial pressure vanishes. We test the null (NEC), weak (WEC), dominant (DEC) and strong (SEC) energy conditions. Each sector and the total distribution satisfy all four conditions in this order (Fig.~\ref{fig:energy-margins}).

\section{Successive gravitational decouplings and the order of the sources}\label{sec:order}
Let us generalize Eq.~\eqref{eq:egd-closure} to any $\eta>0$ and $0\le w\le1$. The operator $\mathcal D_{\eta,w}$ acts on the current equilibrium at fixed $R$, with the coupling absorbed into the added stresses.

In a fixed order, let $(\eta_j,w_j)$ be the parameters at step $j$, and denote the density and pressures added at this step by $\rho_j,p_{rj},p_{tj}$. Define the cumulative density multiplier $L_j$ and radial pressure coefficient $W_j$ by
\begin{align}
 L_j&=\prod_{i=1}^j(1+\eta_i),\quad L_0=1,\\
 W_j&=\sum_{i=1}^j w_i\eta_i L_{i-1},\quad W_0=0.
\end{align}
For the source added at step $j$, the radial equation of state reads
\begin{equation}
 p_{rj}=w_j\rho_j-w_j\eta_j L_{j-1}\rho_s .
 \label{eq:sector-offset}
\end{equation}
When we interchange two sources, we keep the density ratio and the radial slope of each source fixed. The surface density of the source introduced at step $j$ is $\rho_j(R)=\eta_j L_{j-1}\rho_s$. Thus, for $w_j\rho_s\ne0$, a change in the preceding density multiplier changes the intercept of the radial equation of state. The comparison concerns two applications of the same prescription. It would be a different problem to prescribe the surface density of each constituent independently of its position in the sequence.

The source introduced at step $j$ contributes $(L_j-L_{j-1})\rho$ to the density. From its radial equation of state we then obtain
\begin{equation*}
 W_j-W_{j-1}=w_j(L_j-L_{j-1}).
\end{equation*}
Summing over the steps gives $0\le W_j\le L_j-1$. This is the only restriction on $W_j$ needed in the optical argument of Sec.~\ref{sec:optical}.
After $j$ additions write $m_j$ for the mass function, $(\nu_j,\lambda_j)$ for the metric potentials and $(\rho^{(j)},p_r^{(j)},p_t^{(j)})$ for the total matter variables. Integrating Eq.~\eqref{eq:densitymaster} from the center to $r$, we obtain
\begin{align}
 \rho^{(j)}&=L_j\rho,\qquad m_j(r)=L_jm_0(r),\\
 e^{-\lambda_j(r)}&=1-\frac{2m_j(r)}r,\\
 p_r^{(j)}&=p+W_j(\rho-\rho_s),\\
 \nu_j'&=\frac{2m_j+k^2r^3p_r^{(j)}}{r(r-2m_j)}.
\end{align}
The superscript $(j)$ refers to the matter present after $j$ additions, including the seed. For $j=0$ we have $\lambda_0=\mu$ and $\nu_0=\xi$. For Tolman IV, $2m_j(r)/r$ increases outwards. Thus $2m_j(r)<r$ for $0<r\le R$ provided $A^2>(2L_j-3)R^2$.

Write $L=L_N$, $W=W_N$ and $m=m_N$ for the final configuration.

We can also express the composition in terms of the material variables. The subscript $b$ denotes the state before a step, and the matrix representing the $j$th operator is $\mathsf M_j=\mathsf M_{\eta_j,w_j}$. Writing $d_b=\rho_b(r)-\rho_b(R)$, the action of a step on $(d_b,p_{r,b})$ is represented by
\begin{equation}
 \mathsf M_{\eta,w}=\begin{pmatrix}1+\eta&0\\w\eta&1\end{pmatrix},\qquad
 \mathsf M_N\cdots\mathsf M_1=\begin{pmatrix}L_N&0\\W_N&1\end{pmatrix}.
\end{equation}
Composing a block with coefficients $(L_a,W_a)$ followed by one with $(L_b,W_b)$ gives $(L_bL_a,W_a+W_bL_a)$, preserving the slope bounds. These matrices form a monoid with identity $(1,0)$. Regularity and individual stress inequalities require separate checks.

\subsection{Matching conditions at the stellar surface}\label{sec:matching}

Let us now consider the matching of each interior geometry to its corresponding Schwarzschild exterior, with mass $M_j$ and the same areal radius $R$. In the absence of a surface layer, continuity of the first and second fundamental forms at $r=R$ gives~\cite{Israel1966,Ovalle2018}
\begin{align}
 e^{\nu_j(R)}&=1-\frac{2M_j}{R},\\
 e^{-\lambda_j(R)}&=1-\frac{2M_j}{R},\\
 p_r^{(j)}(R)&=0.
\end{align}
Here $j=0,1,\ldots,N$ and $R>2M_j$. The radial Einstein equation then gives $\nu_j'(R)=2M_j/[R(R-2M_j)]$, as required by continuity of the extrinsic curvature. Since the seed satisfies $p(R)=0$ and $\rho_s=\rho(R)$, the radial pressure vanishes at the surface at every step, independently of the values of $W_j$. Neither the density nor the tangential pressure is required to vanish there.

\begin{figure*}[t]
 \centering
 \includegraphics[width=0.816\textwidth]{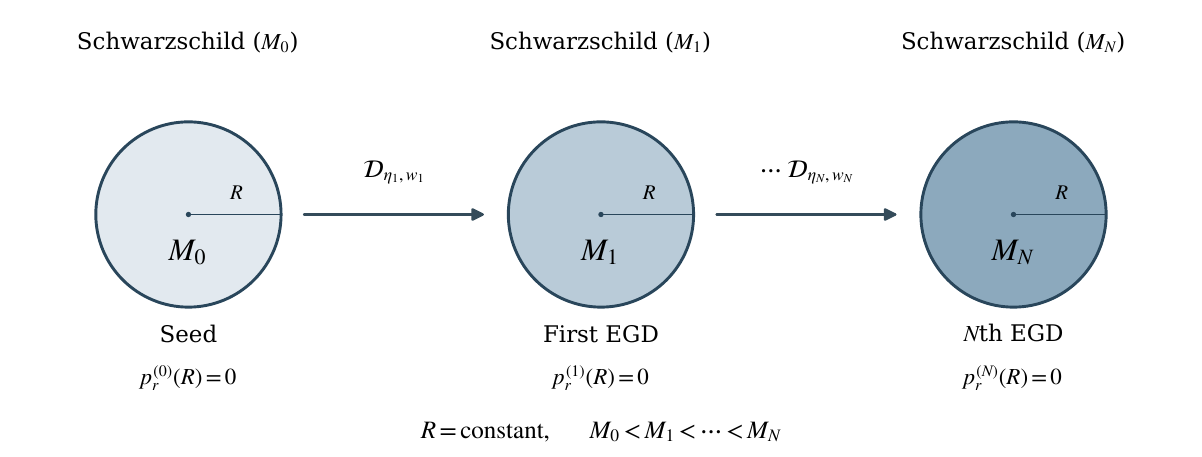}
 \caption{Schematic representation of successive extended gravitational decouplings at fixed areal radius. Each regular interior is matched without a surface layer to its own Schwarzschild exterior. The circles represent the stellar boundary and its exterior schematically; their shading distinguishes the configurations and does not represent a density profile.}
 \label{fig:successive-matching}
\end{figure*}

The radial metric determines the exterior mass, while the temporal matching fixes the integration constant of the temporal potential. In particular,
\begin{align}
 M_j&=L_jm_0(R),\\
 \nu_j(r)&=\ln\left(1-\frac{2M_j}{R}\right)
 -\int_r^R\frac{2m_j(s)+k^2s^3p_r^{(j)}(s)}{s[s-2m_j(s)]}\,\dd s.
\end{align}
For Tolman IV, $M_j=L_jR^3/(A^2+3R^2)$. The mass increases between the static equilibria in Fig.~\ref{fig:successive-matching}, yet the final exterior is independent of order because $L_N$ is permutation invariant.

\subsection{Order dependence and effective equivalence}
For two operators labeled 1 and 2, the subscripts $12$ and $21$ denote the direct and reverse orders, respectively, for any final quantity. Reversing the operators preserves $L_2$ but changes $W_2$ by
\begin{equation}
 W_{12}-W_{21}=\eta_1\eta_2(w_2-w_1).
\end{equation}
Consequently the radial metric and mass profile coincide, whereas
\begin{align}
 p_{r,12}-p_{r,21}&=\eta_1\eta_2(w_2-w_1)(\rho-\rho_s),\\
 \nu_{12}-\nu_{21}&=-k^2\eta_1\eta_2(w_2-w_1)\\
 &\quad\times\int_r^R\frac{s^2[\rho(s)-\rho_s]}{s-2m_2(s)}\,\dd s.\nonumber
\end{align}
For a nonconstant seed density and positive mimic factors, the two orders yield the same normalized geometry if and only if $w_1=w_2$. This statement concerns these closure operators, not arbitrary prescribed metric deformations. Moreover, reversing the operators generally redistributes the densities assigned to each labeled sector; it is not an exchange of fixed material tensors.

For an arbitrary sequence, adjacent interchanges show that arranging the slopes in nondecreasing order maximizes the radial pressure and minimizes the normalized temporal potential for a decreasing seed density. The opposite ordering gives the reverse extrema. This does not order the individual tangential stresses. The algebraic argument is given in Appendix~\ref{ap:main-derivations}.

A single proportional mimic step with $\eta_{\rm eff}=L_N-1$ and $w_{\rm eff}=W_N/(L_N-1)$ reproduces the effective geometry and stress tensor exactly. It does not, however, recover the individual sector tensors or their interaction currents. Hence the effective geometry alone does not identify the sequential decomposition. In Sec.~\ref{sec:main-merge} we use this equivalence and its converse to determine whether the number of additions restricts the attainable compactness.

It is worth noting that the effective composition also admits a continuous parametrization (Appendix~\ref{ap:main-derivations}). Its parameter labels the deformation, not physical time, and the admissibility of infinitesimal constituents is a separate question.

\subsection{Physical acceptability of the individual sources}
Combining Eqs.~\eqref{eq:egd-lapsemaster} and~\eqref{eq:egd-angular-bianchi} gives
\begin{align}
 \pt&=\pr+\frac r2\pr'\nonumber\\
 &\quad+\frac{2m+k^2r^3\widetilde p_r}{4(r-2m)}
 (\widetilde\rho+\widetilde p_r).
 \label{eq:ptmass}
\end{align}
Note that the radial pressure gradient and the gravitational contribution enter with opposite signs for a decreasing radial pressure and positive mass and pressures. To obtain the contribution of a particular source we evaluate Eq.~\eqref{eq:ptmass} before and after its inclusion. Thus
\begin{equation}
 p_{tj}=p_t^{(j)}-p_t^{(j-1)},\qquad
 \rho_j=(L_j-L_{j-1})\rho .
\end{equation}
For example, $p_{t\theta}=p_t^{(1)}-p$ and $p_{t\psi}=\widetilde p_t-p_t^{(1)}$ in Sec.~\ref{sec:three-source}.

For $\eta_j>0$ and $0\le w_j\le1$, the added density and radial pressure are nonnegative and nonincreasing, with $p_{rj}\le\rho_j$. We require in addition
\begin{equation}
 0\le p_{tj}\le\rho_j,\qquad p_{tj}'(r)\le0
 \quad (0<r\le R).
 \label{eq:physicaltests}
\end{equation}
The pressure bounds also hold at the center. Together with the seed conditions these inequalities imply the null, weak, dominant and strong energy conditions for each source.

Regularity implies $m_j=\mathcal O(r^3)$, $p_{tj}(0)=p_{rj}(0)$ and $p_{tj}'(0)=0$. To distinguish a strictly negative central curvature from a flat profile, we use
\begin{equation}
 \lim_{r\to0}\frac{p_{tj}'(r)}r=p_{tj}''(0).
\end{equation}
In the strict tests we require $0<p_{tj}<\rho_j$ on $[0,R]$ and $p_{tj}'/r<0$ including this limit. This leaves the first derivative zero at the center, as required by spherical symmetry.

To illustrate the physical consequences of changing the order of the two gravitational decouplings, we consider four configurations constructed from the Tolman IV solution, denoted by Models I--IV. Their parameters are given in Table~\ref{tab:order_examples}. Models I and II are admissible only in the direct order, whereas Models III and IV satisfy the static conditions in both orders. In Model III the radial EOS slopes differ, while in Model IV they are equal. The strict conditions for these examples are certified in Appendix~\ref{ap:additional-details}. In Model I the reverse order produces a negative tangential pressure near the surface of the first source and an outward increase of the tangential pressure of the second. Thus reversing the order changes the physical acceptability of the constituents without changing the enclosed mass.

\begin{table*}[t]
\caption{Representative rational models. The ordering is direct when operator 1 precedes operator 2. Acceptance refers only to the static criteria stated in the text.}\label{tab:order_examples}
\begin{ruledtabular}
\begin{tabular}{cccccccc}
Model &$A$ &$\eta_1$ &$\eta_2$ &$w_1$ &$w_2$ &$2M/R$ & Reverse order\\
I&$\sqrt{35}R$&1&1&1/2&9/10&4/19&Rejected\\
II&$\sqrt{7}R$&1/2&1/3&53/100&97/100&2/5&Rejected\\
III&$\sqrt{7/6}R$&1/8&1/9&49/50&99/100&3/5&Accepted\\
IV&$\sqrt{11/13}R$&1/8&1/9&99/100&99/100&13/20&Accepted\\
\end{tabular}
\end{ruledtabular}
\end{table*}
As can be seen from Table~\ref{tab:order_examples}, physical admissibility may depend on the order in which the sources are introduced, even though the mass distribution remains unchanged. Model III is admissible in both orders despite having $w_1\neq w_2$. Thus, admissibility in both orders does not imply that the corresponding geometries are identical. In contrast, Model IV reaches $2M/R=0.65$ and, since $w_1=w_2$, both orders lead to the same effective geometry. These are existence results, not a global upper bound on compactness or a complete classification of the five-dimensional parameter space.

\subsection{Invariant mass and order-dependent redshift}\label{sec:redshift}
Note that the common mass function determines not only the exterior gravitational mass but also other quantities associated with the interior geometry. In particular, the proper radial distance to a sphere of areal radius $r$ is
\begin{equation}
 \ell(r)=\int_0^r e^{\lambda(s)/2}\,\dd s.
\end{equation}
The proper-volume integral of the total local energy density is
\begin{equation}
 M_{\rm prop}=4\pi\int_0^R L\rho(r)e^{\lambda(r)/2}r^2\,\dd r.
\end{equation}
Both quantities are permutation invariant at fixed seed and $R$. The difference $M_{\rm prop}-M$ is nonnegative because $0<e^{-\lambda}\le1$; it must not be identified with a baryonic binding energy in the absence of a conserved particle density and a rest-mass prescription for each source. For an individual sector inserted at step $j$, the proper energy integral is the fraction $\eta_jL_{j-1}/L$ of $M_{\rm prop}$ (the seed fraction is $1/L$). The total proper energy is invariant even when the assignment of energy to the labeled sectors changes.

However, the temporal metric potential generally depends on the order of the sources. For a static emitter at $r$ and a static observer at infinity, conservation of photon Killing energy gives $1+z(r)=e^{-\nu(r)/2}$, provided the photon reaches infinity. At the surface $z_s=(1-u)^{-1/2}-1$ is independent of the order. In the interior, however, the two-step identity for $\nu_{12}-\nu_{21}$ gives
\begin{align}
 \ln\frac{1+z_{12}(r)}{1+z_{21}(r)}
 &=\frac{k^2\eta_1\eta_2(w_2-w_1)}{2}\nonumber\\
 &\quad\times\int_r^R\frac{s^2[\rho(s)-\rho_s]}{s-2m_2(s)}\,\dd s .\label{eq:redshift-order}
\end{align}
For Tolman IV the integral is strictly positive for $0\le r<R$. Thus $z_{12}>z_{21}$ throughout the interior when $w_2>w_1$, with the inequality reversed when $w_2<w_1$. The difference vanishes at the surface. The same adjacent-interchange argument used for $W_N$ shows that increasing order of slopes maximizes the redshift of every static interior emitter for any finite regular sequence, while decreasing order minimizes it. An ordering which maximizes the redshift may, however, render one of the sources inadmissible.

For Model III, $W_{12}=197/800$ and $W_{21}=443/1800$. Evaluating the integral given in Sec.~\ref{sec:matching} we obtain $z_{12}(0)\simeq1.53603520$ and $z_{21}(0)\simeq1.53595641$, with $z_s=\sqrt{5/2}-1$ in both orders. Since $m=\mathcal O(r^3)$, the integrand goes to zero linearly as we approach the center. The difference between the two central redshifts measures the change in the temporal metric potential, even if the stellar matter is opaque to the emitted radiation.

\subsection{Static interaction currents for arbitrary sequences}
In the final geometry let $T_{(i)}^\mu{}_\nu$ be the contribution of sector $i$ and $Q^{(i)}_\nu=\nabla_\mu T_{(i)}^\mu{}_\nu$ its interaction current. Let $H_i=\rho_i+p_{ri}$ and $h_j=\nu_j'-\nu_{j-1}'$, with $i=0$ denoting the seed. At step $j$, Eq.~\eqref{eq:egd-Qb} changes the radial divergence of each pre-existing sector $i<j$ by $-h_jH_i/2$. Conservation of the new total tensor assigns the opposite sum to the newly added source. The latter subsequently acquires a contribution from every later deformation. In the final geometry these two contributions give
\begin{align}
 Q_r^{(0)}&=-\frac{H_0}{2}\sum_{j=1}^N h_j,\\
 Q_r^{(i)}&=\frac{h_i}{2}\sum_{k=0}^{i-1}H_k
 -\frac{H_i}{2}\sum_{j=i+1}^N h_j,\qquad i\ge1.
\end{align}
For each pair $i<j$, the term $-h_jH_i/2$ in $Q_r^{(i)}$ cancels $+h_jH_i/2$ in $Q_r^{(j)}$. Thus $\sum_i Q_r^{(i)}=0$ at every radius. The temporal projections vanish in the common static frame. This cancellation fixes the net force on each source without specifying a unique microscopic interaction between pairs.

The corresponding sector balance can be written as
\begin{equation}
 p_{ri}'=-\frac{\nu'}{2}H_i+\frac{2(p_{ti}-p_{ri})}{r}-Q_r^{(i)}.
\end{equation}
This is a static force balance, analogous in structure to the balance of interacting material components. For example, in an Einstein--Maxwell system the matter and electromagnetic tensors have opposite Lorentz-force divergences. In contrast, our interaction currents follow from the prescribed deformation and do not specify a microscopic force law or independent particle conservation equations.

\begin{figure*}[!tp]
\centering
\includegraphics[width=0.864\textwidth]{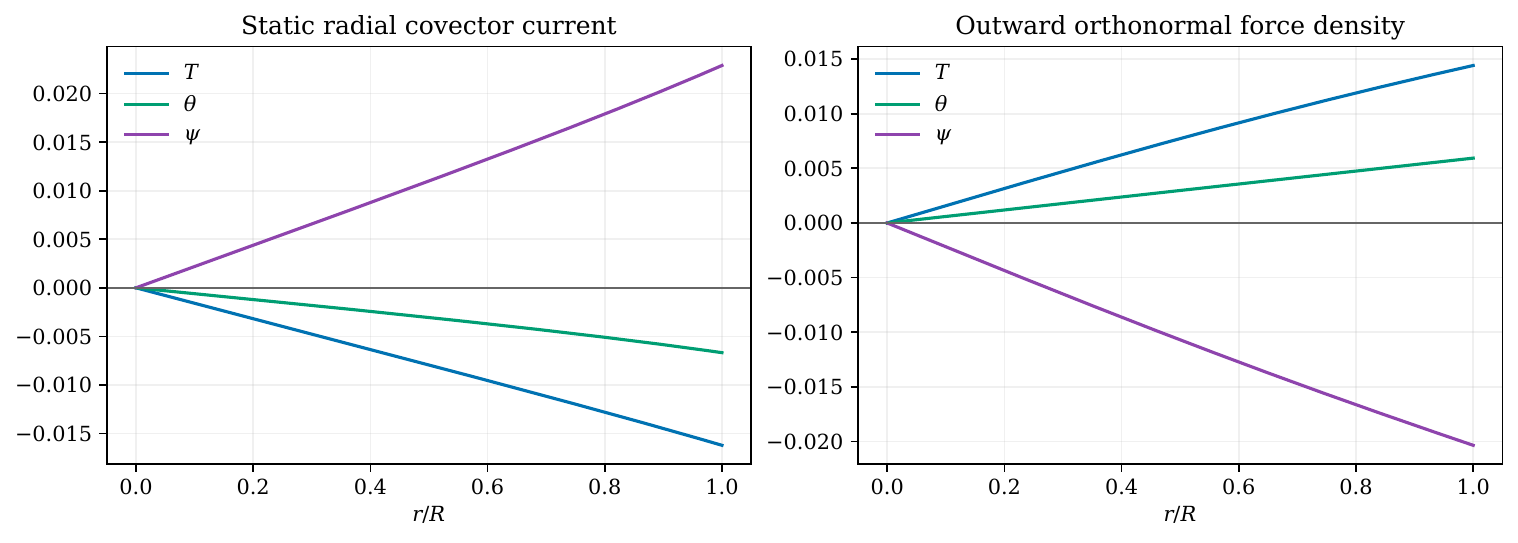}
\caption{Radial momentum balance for the equilibrium of Sec.~\ref{sec:three-source}. The left panel gives $k^2 R^3 Q_r^{(i)}$ and the right panel gives $-k^2 R^3e^{-\lambda/2}\,Q_r^{(i)}$, with positive values directed outwards in the latter. The labels $T,\theta,\psi$ identify the seed and the two added sources.}
\label{fig:currents}
\end{figure*}

In the left panel of Fig.~\ref{fig:currents} we show the radial components of the interaction currents for the configuration of Sec.~\ref{sec:three-source}. In order to determine the direction of the force measured by a static observer, we must raise the radial index and refer the resulting component to the local orthonormal frame. This accounts for the factor $-e^{-\lambda/2}$ relating the two panels. Note that the force on the seed and on the first additional source is directed outwards, whereas the force on the second source is directed inwards.

\begin{figure*}[!tp]
\centering
\includegraphics[width=0.95\textwidth]{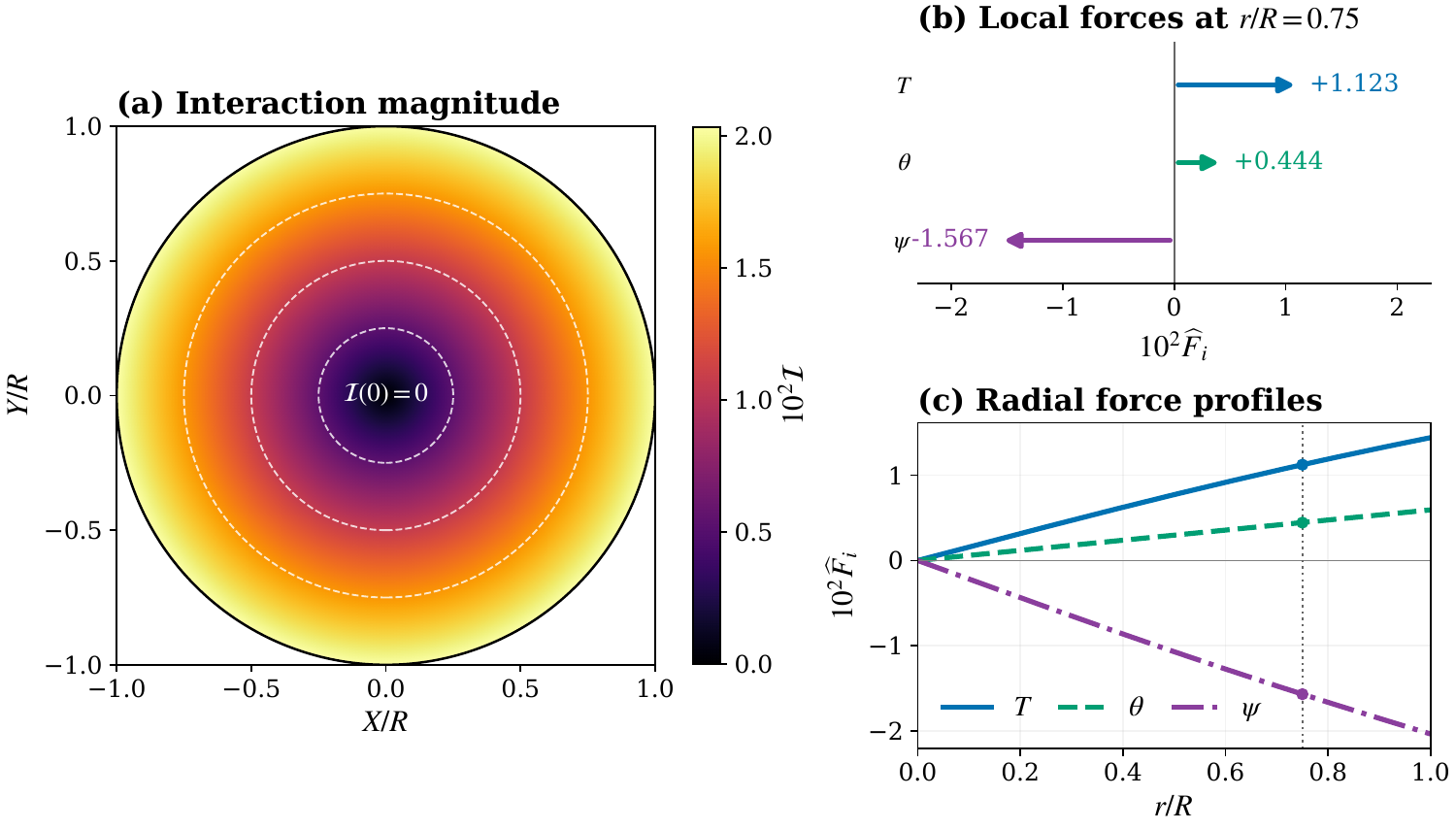}
\caption{Spatial distribution of the static interaction for $A=\sqrt{35}R$, $w_1=1/2$, and $w_2=9/10$. (a) The nonnegative interaction magnitude $\mathcal I=\tfrac12\sum_{i=0}^2|\widehat F_i|$, with dashed circles at $r/R=0.25,0.50,0.75$. The interaction vanishes at the center and is strongest at the boundary. (b) Signed radial force vectors at the same point in radius, $r/R=0.75$; the horizontal direction denotes the local outward radial axis, not transport between separate sources. (c) All three force profiles, with the sampled radius marked. Colors in panel (a) encode magnitude; the colors in panels (b) and (c) identify sources. The plotted forces are defined by $\widehat F_i=-k^2R^3\sqrt{E}\,Q_r^{(i)}$, where $E=e^{-\lambda}$; positive values are directed outwards. The color scale in (a) and the force scales in (b) and (c) include the factor $10^2$. The pointwise balance $\widehat F_T+\widehat F_\theta+\widehat F_\psi=0$ coexists with nonzero sector forces. The comoving temporal energy-transfer rate $U^\nu Q_\nu^{(i)}$ vanishes for every sector.}\label{fig:staticsphere}
\end{figure*}

For the maps we write $E=e^{-\lambda}$ and scale the outward force density as $\widehat F_i=-k^2R^3\sqrt{E}\,Q_r^{(i)}$. For the three sectors we define the interaction magnitude $\mathcal I=\tfrac12\sum_{i=0}^2|\widehat F_i|$. The factor $1/2$ counts the outward contribution once. In Fig.~\ref{fig:staticsphere}(a) we observe that the magnitude of the interaction vanishes at the center and increases towards the surface. Let us consider, for instance, a point at $r/R=0.75$. As shown in Fig.~\ref{fig:staticsphere}(b), the sum of the two outward forces compensates the inward force at this point. The profiles in panel (c) show that the same balance holds at every radius.

\begin{figure*}[!tp]
\centering
\includegraphics[width=0.95\textwidth]{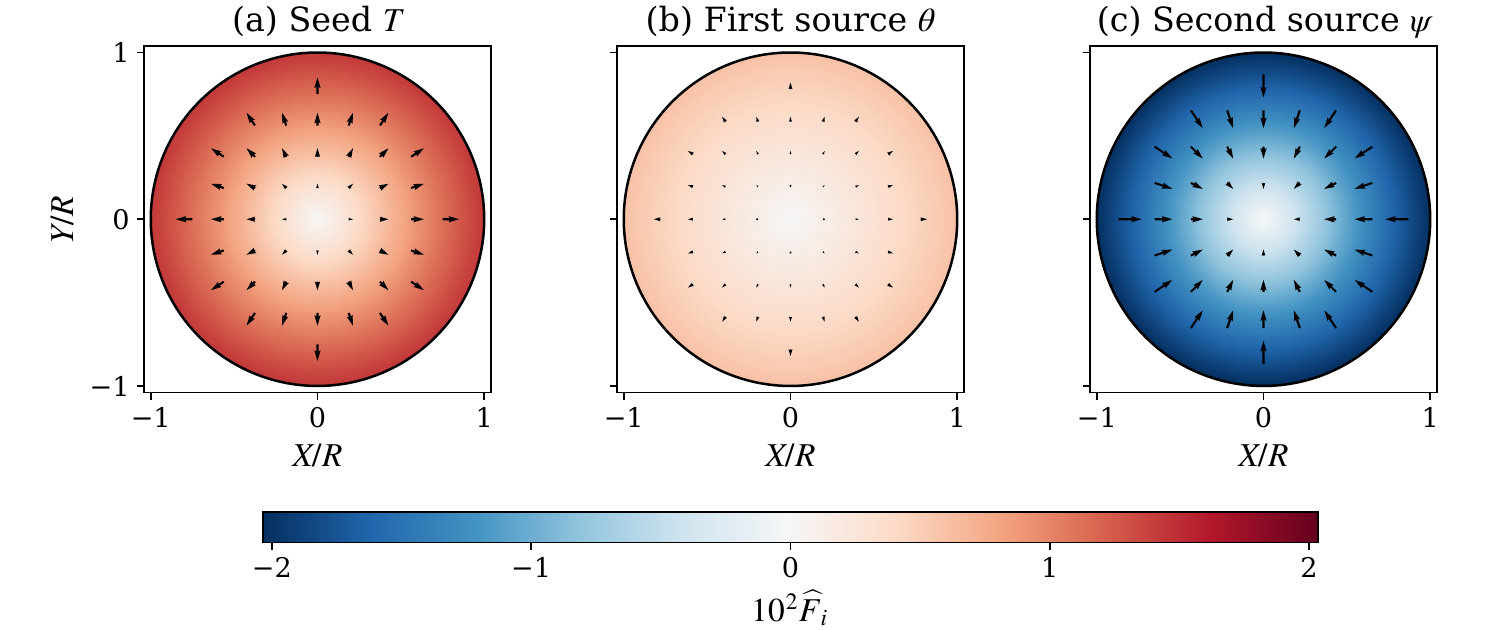}
\caption{Sector-resolved maps of the same self-gravitating sphere. The panels show areal-coordinate cross-sections of the seed $T$, first added source $\theta$ and second added source $\psi$. Color represents $10^2\widehat F_i$, where $\widehat F_i=-k^2R^3\sqrt{E}\,Q_r^{(i)}$ and $E=e^{-\lambda}$, with a common symmetric linear scale; positive values indicate outward force, negative values inward force. Arrows follow the physical radial directions and use a common length scale. The three sources coexist everywhere. The opposing forces satisfy $\widehat F_T+\widehat F_\theta+\widehat F_\psi=0$ locally, whereas their individual magnitudes grow outward. These maps visualize radial momentum exchange in equilibrium, not a temporal heating or cooling process, since $U^\nu Q_\nu^{(i)}=0$.}\label{fig:staticsectors}
\end{figure*}

In Fig.~\ref{fig:staticsectors} we have plotted each of these forces separately on the same cross section of the star. The change in color between the first two panels and the third one indicates a reversal in the direction of the force. All three sources extend from the center to the surface. Consequently, the cancellation takes place locally, without integrating over the volume of the configuration.

\subsection{Numerical maps of order-dependent admissibility}
\begin{figure*}[!tp]
\centering
\includegraphics[width=0.730\textwidth]{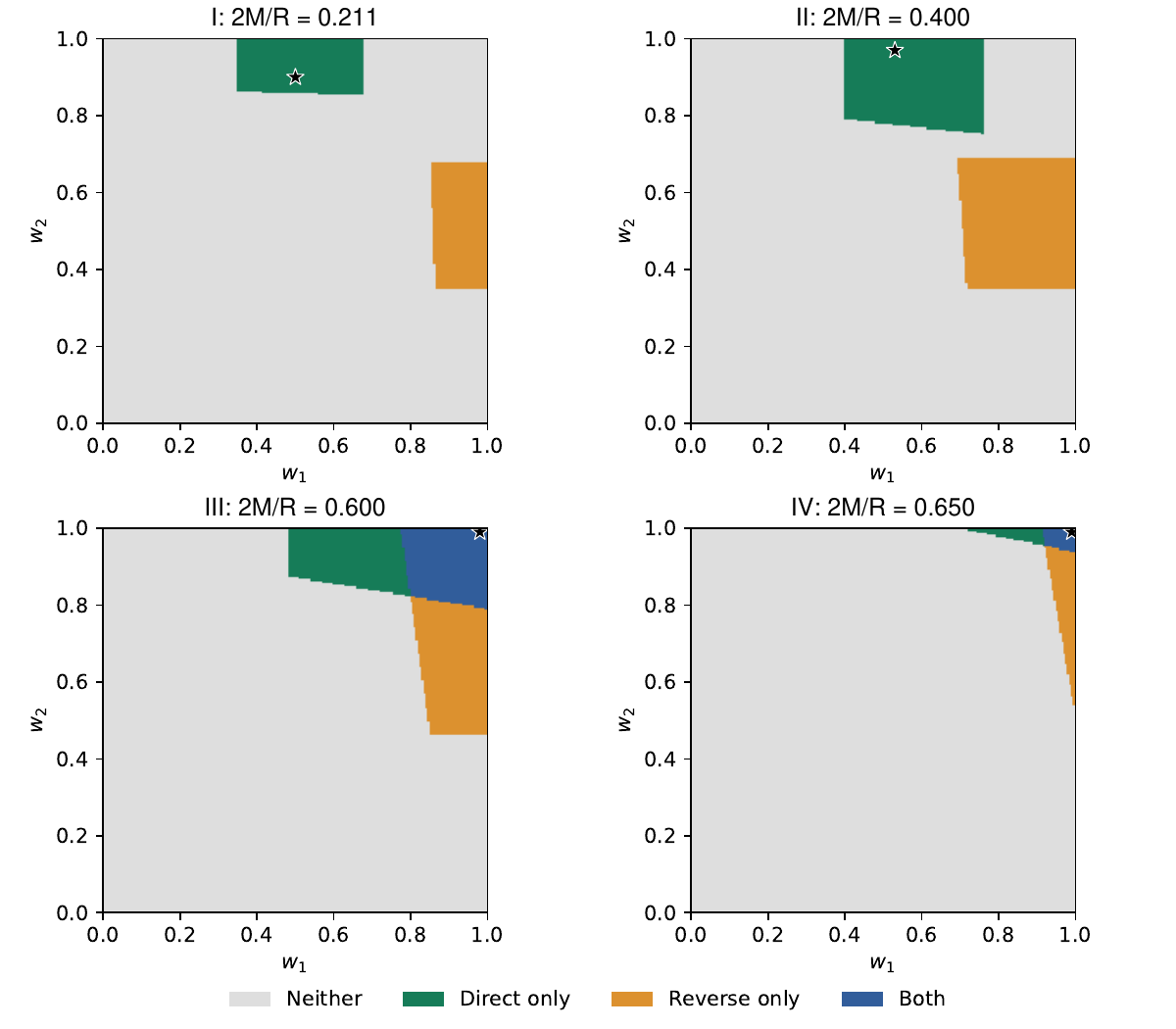}
\caption{Numerical admissibility maps in the radial EOS slope plane. The remaining parameters are fixed to the respective rows of Table~\ref{tab:order_examples}. The stars locate the examples in the table. For each pair of slopes the color indicates whether the individual tangential pressures satisfy the inequalities at the sampled radii in one order, in both or in neither.}
\label{fig:order_maps}
\end{figure*}

In order to study the extent of the admissible sets, we hold $(A,\eta_1,\eta_2)$ fixed at the four choices in Table~\ref{tab:order_examples} and sample $(w_1,w_2)\in[0,1]^2$ on a uniform $201\times201$ grid. Both permutations are tested at 1001 radii uniformly spaced in $r^2$ from the center to the surface. For each added sector we require that $k^2R^2p_{tj}$, $k^2R^2(\rho_j-p_{tj})$ and $-k^2R^4p_{tj}^\prime/(2r)$ exceed $10^{-11}$, using the central limit above. The zero-slope edges are included as nonnegative radial-pressure limiting cases. Figure~\ref{fig:order_maps} distinguishes points passing neither ordering, only the direct ordering, only the reverse ordering, or both. These maps are numerical diagnostics rather than exact certificates of the continuous parameter regions; narrow features may be unresolved. The exact root-counting certificates for the rational examples remain independent of this sampling.
Note that in the upper panels of Fig.~\ref{fig:order_maps} the regions corresponding to the direct and reverse orders are disjoint on the grid considered. In contrast, the blue regions in the lower panels correspond to pairs $(w_1,w_2)$ for which both orders are physically acceptable. As shown in Table~\ref{tab:map_counts}, the number of such pairs decreases from $1706$ for Model III to $201$ for Model IV. In these two cases the density ratios are the same and the seed parameter $A$ changes at fixed $R$. The star symbol in panel III lies off the diagonal $w_1=w_2$, illustrating that both configurations can be acceptable even though their temporal metric functions differ. These counts refer to the sampled points only.

\section{Compactness bounds for successive gravitational decouplings}
\label{sec:main-merge}
For a given seed and a fixed radius, adding a source with positive energy density increases the mass. Whether it also restricts the maximum compactness depends on the conditions imposed on the matter distribution. The Einstein equations involve the total energy-momentum tensor and do not require each contribution to satisfy the energy conditions separately. We therefore distinguish between acceptability of the final matter distribution and acceptability of the individual sources.

\subsection{Acceptability of the effective matter distribution}
Let $\mathcal U_N^{\rm eff}$ denote the set of compactnesses $2M/R$ obtained with $N$ additions when the static material conditions are imposed only on the final density $\widetilde\rho$ and pressures $\widetilde p_r,\widetilde p_t$. We retain regularity and Schwarzschild matching at each step, but impose no separate material inequalities on the added sources or intermediate configurations. The seed class and radius are kept the same at every length. For nonempty sets write $u_N^{\rm eff}=\sup\mathcal U_N^{\rm eff}$.

The effective equivalence of Sec.~\ref{sec:order} implies that the number of additions cannot restrict the final geometry when only the total stresses are tested. In particular,
\begin{equation}
 \mathcal U_N^{\rm eff}=\mathcal U_1^{\rm eff},\qquad u_N^{\rm eff}=u_1^{\rm eff}.
 \label{eq:effective-compactness}
\end{equation}
The construction establishing both inclusions is given in Appendix~\ref{ap:main-derivations}.

\paragraph{A prescribed order.}
Let $\mathcal U_N^{\rm ord}$ contain the compactnesses obtained by testing the seed and every sector in the specified sequence, without testing permutations. Denote its supremum by $u_N^{\rm ord}$ whenever the set is nonempty. This intermediate requirement has a physical interpretation when the added stresses describe material components with nonnegative pressures. The DEC then bounds the stresses of each component, while outward decrease of its tangential pressure is a separate profile assumption. Neither individual monotonicity nor invariance of admissibility under permutations follows from total conservation or the junction conditions. For effective stresses such as a field tension, even the assumed sign of the pressure may be inappropriate.

\begin{table}[!tbp]
\caption{Number of sampled slope pairs in each class (40401 per slice). These are grid counts, not exact parameter-space measures.}
\label{tab:map_counts}
\setlength{\tabcolsep}{3pt}
\begin{ruledtabular}
\begin{tabular}{lrrrr}
Model & Neither & Direct only & Reverse only & Both\\
I &36551&1925&1925&0\\
II &32930&3412&4059&0\\
III &34411&1856&2428&1706\\
IV &39242&223&735&201\\
\end{tabular}
\end{ruledtabular}
\end{table}
\subsection{Combining two sources}
Let $\mathcal U_N$ require an acceptable seed and Eq.~\eqref{eq:physicaltests} in every order. Write $u_N=\sup\mathcal U_N$ for nonempty sets. Summing the sector inequalities gives
\begin{equation}
 \mathcal U_N\subseteq\mathcal U_N^{\rm ord}\subseteq\mathcal U_N^{\rm eff}.
\end{equation} We use the same class of seeds and the same choice of weak or strict inequalities at every length.
Two adjacent sources can be combined into one without changing the geometry after the pair. Their densities and stresses add, so the individual inequalities are preserved. Expanding this combined source in any permutation of the shorter list establishes (Appendix~\ref{ap:main-derivations})
\begin{equation}
 \mathcal U_{N+1}\subseteq\mathcal U_N,\qquad u_{N+1}\le u_N .
\end{equation}
The same inclusion holds for prescribed orders. Thus a restriction on each source, unlike a restriction on the total tensor alone, can reduce the attainable compactness. Strict decrease requires additional information about the stresses at the extremum.

\subsection{Tangential pressure of the last source at the surface}
Let $u_0=2m_0(R)/R$ and $u=2M/R$. We first keep the seed fixed. Write $l$ and $L$ for the factors multiplying its density immediately before and after the last addition, so $1\le l<L$ and $u=u_0L$. For example, with two additions in the order $1,2$ we have $l=1+\eta_1$ and $L=(1+\eta_1)(1+\eta_2)$.

Assume $\rho_s=\rho(R)>0$ and define the dimensionless surface gradient
\begin{equation}
 \gamma=-\frac{R\rho'(R)}{2\rho_s}\ge0.
\end{equation}
For a cumulative factor $v$ all radial pressures vanish at $R$. The radial field equation gives $R\nu_v'(R)=u_0v/(1-u_0v)$. Substitution in the angular conservation equation gives the \emph{total} surface stress
\begin{equation}
 p_t^{(v)}(R)=\frac R2 (p_r^{(v)})'(R)
 +\frac{\rho_s}{4}\frac{u_0v^2}{1-u_0v}.
\end{equation}
We use the subscript $\mathrm{add}$ for the density and tangential pressure of the last source. This source carries the difference between this expression at $L$ and at $l$. If $w$ is its radial slope, its radial pressure gradient is $(L-l)w\rho'(R)$. The gravitational term simplifies because
\begin{align*}
 &\frac{u_0}{L-l}\left(\frac{L^2}{1-u_0L}
 -\frac{l^2}{1-u_0l}\right)\\
 &\qquad=\frac{1}{(1-u_0L)(1-u_0l)}-1 .
\end{align*}
Dividing by the added surface density $(L-l)\rho_s$ gives
\begin{align}
 \frac{p_{t,\mathrm{add}}(R)}{(L-l)\rho_s}
 &=-w\gamma+\frac14\left[
 \frac{1}{(1-u)(1-u_0l)}-1\right].
 \label{eq:general-surface}
\end{align}
The radial pressure vanishes at the surface, but its gradient still contributes to the tangential stress. At fixed final compactness the gravitational term grows with $l$, the mass multiplier before the last step. A small final addition can therefore be the most restrictive one when the stress is measured per unit added density.

\subsection{A necessary condition for simultaneous admissibility}
Since any source can be introduced last, each must satisfy the DEC in that position. For a given final mass, the mass enclosed just before the last addition is largest when the source with the smallest density multiplier is introduced last. The gravitational contribution to the surface pressure per unit added density is then largest. Consequently,
\begin{equation}
 (1-u)\left[1-u\left(\frac{u_0}{u}\right)^{1/N}\right]
 \ge\frac{1}{5+4\gamma}.
 \label{eq:general-necessary}
\end{equation}
As shown in Appendix~\ref{ap:additional-details}, for $\gamma>0$ the equality can be attained only if all the density factors are equal and all the slopes are unity. In deriving this inequality we have used $\rho_s>0$ and evaluated the pressure at the boundary. It remains to verify the tangential pressure of each source in the interior.

\section{Maximum compactness for the Tolman IV solution}
\label{sec:main-bound}
For the Tolman IV family, we require each source to be admissible in every permutation. With weak inequalities, equal density factors and unit slopes yield the maximum compactness for every $N\ge2$. We first derive two necessary surface inequalities for arbitrary lists. We then locate their largest allowed compactness and check the full interior of the symmetric list at that value.

Keeping the stellar radius $R$ fixed, we vary the Tolman IV length $A$. Evaluating $2m_0(R)/R$ and $-R\rho'(R)/(2\rho_s)$ gives
\begin{align}
 u_0&=\frac{2R^2}{A^2+3R^2},&
 \gamma&=\frac{R^2(5A^2+2R^2)}{2(A^2+R^2)(A^2+2R^2)}.
\end{align}
Let $\zeta=L^{1/N}$ be the geometric mean of the density factors $1+\eta_i$. At a given compactness $u$, the seed parameter is then $A^2=R^2(2\zeta^N/u-3)$. The individual factors need not be equal.

\subsection{Surface conditions on the tangential pressure}
Consider first a configuration of mass $vm_0(r)$ and radial pressure $p+W(\rho-\rho_s)$. Denote its total tangential pressure, given by Eq.~\eqref{eq:ptmass}, by $p_t(r;v,W)$. For unit slopes $W=v-1$. We define the surface pressure and its radial derivative by
\begin{align}
 S(v)&=p_t(R;v,v-1),\\
 D(v)&=
 \left.\frac{\partial p_t(r;v,v-1)}{\partial r}\right|_{r=R}.
\end{align}
With $l=\zeta^{N-1}$ and $L=\zeta^N$, form the two functions
\begin{align}
 F_N(\zeta;u)&=\frac{S(L)-S(l)}{L-l}-\rho_s,\\
 G_N(\zeta;u)&=\frac{D(L)-D(l)}{L-l}.
\end{align}
For the symmetric list, the last source contributes $(L-l)\rho_s$ to the surface density and $S(L)-S(l)$ to the surface pressure. Hence $F_N>0$ violates the tangential DEC, while $G_N>0$ means that the pressure increases towards the boundary. Equation~\eqref{eq:general-surface} gives
\begin{align*}
 \frac{4F_N}{\rho_s}
 &=\frac{1}{(1-u)(1-u/\zeta)}-(5+4\gamma).
\end{align*}
Here $u_0l=u/\zeta$. At fixed $A$ the two secants increase with the density factors. If, instead, we keep $u$ fixed and vary $\zeta$, we also vary the seed parameter $A$ and, consequently, the density gradient $\gamma$ at the surface.

The two restrictions at the surface read
\begin{equation}
 F_N(\zeta;u)\le0,\qquad G_N(\zeta;u)\le0.
 \label{eq:main-tests}
\end{equation}

It is worth pointing out that in obtaining Eq.~\eqref{eq:main-tests} we have allowed the density factors and the slopes to differ from one source to another (see Appendix~\ref{ap:main-derivations}). It is the equality $F_N=0$ that requires equal factors and unit slopes. Even in this case the surface values alone do not establish admissibility in the interior.

\subsection{Determination of the maximum compactness}
\textit{Two additions.} At fixed $u$ near the maximum, the DEC excludes $\zeta<\zeta_F$, where $F_2(\zeta_F;u)=0$. Monotonicity excludes $\zeta>\zeta_G$, where $G_2(\zeta_G;u)=0$. The remaining interval is $[\zeta_F,\zeta_G]$. It closes when the roots meet. Denote the common root by $\zeta_*$ and the associated length and compactness by $A_*$ and $u_*$. We find
\begin{align*}
 \zeta_*&\simeq1.121894159620,\qquad A_*^2\simeq0.777164572363R^2,\\
 u_*&\simeq0.666450445183 .
\end{align*}
The two actual additions have $\eta_1=\eta_2=\zeta_*-1$ and $w_1=w_2=1$.

\textit{Change of the surface conditions at $N=18$.}
The candidate extrema arise in two ways. At a crossing, $F_N=G_N=0$. At a tangency the minimum of $F_N$ reaches zero while $G_N<0$, so the equations are
\begin{equation}
 F_N=0,\qquad \left.\partial_\zeta F_N\right|_u=0 .
\end{equation}
The derivative is taken at fixed compactness and includes the variation of the seed, whereas $G_N$ describes a radial variation within a single star (Appendix~\ref{ap:main-derivations}).

The sign of $G_N$ at a DEC tangency decides whether that candidate satisfies the second surface restriction. The algebraic isolation and global exclusion arguments in Appendix~\ref{ap:finite} establish that the crossing is selected for $2\le N\le17$, whereas the tangency is selected for $18\le N\le20$. Appendix~\ref{ap:uniform} extends the latter regime to all larger lengths. The transition therefore reflects a change in the material restriction that limits equilibrium, rather than a change in the density prescription.

\subsection{Upper bound and physical acceptability in the interior}
It is important to point out that the surface conditions determine the maximum only if larger compactnesses are excluded and the candidate satisfies the material tests throughout the interior. Both requirements are established in Appendices~\ref{ap:finite}, \ref{ap:uniform} and \ref{ap:main-derivations}. For $N\ge21$ the last source has the largest tangential pressure per unit added density factor at every positive radius; its DEC margin vanishes at the surface and is positive inside. The weak maximum is attained, and strictly admissible configurations approach it.

The equality conditions also explain why the decrease is strict for Tolman IV. Let us take a configuration of maximum compactness with $N+1$ additions and combine two consecutive sources. The compactness remains the same, but the density factor of the combined source is now larger than any of the remaining ones. The resulting configuration cannot, therefore, attain the maximum for $N$ additions. Hence $u_{N+1}<u_N$ for $N\ge2$.

\subsection{Comparison of the surface and interior conditions}
\begin{figure*}[!tp]
\begin{minipage}[t]{.485\textwidth}
\centering\includegraphics[width=.98\linewidth]{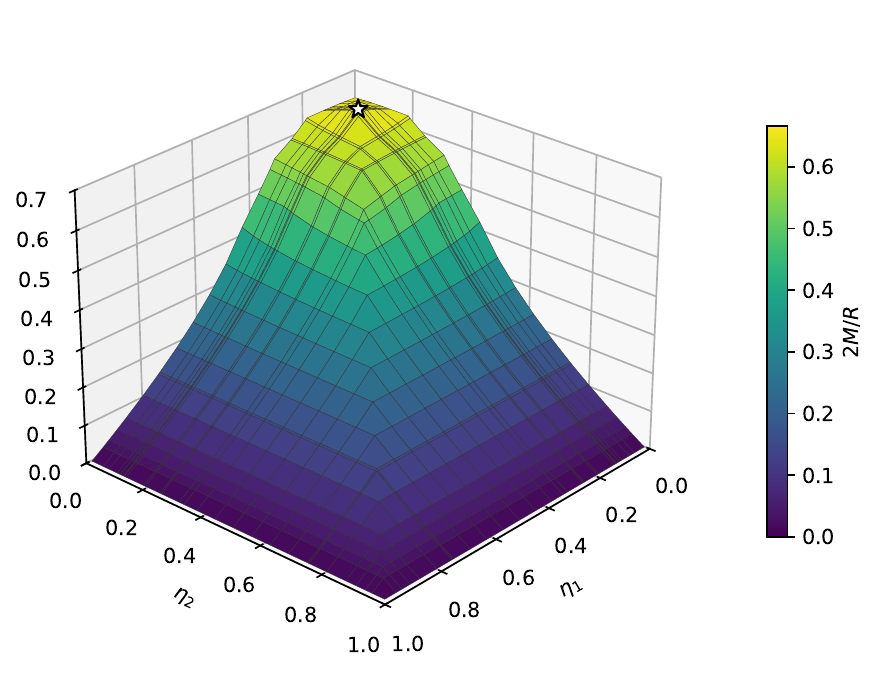}
\caption{Numerical upper envelope from the two orderings at the surface. The star indicates the exact maximum for two additions. The lines join the sampled pairs. The interpolation gives no information on the admissibility of the stellar interior between these pairs.}
\label{fig:frontiersurface}
\end{minipage}\hfill
\begin{minipage}[t]{.485\textwidth}
\centering\includegraphics[width=.98\linewidth]{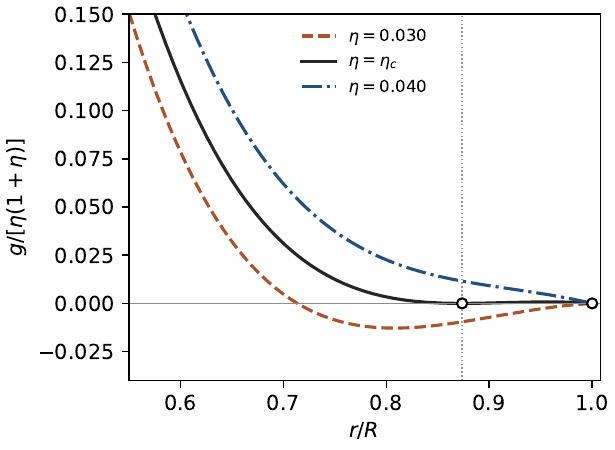}
\caption{Second-source DEC margin per unit density multiplier at the surface crossings for three equal-factor models. The open circles mark the two zeros at $\eta_c$. Negative values exclude the corresponding configuration.}
\label{fig:transitionprofiles}
\end{minipage}
\end{figure*}

Figure~\ref{fig:frontiersurface} shows the symmetry of the surface bound under the interchange of $\eta_1,\eta_2$. Its maximum, indicated by a star, occurs on the diagonal at $\eta_1=\eta_2=\zeta_*-1$.

For $\eta_1=\eta_2=\eta$ and unit slopes, define the DEC margin of the second sector by
\begin{equation*}
 g(r)=\eta(1+\eta)\rho(r)-p_{t2}(r) .
\end{equation*}

Let $\eta_c$ and $u_c$ denote the common density ratio and compactness at which the margin vanishes both at the surface and at an interior minimum located at $r_c$. Figure~\ref{fig:transitionprofiles} plots $k^2R^2g(r)/[\eta(1+\eta)]$ with $g(R)=0$. At $\eta=0.030$ the tangential pressure exceeds the density inside the star. At $\eta=0.040$ the margin is positive over the interior range shown. At the transition, $g(R)=g(r_c)=g'(r_c)=0$ gives $\eta_c\simeq0.03445142834$, $u_c\simeq0.64186757581$ and $r_c/R\simeq0.873587$.

\begin{figure*}[!tp]
\centering\includegraphics[width=0.826\textwidth]{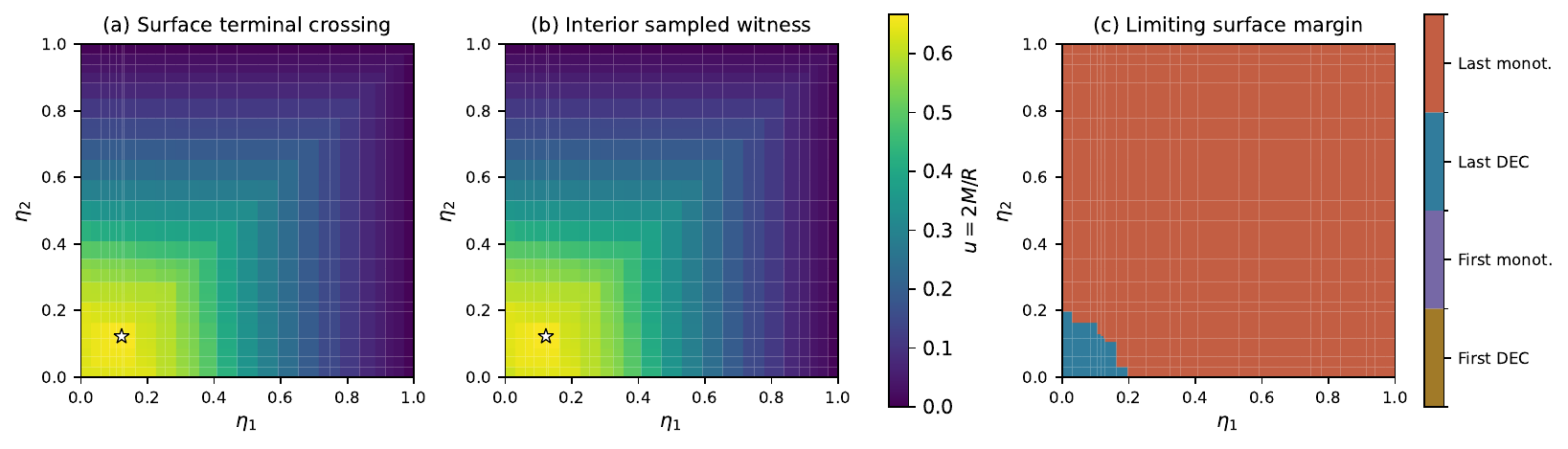}
\caption{Two additions in both orders for 406 unordered pairs, reflected about the diagonal. (a) Last surface crossing found by bisection. (b) Interior candidate at the largest slopes allowed by first-step surface positivity. (c) More restrictive last-sector surface condition at the crossing, either the tangential DEC or the pressure gradient. Stars indicate the analytical maximum. Each cell represents a single sampled pair.}\label{fig:frontiermap}
\end{figure*}

Figure~\ref{fig:frontiermap} compares the surface bound with an interior candidate. A gap between panels (a) and (b) leaves open the possibility of other interior solutions. Panel (c) identifies the limiting surface test, typically the last sector's DEC for small ratios and its pressure derivative elsewhere.

\begin{figure*}[!tp]
\centering\includegraphics[width=0.826\textwidth]{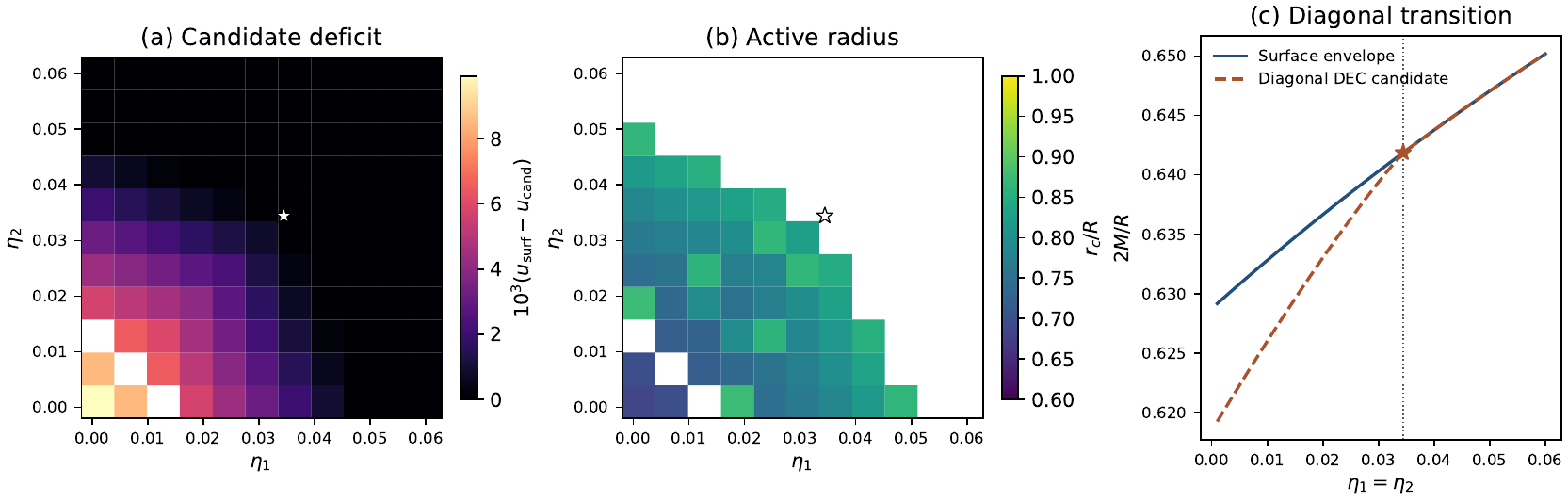}
\caption{Small density ratios. (a) Surface compactness minus the interior candidate, multiplied by $10^3$. (b) Radius of the smallest last-sector DEC margin at the candidate, shown for deficits above $10^{-6}$. (c) Equal ratios and unit slopes. The star marks simultaneous interior and surface saturation from Fig.~\ref{fig:transitionprofiles}. The search holds the slopes at their surface caps at each trial compactness. Other slopes could reduce a sampled deficit.}\label{fig:transitionmap}
\end{figure*}

Figure~\ref{fig:transitionmap} locates the largest gaps at small density ratios and shows the radius of the most restrictive test. The diagonal samples are consistent with the independently determined transition at $\eta_c$ for $N=2$. The transition at $N=18$ instead concerns the maximizing sequence as $N$ varies.

\subsection{Limiting value of the compactness}\label{sec:exact-continuum}
As $N\to\infty$, the surface inequality requires
\begin{equation*}
 (1-u)^2\ge \mathcal H_{\rm s}(A),\qquad
 \mathcal H_{\rm s}(A)=\frac{(A^2+R^2)(A^2+2R^2)}{5A^4+25A^2R^2+14R^4}.
\end{equation*}
The uniform bound and its attainment are established in Appendices~\ref{ap:uniform} and \ref{ap:main-derivations}. The minimizing seed has $A_\infty^2=2(\sqrt6-1)R^2/5$, giving

\begin{equation}
 u_\infty=1-\sqrt{\frac{27+8\sqrt6}{345}}\label{eq:continuum-limit}
 \simeq0.632494039 .
\end{equation}
Let $L_\infty$ denote the limiting density multiplier. Here $L_N$ is evaluated at the length-$N$ extremum, where each step multiplies the density by $\zeta_N=L_N^{1/N}$. Since $L_N\to L_\infty=u_\infty(A_\infty^2+3R^2)/(2R^2)>1$, the relative density increment satisfies $N(\zeta_N-1)\to\log L_\infty$. The individual increments vanish while their cumulative effect on the mass stays finite. This limit describes a sequence of static decompositions.
Figure~\ref{fig:ped-limit} distinguishes the limiting density construction from the change in the active surface inequalities.

\begin{figure*}[!tp]
 \centering
 \includegraphics[width=0.922\textwidth]{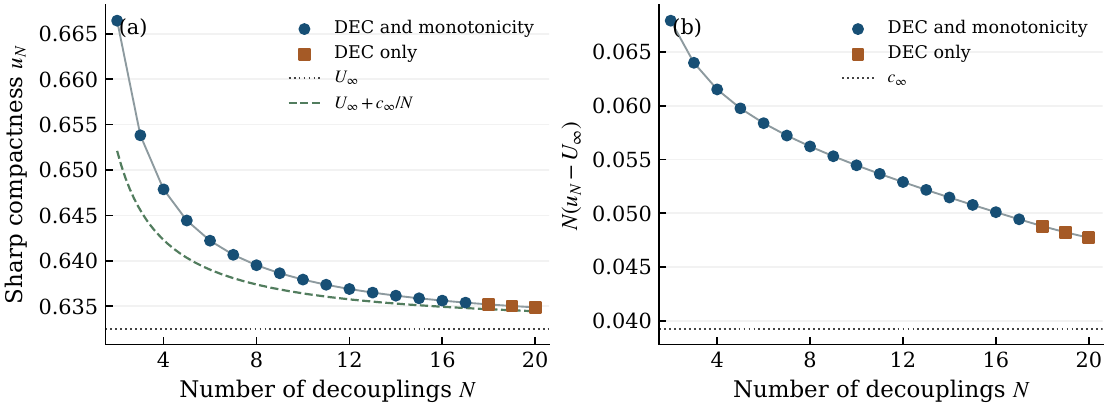}
 \caption{Sharp compactness suprema for $2\le N\le20$ from the algebraic certificates. The left panel shows two active surface constraints (filled circles) and a single active DEC constraint (filled squares), with the exact continuum limit. The right panel shows the rescaled difference $N(u_N-u_\infty)$ and its analytic limit $q_\infty$. The dashed first-order approximation in the left panel is not an assertion of exact finite-$N$ values.}\label{fig:finite-extrema}
\end{figure*}

With $q_\infty=u_\infty\ln L_\infty/2$, Appendix~\ref{ap:uniform} gives $u_N-u_{N+1}=q_\infty/N^2+\mathcal O(N^{-3})$. Each further addition therefore reduces the maximum by progressively less. Figure~\ref{fig:finite-extrema} shows that this decrease continues through the transition at $N=18$. Even at $N=20$, the first-order correction underestimates the maximum.

\begin{widetext}
\begin{center}
\makeatletter\def\@captype{figure}\makeatother
\centering\includegraphics[width=.98\textwidth]{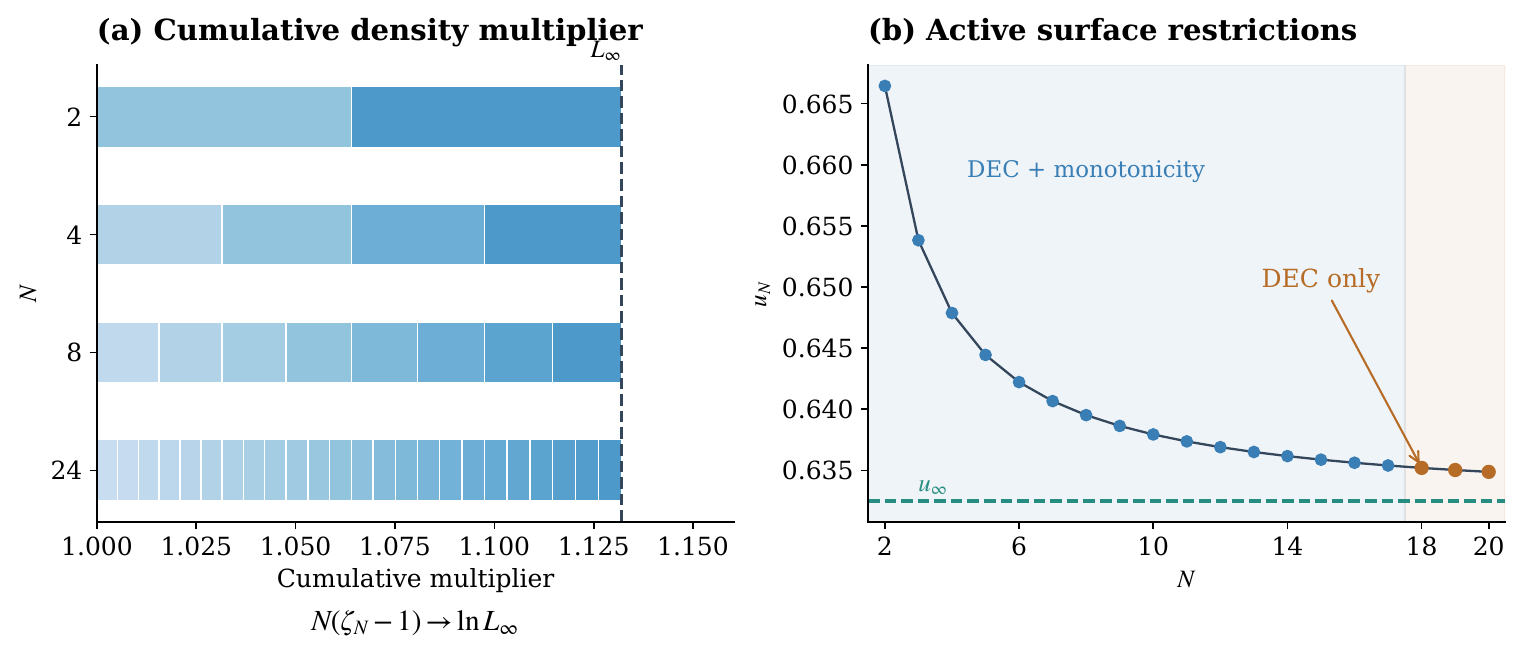}
\caption{(a) Illustration of equal relative density increments at a fixed cumulative multiplier $L=L_\infty$, not the finite-$N$ optimizing multipliers. Segment widths represent successive increments of the cumulative density multiplier, not spatial layers. (b) Surface conditions on the last source at the actual Tolman IV extrema. The tangential DEC is saturated in both regimes; the radial derivative of the tangential pressure vanishes only in the first.}
\label{fig:ped-limit}
\end{center}
\end{widetext}

\section{Circular null orbits and surface redshift}
\label{sec:optical}
The existence of circular null orbits is of particular interest in the study of ultracompact objects~\cite{Cunha2017}. In what follows we shall study the consequences of the compactness bound for the interior geometry. For any finite sequence of the proportional-mimic operators with $0\leq w_i\leq1$, the accumulated coefficients satisfy $0\leq W\leq L-1$. Let $u=2m(R)/R$ denote the final compactness. A circular null orbit at $r>0$ requires a stationary point of the optical potential $V_{\rm opt}=e^\nu/r^2$, i.e., $r\nu'=2$. We introduce the optical function $H(r)$ through the radial Einstein equation. We obtain
\begin{align}
 H(r)&=2-\frac{6m(r)}r-k^2r^2\widetilde p_r(r),\\
 \frac{\dd V_{\rm opt}}{\dd r}
 &=-\frac{e^{\nu+\lambda}}{r^3}H(r).
\end{align}
Consequently, a circular null orbit at radius $r$ satisfies
\begin{equation}
 r=3m(r)+4\pi r^3\widetilde p_r(r).
\end{equation}
The Schwarzschild solution gives $r=3M$, which belongs to the exterior region only if $R\leq3M$. In the interior the radial pressure also contributes, so the location of the surface alone cannot rule out an interior orbit.

Regularity gives $H(0)=2$, whereas $\widetilde p_r(R)=0$ gives $H(R)=2-3u$. To determine the sign between these two points, note that for fixed $L$ the largest possible radial pressure corresponds to $W=L-1$. It suffices, therefore, to check this case. Substitution of the Tolman IV solution isolates a term proportional to $2/3-u$ and a term that is positive for $r<R$ (Appendix~\ref{sec:global-bound}). For $u<2/3$ we find $H(r)>0$ throughout the configuration. At $u=2/3$ the only zero is at the surface. For a regular configuration with $u>2/3$ the opposite signs of $H(0)$ and $H(R)$ imply at least one interior circular null orbit in addition to the exterior orbit at $3M$.

The exclusion of the optical threshold can be established without determining the sharp maximum. By the merging result it suffices to exclude $u\ge2/3$ for two additions. At fixed $A$, the relaxed surface secants increase strictly with $L$; hence it suffices to test $u=2/3$, for which $L=1+A^2/(3R^2)>1$. Appendix~\ref{ap:optical-exclusion} gives an elementary polynomial proof that the two necessary surface inequalities cannot hold simultaneously at this compactness. Therefore every simultaneously admissible list with $N\ge2$ has $u<2/3$, independently of the numerical value of the sharp maximum. Thus $H>0$ excludes circular null orbits in the interior and $R>3M$ places the Schwarzschild photon radius outside the domain of the exterior solution. Using the independently certified sharp maximum $u_2=u_*$, we also obtain the sharp surface-redshift and radius bounds
\begin{align}
 z_s&\le (1-u_*)^{-1/2}-1\simeq0.731489321,\\
 \frac{R}{M}&\ge\frac{2}{u_*}\simeq3.000973312.
\end{align}
In particular, $(R-3M)/M\ge 2/u_*-3\simeq9.73312\times10^{-4}$ and $H(R)\ge2-3u_*\simeq6.48664\times10^{-4}$. Both bounds are sharp. Note that the small surface gap alone does not provide a uniform lower bound on the interior optical gradient.

\begin{figure*}[!tp]
\centering\includegraphics[width=0.88\textwidth]{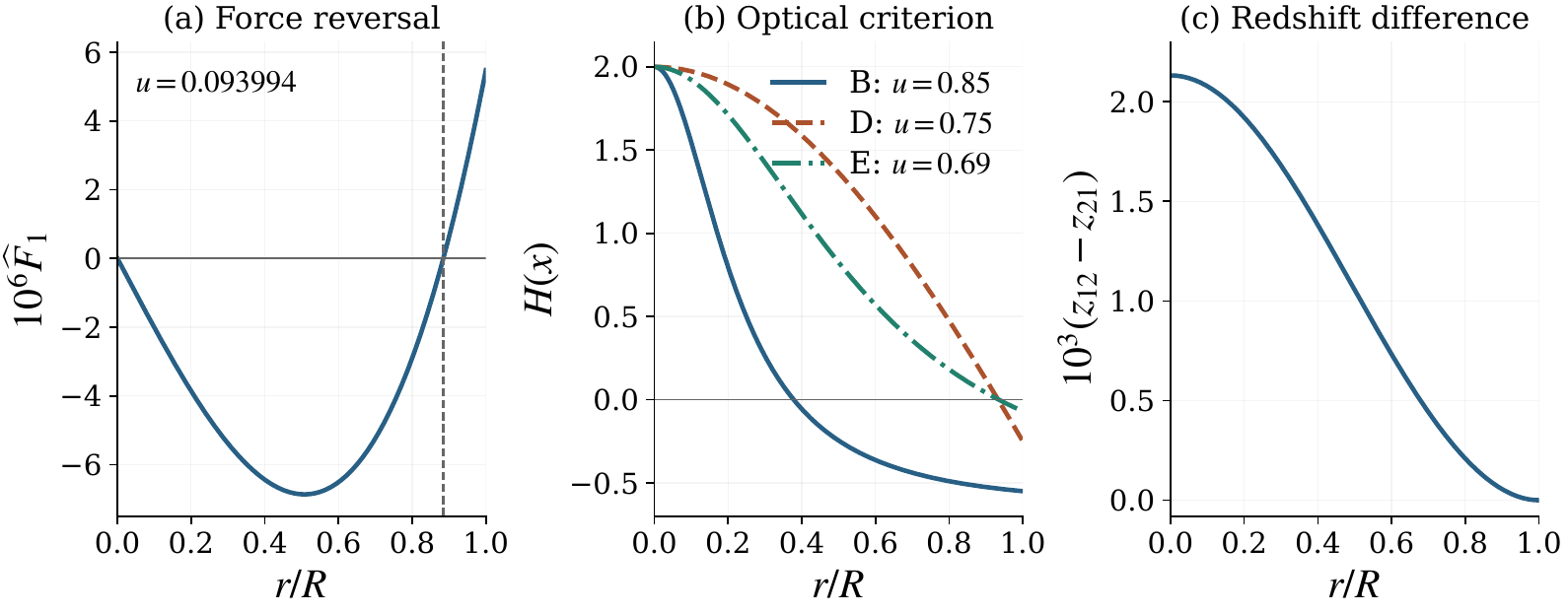}
\caption{Complementary physical diagnostics. (a) The first added sector's signed outward interaction force for the simultaneously admissible configuration described in the text; the unique interior sign change is indicated by the vertical line. (b) Optical functions in the direct order for models B, D and E specified in Appendix~\ref{ap:figure-inputs}; interior roots occur before the common pressure-free surface. (c) Redshift difference in the two orders of model N specified in Appendix~\ref{ap:figure-inputs}, at identical exterior mass and radius. All curves are obtained from the explicit formulas at 1501 uniformly spaced values of $r/R$; the temporal integral for panel (c) uses the cumulative trapezoidal rule in $r^2/R^2$. They illustrate the certified witnesses and do not establish a global extremum.}\label{fig:extended-diagnostics}
\end{figure*}

For the two-step examples in Fig.~\ref{fig:extended-diagnostics}, we label the optical profiles with $u=0.85,0.75,0.69$ by B, D and E, respectively. The label $\mathrm{N}$ identifies the redshift example with $u=0.535590$, independently of the number of additions $N$. Appendix~\ref{ap:figure-inputs} gives the remaining parameters. In panel (a) we take $(u,\eta_1,\eta_2,w_1,w_2)=(0.093994,0.315740,0.723076,0.491838,0.582708)$. The profile shows a reversal of the first added source's radial force near the surface. In panel (b), $H(x)$ denotes $H(r)$ at $r=R\sqrt{x}$. All three profiles relax simultaneous admissibility and have an interior zero. In panel (c) the redshift difference peaks at the center and vanishes at $R$.

\subsection{An ultracompact star in a prescribed order}
\label{sec:ordered}
We can isolate the effect of the permutation requirement without changing the Tolman IV seed or relaxing any of the individual inequalities in the chosen order. Set $A^2=3R^2/4$, so that $u_0=8/15$. For every $N\ge2$ take unit radial slopes and
\begin{align}
 1+\eta_i&=(51/50)^{1/(N-1)},\quad 1\le i<N,\nonumber\\
 1+\eta_N&=5/4.
\end{align}
The first $N-1$ additions together increase the seed mass by two percent. The last adds one quarter of the mass already present. Thus $L=51/40$ and $2M/R=17/25$. All added sectors satisfy the strict angular tests in this order at every radius, as shown in Appendix~\ref{ap:ordered}.

All slopes agree, so every permutation gives the same metric and total stresses. In the reversed list the factor before the last step is at least $5/4$. With $\gamma=46/77$, Eq.~\eqref{eq:general-surface} gives
\begin{equation}
 \frac{\rho_{\rm add}(R)-p_{t,\rm add}(R)}
 {\rho_{\rm add}(R)}\le -\frac{1223}{2464}<0 .
\end{equation}
Thus, the last source does not satisfy the DEC. Combining this example with the simultaneous bound yields, for the Tolman IV family,
\begin{equation}
 u_N<\frac23<\frac{17}{25}\le u_N^{\rm ord}\le u_1^{\rm eff},
 \qquad N\ge2.
\end{equation}
The example provides a lower bound on this supremum. Its geometry has one interior circular null orbit and the exterior orbit at $3M$. Both persist on reversal. The common exterior and total stresses therefore cannot decide whether both decompositions are admissible.

\begin{figure*}[t]
\centering\includegraphics[width=.98\textwidth]{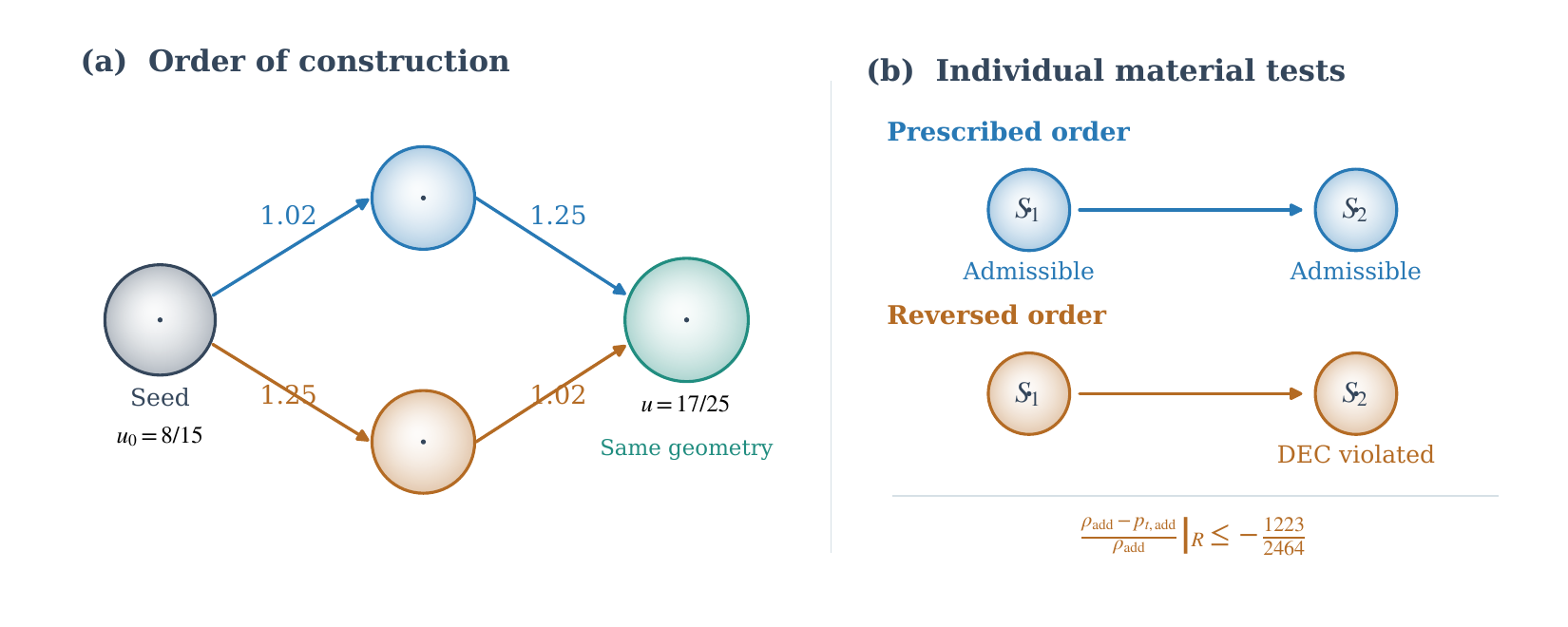}
\caption{Order dependence for the prescribed Tolman IV example with $N=2$. The density multipliers are shown in (a); both orders yield the same metric and total stresses. Panel (b) contrasts the individual tests, using the surface DEC bound derived above. The arrows indicate the order of static constructions, not temporal evolution.}
\label{fig:ped-order}
\end{figure*}

Figure~\ref{fig:ped-order} illustrates this distinction for two additions.

\subsection{Monotonicity of the tangential pressure}\label{sec:monotonicity}
In order to distinguish the effects of the dominant energy condition and the monotonicity of the tangential pressure, let us consider two identical additions with
\begin{equation}
 A^2=\frac{2121}{2668}R^2,\qquad
 \eta_1=\eta_2=\frac18,\qquad w_1=w_2=1 .
\end{equation}
We obtain $2M/R=667/1000$. Both sources satisfy $0\le p_{tj}\le\rho_j$, and the total tangential pressure decreases from the center to the surface. Nevertheless, $p_{t2}$ reaches a minimum at $r\simeq0.993958R$ and increases from there to $R$. In this outer layer the decrease of $p_t^{(1)}$ more than compensates for the increase of $p_{t2}$.

The only failed test in Eq.~\eqref{eq:physicaltests} is therefore the monotonicity of $p_{t2}$. Both sources have the same parameters, so the same violation occurs in either order. In this case we find one circular null orbit inside the star at $r\simeq0.998967R$ and an exterior one at $3M=1.0005R$ (Appendix~\ref{ap:monotonicity}). Thus, for this Tolman IV configuration, it is precisely the requirement that the tangential pressure of each source be nonincreasing outwards that rules out the two orbits.

\section{Dependence of the compactness on the seed solution}
\label{sec:seed-dependence}
For a fixed seed and under simultaneous admissibility, let $\widehat U_N$ denote the root of the surface equality in Eq.~\eqref{eq:general-necessary}, whenever it lies above $u_0$. The surface condition alone gives $u_N\le \widehat U_N$. For a given $u>u_0$, the ratio $u_0/u$ is smaller than unity. Hence $(u_0/u)^{1/N}$ increases with $N$ and the left-hand side decreases. If we now fix $N\ge2$, both positive factors decrease as $u$ increases, since $u(u_0/u)^{1/N}=u^{1-1/N}u_0^{1/N}$. Hence the equality root is unique and decreases with $N$. Its limit is
\begin{equation}
 \widehat U_\infty=1-\frac{1}{\sqrt{5+4\gamma}}.
 \label{eq:seed-limiting-bound}
\end{equation}
It remains to determine whether the configurations that saturate the surface bound satisfy the material conditions in the interior. If they do, the seed density gradient at the boundary fixes the limiting compactness. We examine this possibility for an anisotropic family and distinguish a fixed seed from optimization over a family of seeds.

\subsection{Sufficient conditions for strict decrease}
\label{sec:strict-seeds}

The surface bound gives a useful test for strict decrease if the interior inequalities can be checked uniformly in the number of sources. We now give such a test in terms of the seed profiles alone. It involves a fixed interval of density factors and one rectangle of secant endpoints, independently of $N$.

Consider a regular, physically acceptable seed with positive, nonincreasing density, vanishing surface radial pressure and $\gamma>0$. We restrict attention to seeds whose density and radial pressure are twice continuously differentiable in $r^2$. For unit slopes the family of intermediate equilibria is described by
\begin{align}
 m_v(r)&=vm_0(r),\quad \rho_v(r)=v\rho(r),\\
 p_{r,v}(r)&=p_r(r)+(v-1)[\rho(r)-\rho_s].
\end{align}
The meaning of these sufficient conditions can be understood in terms of the tangential pressure. As the density multiplier increases, the tangential pressure must increase, but its increment must decrease outwards. In addition, the last source must have its smallest DEC margin at the surface. The precise uniform derivative and secant conditions, including their domains and central limits, are stated in Appendix~\ref{ap:additional-details}.

If these conditions hold, the surface root is attained, $u_N=\widehat U_N$, with equal density factors and unit slopes. Strictly admissible configurations approach the same value. The maximum decreases strictly with $N$; for a compact family satisfying the uniform hypotheses the gap at each fixed $N$ remains positive. The proof is given in Appendix~\ref{ap:seeds}.

\subsection{Application to a family of anisotropic solutions}
\label{sec:second-seed}

Let $w_0=\dd p_r/\dd\rho$ be the constant radial slope of the seed, with $w_j$ reserved for the $j$th added source. Consider the two-parameter family
\begin{align}
 e^{-\mu}&=1-\frac{2u_0r^2}{R^2+r^2},\nonumber\\
 k^2\rho(r)&=\frac{2u_0(3R^2+r^2)}{(R^2+r^2)^2},\\
 p_r(r)&=w_0[\rho(r)-\rho_s],\label{eq:second-seed}\\
 0.55&\le u_0\le0.5502,\qquad 0.374\le w_0\le0.38.\nonumber
\end{align}
The stated intervals are exact and sufficient. The mass and radial equations give $\rho$ and $\xi'$, matching normalizes time and Eq.~\eqref{eq:ptmass} gives $p_t$. Throughout the family $\rho$ decreases, $0\le p_r<\rho$ and $\gamma=3/4$.

At fixed $(u_0,w_0)$ the surface bound $\widehat U_N$ is attained, as we show below. It is the unique root in $(u_0,1)$ of
\begin{equation}
 (1-\widehat U_N)
 \left[1-\widehat U_N(u_0/\widehat U_N)^{1/N}\right]=\frac18.
 \label{eq:second-root}
\end{equation}
The endpoint ranges required by the sufficient criterion are verified in Appendix~\ref{ap:main-derivations}.

The seed satisfies the pressure inequalities, and both the pressure derivative and the DEC tests of Sec.~\ref{sec:strict-seeds} hold over the stated ranges (see Appendix~\ref{ap:seeds}). The surface root is independent of $w_0$ and decreases with $u_0$ at fixed $N$, so the family maximum occurs at $u_0=0.55$.

The gap is uniformly positive at fixed $N$: $\widehat U_N-\widehat U_{N+1}>0.014/[N(N+1)]$ for every member and for the family supremum (Appendix~\ref{ap:main-derivations}).

In particular, for the member $u_0=11/20$, $w_0=3/8$, we obtain
\begin{align}
 \widehat U_2&\simeq0.678690941095,\quad
 \widehat U_3\simeq0.666518561537,\nonumber\\
 \lim_{N\to\infty}\widehat U_N&=1-\frac{1}{\sqrt8}
 \simeq0.646446609407.
\end{align}

In this case, the surface DEC alone determines the extremum for every $N\ge2$. In particular, two additions admit strictly ultracompact models under all the original sectorwise tests. An exact example has $\zeta=111/100$ and $w_1=w_2=1$. It gives $u=135531/200000>2/3$ and $(1-u)(1-u_0\zeta)-1/8=221351/400000000>0$. The last pair $(\zeta,\zeta^2)$ lies in the certified rectangle. We can obtain the same compactness with distinct slopes $w_1=999/1000$ and $w_2=1$. The radial sign tests for this example are described in Appendix~\ref{ap:additional-details}. Thus both orderings are admissible even though the temporal metric functions differ.

With three or more additions the bound falls below $2/3$. The change in the optical threshold here occurs without any change of the active material constraint. Both the seed geometry and its stresses differ from Tolman IV, so this comparison does not isolate the effect of seed anisotropy alone.

\subsection{Equality of consecutive compactness suprema}
\label{sec:equality}

We now ask whether two successive values of $N$ can yield the same supremum. We first keep the seed fixed and then allow it to vary within a given family.

For a fixed seed satisfying the conditions of Sec.~\ref{sec:strict-seeds} with $2m_0(r)/r$ strictly increasing in $r^2$ and positive derivative even at the center, equality requires a persistent spread of slopes. If the slopes converge to a common value, replacing $N+1$ factors by $N$ equal factors at fixed mass makes the extreme pressure secants strictly admissible. Appendix~\ref{ap:seeds} proves the corresponding derivative inequality, allowing a further mass increase. The case of persistently distinct slopes remains open.

\paragraph{Equality after optimization over seeds.}
Consider the same seed family at every length, parametrized by $0<\delta\le1/25000$. Set
\begin{align}
 U&=1-1/\sqrt8,\quad u_0=U-\delta,\quad b=1-25\delta,\nonumber\\
 m_0(r)&=\frac{u_0(1+b)r^3}{2(R^2+br^2)},\nonumber\\
 k^2\rho(r)&=\frac{u_0(1+b)(3R^2+br^2)}{(R^2+br^2)^2},\nonumber\\
 p_r(r)&=\tfrac3{10}[\rho(r)-\rho_s].
 \label{eq:boundary-family}
\end{align}
The density follows from $m_0'=4\pi r^2\rho$. The seed is regular, $2m_0(r)/r$ increases outwards and $\rho$ decreases outwards. Define
\begin{align}
 \gamma&=\frac{2b}{1+b}-\frac{b}{3+b},&
 \mathcal H_{\rm b}(\delta)&=\frac{1}{5+4\gamma}.
\end{align}
The surface function obeys the bounds in Eq.~\eqref{eq:boundary-squeeze}, derived in Appendix~\ref{ap:main-derivations}.

For each fixed $\delta>0$, the surface root lies strictly between $u_0$ and $U$ and is attained. The inequalities and the radial checks establishing this statement are given in Appendix~\ref{ap:additional-details}. The distinction between a maximum and a supremum now matters.

Let $\mathcal F$ denote this family and $u_N(s)$ the compactness supremum for a fixed member $s\in\mathcal F$. For every $N\ge2$,
\begin{equation}
 \sup_{s\in\mathcal F}u_N(s)
 =\sup_{s\in\mathcal F}u_{N+1}(s)
 =1-\frac{1}{\sqrt8}.
 \label{eq:family-plateau}
\end{equation}
Indeed, $U-\delta<\widehat U_N(\delta)<U$ and $\delta$ can be arbitrarily small. Each seed separately has a strict gap. The family supremum is attained at neither length. As $\delta\to0$, $L=\widehat U_N(\delta)/u_0\to1$, so every added density factor tends to unity and the added mass fraction tends to zero. The limiting seed at $\delta=0$ permits no positive addition by Eq.~\eqref{eq:general-necessary}. Hence the family lacks a compact set of qualifying seeds containing its limit, as required for the uniform gap argument. This example distinguishes equality of optimized suprema from equality at a single fixed seed.

Table~\ref{tab:seed-comparison} compares the three seed families and indicates whether the supremum is attained at finite $N$.

\begin{table*}[t]
\caption{Compactness suprema for three choices of the allowed seed set under the same equilibrium tests. Attainment refers to weak angular inequalities. In the first two rows the limiting value is approached as $N\to\infty$. In the last row the seed varies at each fixed $N$.}
\label{tab:seed-comparison}
\begin{ruledtabular}
\begin{tabular}{lccc}
Allowed seeds & $u_2$ & $\lim_{N\to\infty}u_N$ & Attained at finite $N\ge2$?\\\hline
Tolman IV family & $0.666450445$ & $0.632494039$ & Yes\\
Anisotropic family of Eq.~\eqref{eq:second-seed} & $0.678690941$ & $1-1/\sqrt8$ & Yes\\
Family of Eq.~\eqref{eq:boundary-family}, $\delta>0$ & $1-1/\sqrt8$ & $1-1/\sqrt8$ & No
\end{tabular}
\end{ruledtabular}
\end{table*}

\section{Physical discussion}
\label{sec:physical-discussion}
The Einstein equations determine the total energy-momentum tensor associated with a given geometry, but do not specify how the density and principal stresses are distributed among its sources. This distinction is particularly relevant for anisotropic matter, since the tangential stress required for equilibrium need not be shared in the same proportion as the density. Starting from the gravitational decoupling approach of Ovalle~\cite{Ovalle2017}, we have examined how the conditions imposed on the individual sources restrict the compactness of the resulting configurations.

\subsection{Order, geometry and the identification of matter}
The order dependence is a consequence of the closure imposed at each step, rather than of the nonlinearity of Einstein's equations alone. Interchanging two additions preserves the enclosed mass but changes the radial pressure by $\eta_1\eta_2(w_2-w_1)(\rho-\rho_s)$. The pressure contribution to the temporal potential then changes the redshift of an interior static emitter [Eq.~\eqref{eq:redshift-order}], while the surface redshift remains unchanged. An increasing order of the slopes maximizes the interior redshift, but need not preserve individual admissibility. The order considered here refers to the construction of static equilibria and not to the formation of the star.

For equal slopes the difference between the effective radial pressures disappears and both metric potentials are independent of the order. Nevertheless, the stresses assigned to the individual sources need not be the same. This result can be appreciated in the Tolman IV configuration with $2M/R=17/25$ discussed in Sec.~\ref{sec:ordered}. For every $N\geq2$, the added sources satisfy the conditions imposed in this work in the prescribed order, whereas reversing the order gives a last source whose tangential pressure exceeds its energy density at the surface. The density, both principal pressures of the effective fluid and the two circular null orbits remain unchanged. Even complete knowledge of the equilibrium geometry would not distinguish these two decompositions. The violation of the dominant energy condition (DEC) in one decomposition does not invalidate the effective fluid or the other decomposition. Identifying physical constituents subject to the DEC therefore requires information beyond the equilibrium metric.

Within the class considered here, any finite sequence can be replaced by a single addition and this, in turn, can be split into arbitrarily many additions without changing the effective energy-momentum tensor. Consequently, if the physical requirements are imposed on the effective variables alone, the range of compactness is independent of $N$. Although equivalent decompositions support the same geometry, the balance of forces within each source need not be the same.

In MGD several sources may be separately conserved~\cite{LasHeras2018}. In the present case, the temporal deformation modifies the force balance of the matter already present. The exchange discussed in Refs.~\cite{Ovalle2019,Ovalle2022,Contreras2022,AndradeEtAl2026} has a vanishing temporal projection in the common static frame. Each divergence measures the net radial momentum transferred to the corresponding source. The total exchange vanishes by conservation of the effective tensor, but the individual forces need not vanish. Moreover, for three or more constituents, knowing the net force on each does not determine the exchange between each pair: a redistribution of pairwise forces leaving every net force unchanged is invisible to these divergence equations. The currents thus characterize the static force balance without specifying a microscopic interaction law.

\subsection{Material restrictions and the maximum compactness}
To understand why a source with a small mass increment can restrict the compactness, let us consider the stellar surface, where the radial pressure of the last source vanishes but its radial gradient need not vanish. The gradient contributes to the tangential pressure required by equilibrium. Equation~\eqref{eq:general-surface} separates this contribution from the gravitational term in the tangential pressure per unit added density. The former is $-w\gamma$, which is nonpositive for the decreasing density profiles considered here. The latter increases with the mass already present when the final compactness is kept fixed. In particular, as the density multiplier before the last addition approaches the final multiplier, the gravitational term approaches $[(1-u)^{-2}-1]/4$. We can thus make the mass of the last source arbitrarily small without making this term vanish. Both the tangential pressure and the density of this source may tend to zero while their ratio remains greater than unity. In such a case the source violates the DEC however small its contribution to the mass. This is why the last source can determine the maximum compactness. The argument relies on the relation we have imposed between the added density and the density already present in the star. It does not extend to an arbitrary dilute constituent.

For a prescribed order we evaluate this last contribution for a particular source. If we allow all permutations, every source must meet the same requirement when introduced last. For Tolman IV this gives the sharp bound $u_2\simeq0.666450445$, decreasing towards the limit in Eq.~\eqref{eq:continuum-limit}. At $N=18$ the condition determining the maximum changes: beyond this point the magnitude of the tangential stress, rather than its outward increase, prevents a further increase in compactness. Interior tests remain essential to establishing attainment.

The bound obtained here differs from the classical compactness inequalities. Buchdahl~\cite{Buchdahl1959} obtained $2M/R\leq8/9$ for isotropic matter with a nonincreasing density. Andr\'easson~\cite{Andreasson2008} relaxed these restrictions by considering matter with nonnegative density and radial pressure satisfying $p_r+2p_t\leq\Omega\rho$, with $\Omega>0$, and obtained $2M/R\leq1-(1+2\Omega)^{-2}$. Karageorgis and Stalker~\cite{KarageorgisStalker2008} derived sharp bounds under different restrictions on the eigenvalues of the Einstein tensor. In these results the restrictions concern the total matter distribution. In our case, the additional restrictions concern the stresses assigned to each source in every permutation of the adopted construction. Hence the limit in Eq.~\eqref{eq:continuum-limit} is a bound for this Tolman IV family and not a universal bound for anisotropic stars.

The decrease of the maximum with $N$ should not be confused with the increase in mass produced by each positive addition at fixed radius. In the latter operation one follows a particular construction, whereas in the former one compares the extrema of different admissible families. At the extremum the density multipliers are equal and approach unity as $N$ increases, while their product approaches the finite value $L_\infty>1$. Thus the individual density increments vanish but the added mass does not. Furthermore, the asymptotic difference $u_N-u_{N+1}=q_\infty/N^2+\mathcal O(N^{-3})$ shows why successive increases in the number of additions have progressively less effect on the maximum.

To interpret the limit of a large number of decouplings, let us consider neutron stars, where the possible coexistence of superfluid neutrons, superconducting protons and an elastic crust motivates descriptions beyond that of a single perfect fluid~\cite{AnderssonComer2021,HaskellSedrakian2018}. Different phases of dense matter may also occur~\cite{Chamel2013}, and an additional gravitating component has been considered in models of dark-matter admixed stars~\cite{Leung2011}. These examples do not imply that each contribution can be represented by one of our sources. In relativistic multifluid theory, particle currents and their conjugate momenta, including the coupling known as entrainment, provide information that is not specified by a decomposition of the equilibrium energy-momentum tensor alone. For instance, Rau and Wasserman~\cite{RauWasserman2020} described neutron-star cores at finite temperature using seven fluids, including normal and superfluid or superconducting components, leptons and entropy. Their variational formulation also accounts for interactions associated with vortices and magnetic flux tubes. Neither these degrees of freedom nor their interaction laws follow from our static decomposition. Nor does a phase transition necessarily introduce an independent fluid. Thus $N$ counts steps in the construction, rather than particle species, material phases or independent dynamical degrees of freedom. The requirement that every permutation be admissible is a restriction of the present problem, not a physical law of neutron-star matter.

In this sense, the limit $N\to\infty$ characterizes the individual stress restrictions when a finite added mass is distributed among increasingly small contributions under the adopted closure. It provides an asymptotic reference for the finite-$N$ bounds, rather than a model of a star with infinitely many constituents. To give this result an astrophysical scale, let us compare the lower bounds on the radius at a fixed gravitational mass $M$. Restoring Newton's constant $G$ and the speed of light $c$, we obtain
\begin{equation}
\Delta R=\frac{2GM}{c^2}\left(\frac{1}{u_\infty}-\frac{1}{u_2}\right).
\label{eq:asymptotic-radius-difference}
\end{equation}
For $M=2M_\odot$, Eq.~\eqref{eq:asymptotic-radius-difference} gives $\Delta R\simeq0.48$ km. We are comparing bounds for different families of equilibrium, not following the evolution of a star as new constituents appear. Whether a comparable sensitivity occurs in realistic neutron-star models remains open; no microscopic equation of state has been specified here.

\begin{figure*}[t]
\centering\includegraphics[width=.98\textwidth]{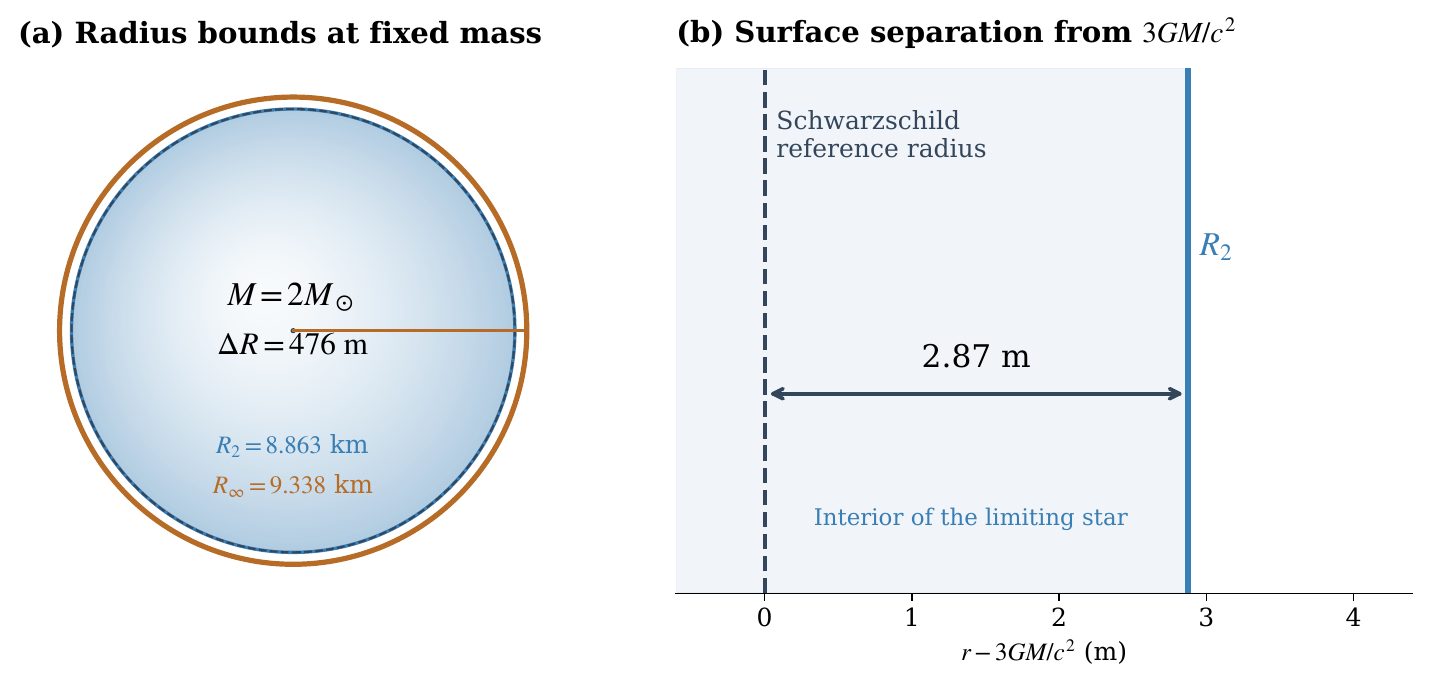}
\caption{Comparison of radius bounds at a fixed reference mass $M=2M_\odot$. (a) Radii corresponding to $u_2$ and $u_\infty$; (b) enlargement of the difference between the former radius and $3GM/c^2$. The Schwarzschild photon radius is a reference scale and does not belong to the exterior of either limiting star. These are comparisons of bounds, not a stellar evolutionary sequence.}
\label{fig:ped-radii}
\end{figure*}

Figure~\ref{fig:ped-radii} displays the two relevant radial scales.

\subsection{Optical properties and the role of the seed}
The proximity of the two-source bound to $2/3$ has a direct geometrical consequence. Since $R>3M$, the Schwarzschild photon radius does not belong to the exterior of the star. In the interior, however, a circular null orbit satisfies $r=3m(r)+4\pi r^3\widetilde p_r(r)$; the radial pressure contributes in addition to the enclosed mass. It is therefore necessary to examine the interior optical potential separately. For the Tolman IV construction the inequality established in Sec.~\ref{sec:optical} excludes an interior stationary point of this potential below the optical threshold. Together with the compactness bound, this excludes circular null orbits throughout the simultaneously admissible configurations with $N\geq2$. The exclusion does not depend on the numerical proximity of the sharp bound to $2/3$, since the threshold itself is ruled out by the surface inequalities. The corresponding sharp surface redshift is approximately $0.731489321$. At the same reference mass used in Eq.~\eqref{eq:asymptotic-radius-difference}, the radius $2GM/(u_2c^2)$ exceeds the Schwarzschild photon radius $3GM/c^2$ by about three metres.

The physical significance of the individual monotonicity condition becomes particularly clear if we relax it. With two identical additions and $2M/R=0.667$, both sources satisfy the DEC and the total tangential pressure decreases outwards. Nevertheless, the tangential pressure of the second source increases within the outermost $0.61\%$ of the stellar radius (Sec.~\ref{sec:monotonicity}). Allowing this local increase admits a configuration above the optical threshold that would otherwise be excluded by the individual tangential monotonicity condition. The regular interior then admits a circular null orbit in addition to the exterior one at $3M$. There is no ambiguity concerning the order in this example. The DEC bounds the magnitude of the stress but does not prescribe the sign of its radial derivative. Hence a condition on the radial distribution of an individual stress, not apparent in the monotonic effective pressure, can determine whether the admissible family reaches the optical threshold. This is not a statement about dynamical stability, which cannot be established by the existence or absence of these orbits alone.

For an ultracompact star matched to the Schwarzschild exterior, the exterior circular null orbit has the same critical impact parameter, $3\sqrt{3}M$, as that of a Schwarzschild black hole of equal mass. This does not imply that the two objects produce the same image. A ray reaching the stellar surface may be absorbed, reflected or re-emitted, whereas a ray crossing an event horizon cannot return to a distant observer. The optical geometry and the interaction of radiation with matter must therefore be distinguished. The same distinction arises when comparing the material decompositions studied here. If the metric is fixed, the surface redshift and the deflection of light along exterior vacuum trajectories are identical, irrespective of the distribution of stresses among the sources. Even an exact measurement of such observables cannot establish the individual DEC. This degeneracy is intrinsic to the equilibrium inverse problem and need not persist for observables involving the material response or radiative properties of the constituents.

In order to understand the dependence on the seed, let us examine the density gradient at the stellar surface. For a fixed seed satisfying the sufficient interior conditions of Sec.~\ref{sec:strict-seeds}, Eq.~\eqref{eq:seed-limiting-bound} shows that a larger value of $\gamma$ permits a larger limiting compactness. The negative radial pressure gradient of the last source then compensates a larger part of the gravitational term in its surface tangential pressure. The value of $\gamma$ alone, however, tells us neither whether the pressures are acceptable away from the surface nor how stiff the microscopic equation of state is.

An example is provided by the first family of anisotropic seeds discussed in Sec.~\ref{sec:seed-dependence}. In this case we obtain ultracompact configurations for both orders of the sources while keeping the Schwarzschild exterior, in contrast with the model of Ref.~\cite{CarrascoUltra2021}. Thus the bound obtained for Tolman IV depends on the choice of the seed. In passing from one solution to the other we have changed the geometry as well as the stresses, so we cannot ascribe the difference solely to the anisotropy. Other constitutive models, including relativistic elasticity~\cite{Alho2022Bounds}, have their own compactness ranges. The second family shows that optimization over seeds can erase the strict gap between consecutive maxima, even when every fixed seed has a strict gap. Equality for a fixed seed with persistently distinct slopes remains open under the hypotheses of Sec.~\ref{sec:equality}.

\subsection{From static equilibrium to material response}
The existence of circular null orbits in some of the configurations raises further questions concerning their optical properties. A systematic study of the stability of the circular null orbits, the trapping of radiation and the strong gravitational lensing of these configurations would complement the equilibrium analysis. In particular, stable trapping is relevant to the long-lived perturbations discussed in Refs.~\cite{Cardoso2014,Cunha2017}, although those results do not establish an instability of the specific material models constructed here. The calculation of images would additionally require assumptions about emission, absorption and the boundary conditions for radiation.

The distinction between effective sources and physical constituents is also relevant to pulsar glitches, commonly interpreted in terms of angular momentum exchange involving a superfluid component~\cite{HaskellMelatos2015}, and to the multifluid response probed by stellar oscillations and tidal interactions~\cite{AnderssonMultimessenger2021}. The static radial momentum exchange obtained here must not be identified with the angular momentum exchange in a rotating star. These phenomena nevertheless motivate investigating whether a given decomposition can be embedded in a relativistic multifluid model with specified particle currents, constitutive relations and interaction laws.

The distinction between a static decomposition and a set of independent material degrees of freedom~\cite{VertogradovVaidya2022,AnderssonComer2021,Leung2011} becomes particularly important when the equilibrium is perturbed. Consider, for instance, model IV in Table~\ref{tab:order_examples}. In one order each addition contributes $\rho/8$, whereas in the other the contributions are $\rho/9$ and $5\rho/36$. Both distributions are admissible and support exactly the same equilibrium. Would the two configurations also have the same frequencies of radial oscillation? To answer this question we need to specify how the density and the two pressures of each source change under a radial displacement. The response of the effective tangential pressure need not be the same in two decompositions with identical unperturbed stresses, particularly if the constituents can move relative to one another. Nor do the static interaction currents determine their perturbations. The answer depends on the constitutive response of each source and on the law governing the perturbed exchange of momentum~\cite{ChicaizaCracking2025,SantanaPulsations2026}. A dynamical model must specify these relations, the allowed displacements and the corresponding boundary conditions~\cite{Kain2020,Lin2008,Gleason2022}. Only then can the radial spectrum be used to investigate whether the two equilibria are dynamically distinguishable. The equilibrium stresses alone do not determine the restoring forces associated with a material displacement.

The identification of the sources raises a further question when successive gravitational decouplings are applied to theories in which some effective sources arise from corrections to the field equations rather than from additional matter. The studies of Tolman IV in Refs.~\cite{CasadioQuantum2025,MauryaTelloRastall2020} provide a motivation for examining this problem. In a modified theory admitting an Einstein-like representation, the geometric corrections may be included in an effective energy-momentum tensor. However, the conservation of this total tensor does not imply the separate conservation of its constituents. Nor is there a priori a reason to impose the same material acceptability conditions on a geometric correction as on a fluid. The dependence on the order of the deformations and the corresponding bounds on compactness would therefore have to be examined with the field equations, conservation laws and junction conditions of the particular theory. We leave this problem for future work.

\section{Conclusions}
\label{sec:conclusions}
In this work we have studied the equilibrium of static and spherically symmetric configurations obtained by successive extended gravitational decouplings. For each additional source we have imposed a proportional density mimic constraint and an affine equation of state for the radial pressure, distinguishing the physical acceptability of the effective matter from that of its individual sources.

We have found that the mass function is independent of the order in which the sources are introduced, whereas the radial pressure and the temporal metric potential generally are not. For equal radial slopes, different orders lead to the same equilibrium geometry, although the individual tangential stresses may differ. Consequently, the physical acceptability of the effective matter does not ensure that of each of its sources. Furthermore, the interaction currents describe an exchange of radial momentum with no energy transfer as measured in the common static frame.

For the Tolman IV seed family, imposing the individual material conditions in every permutation leads to a sharp maximum compactness that decreases from $u_2\simeq0.666450445$ towards $u_\infty\simeq0.632494039$. The restriction arises from the tangential pressure of the last source and persists even when its contribution to the mass becomes small. Under these conditions, the configurations with $N\geq2$ do not admit circular null orbits. This conclusion may change when admissibility is restricted to a prescribed order or when the monotonicity condition on the individual tangential pressures is relaxed. The analysis of anisotropic seeds further shows that the compactness bounds depend on the seed and that strict decrease need not persist after optimization over a family of seeds.

Finally, we would like to point out that the number of gravitational decouplings should not be identified with the number of physical constituents of a star. Although different distributions of the individual stresses may support the same equilibrium geometry, their identification with actual stellar matter requires independent constitutive and interaction laws. Such information is also necessary to determine their response to perturbations and, consequently, the dynamical stability of the configurations.

\appendix
\small
\section{Surface inequalities and optical properties}\label{ap:surface-optical}
\subsection{Sharp global bound for simultaneous admissibility}\label{sec:global-bound}
\paragraph{Relation to the physical variables.}
To perform the polynomial sign checks, we now set
\begin{align*}
 x&=r^2/R^2,\qquad a=A^2/R^2,\\
 \mathcal R(x)&=k^2R^2\rho(r),\quad
 \mathcal P(x)=k^2R^2p(r).
\end{align*}
For Tolman IV, $C^2=A^2+3R^2$ gives
\begin{align}
e^{-\mu(r)}&=\frac{(a+3-x)(a+x)}{(a+3)(a+2x)},\\
\mathcal R(x)&=\frac{3(2a^2+3ax+3a+2x^2+2x)}{(a+3)(a+2x)^2},\\
\mathcal P(x)&=\frac{3(1-x)}{(a+3)(a+2x)},\\
\mathcal R_s&=\mathcal R(1)=\frac{6(a+1)}{(a+2)(a+3)}.
\end{align}
For a density multiplier $v$ and radial coefficient $W$, set $P_W=\mathcal P+W(\mathcal R-\mathcal R_s)$ and $E_v=1-2vm_0(r)/r$. The dimensionless form of Eq.~\eqref{eq:ptmass} is
\begin{align*}
 \mathcal T(v,W;x)&=k^2R^2p_t(r;v,W)\\
 &=P_W+x\partial_xP_W\\
 &\quad+\frac{1-E_v+xP_W}{4E_v}(v\mathcal R+P_W).
\end{align*}
Here $\partial_x=(R^2/2r)\partial_r$, with the continuous limit at the center. In particular, $\partial_x\mathcal T(v,W;1)=k^2R^3p_t'(R;v,W)/2$, with the prime denoting the radial derivative. We use the dimensionless surface functions $\mathsf S=k^2R^2 S$, $\mathsf D=(k^2R^3/2)D$, $\mathsf F_N=k^2R^2 F_N$ and $\mathsf G_N=(k^2R^3/2)G_N$, where $S,D,F_N,G_N$ retain their dimensional definitions in Sec.~\ref{sec:main-bound}. These positive factors preserve all sign and root tests. The pressure per unit density multiplier in the polynomial checks below is $Z_j=k^2R^2p_{tj}/(L_j-L_{j-1})$. The remaining two tests use $\mathcal R-Z_j$ and $-\partial_xZ_j$.

\paragraph{Surface tests.}
For two additions take $a>0$, $\eta_i>0$, $0\le w_i\le1$ and a common pressure-free surface. We optimize over both ratios and both slopes subject to the angular tests in both permutations.

Write $L=(1+\eta_1)(1+\eta_2)$ and $l=\max(1+\eta_1,1+\eta_2)$. If both orderings are admissible, the ordering with intermediate factor $l\ge\sqrt L$ must be admissible. At fixed $a$, introduce the surface functions
\begin{align}
\mathsf S(L)&=\mathcal T(L,L-1;1),\\
\mathsf D(L)&=\partial_x\mathcal T(L,L-1;1),
\end{align}
where the $x$ derivative is taken before evaluation at $x=1$. Let $W_b$ denote the intermediate pressure coefficient and $w$ the last slope, so $W_b\le l-1$ and $W=W_b+(L-l)w$. Since $\mathcal T(L,W;1)$ is affine in $W$ with coefficient $\partial_x\mathcal R(1)<0$ independent of $L$, the last sector's surface pressure is at least $\mathsf S(L)-\mathsf S(l)$. At the same boundary the density added in this step is $(L-l)\mathcal R_s$. For the derivative, define $\mathsf C(L)=-\partial_W\partial_x\mathcal T(L,W;1)$. Direct differentiation gives
\begin{align}
\mathsf C(1)&=\frac{3(20a^3+32a^2+25a+10)}{2(a+1)(a+2)^3(a+3)},\\
\mathsf C'(L)&=\frac{3(4a+5)(5a+2)}{2(a+2)^3(a+3-2L)^2}.
\end{align}
Both are positive in the regular domain. The last sector's surface derivative is exactly
\begin{align}
&\mathsf D(L)-\mathsf D(l)+[\mathsf C(L)-\mathsf C(l)](l-1-W_b)\nonumber\\
&\hspace{12mm}+\mathsf C(L)(L-l)(1-w),
\end{align}
and is therefore bounded below by $\mathsf D(L)-\mathsf D(l)$. The last sector's dominant-energy and monotonicity tests require
\begin{equation}
 \frac{\mathsf S(L)-\mathsf S(l)}{L-l}\le\mathcal R_s,\qquad
 \frac{\mathsf D(L)-\mathsf D(l)}{L-l}\le0.\label{eq:secant-constraints}
\end{equation}
Moreover,
\begin{align}
 \mathsf S''(L)&=\frac{6(a+1)(a+3)}{(a+2)(a+3-2L)^3},\\
 \mathsf D''(L)&=\frac{6K(a,L)}{(a+2)^3(a+3-2L)^4},\\
 K(a,L)&=a^5+a^4+3a^3+11a^2+8a\nonumber\\
 &\quad +(L-1)\big(4a^4+51a^3+144a^2\nonumber\\
 &\hspace{26mm}+155a+54\big).
\end{align}
Thus both functions are strictly convex for $a>0$ and $1\le L<(a+3)/2$. Secant slopes are strictly increasing in each endpoint. A necessary relaxation of Eq.~\eqref{eq:secant-constraints} is
\begin{align}
 F(a,L)&=\frac{\mathsf S(L)-\mathsf S(\sqrt L)}{L-\sqrt L}-\mathcal R_s\le0,\\
 G(a,L)&=\frac{\mathsf D(L)-\mathsf D(\sqrt L)}{L-\sqrt L}\le0.
\end{align}
The relaxation applies without assuming equal mimic factors or slopes in the original system.

\paragraph{Global exclusion.}
For a fixed $a$, both relaxed constraints increase strictly with $L$. Take $U=0.666450446$ exactly. To exclude all $u\ge U$, it suffices to examine $\bar L=U(a+3)/2$ whenever $\bar L\ge1$. If $\bar L<1$, then $0<a<2/U-3<10^{-3}$. In this case the limiting first constraint is already positive:
\begin{equation}
 \mathsf S'(1)-\mathcal R_s=-\frac{3(2a^3+11a^2+9a-2)}{(a+1)(a+2)^2(a+3)}>0.
\end{equation}
In the remaining case put $\zeta=\sqrt{\bar L}\ge1$ and $a=2\zeta^2/U-3$. After cancellation, the two rational functions $F,G$ each have a numerator with exactly one real root above $\zeta=1$, verified by exact Sturm root counting. The denominators have no roots there. The first is positive below its root $\zeta_F$ and negative above it; the second is negative below $\zeta_G$ and positive above it. With exact rational separator $\zeta_s=1.1218941608$, the certificates give $\zeta_G<\zeta_s<\zeta_F$. Hence $F\le0$ and $G\le0$ cannot both hold. This excludes every $u\ge U$, including arbitrarily unequal positive mimic factors. The limiting case $\zeta=1$ is excluded by the small-$a$ argument.

\paragraph{Sharpness and uniqueness of the extremizer.}
For the lower endpoint $u_-=0.666450445$, take $\eta_1=\eta_2=0.12189415962$, $w_1=w_2=1$ and $a=2(1+\eta_1)^2/u_--3$. Exact root counting verifies all six strict angular inequalities in each order. Thus the supremum lies in the closed interval $[u_-,U]$. For $u\in[u_-,U]$ set $L=\zeta^2$, $a=2\zeta^2/u-3$. Let $A(\zeta,u)$ and $B(\zeta,u)$ be the primitive slope polynomials obtained from the numerators of $F$ and $G$ with the signs chosen to agree with $F$ and $G$ on this domain. Their degrees in $\zeta$ are five and nine, respectively. Exact Bernstein coefficient signs in $u$ for the coefficients of $A(1+y,u)$ and $B(1+y,u)$ give precisely one Descartes sign variation in each polynomial throughout the interval. The signs at $\zeta=1$ and at infinity are opposite, so their unique positive-$y$ roots are simple and continuous functions of $u$. Both roots lie strictly in the rational interval $(1.12189415,1.12189417)$ by uniform endpoint sign tests. The resultant with respect to $\zeta$ is, up to a nonzero constant,
\begin{equation}
 u^{18}(u-1)^6(2u-1)\,P_{19}(u),
\end{equation}
where the degree-19 polynomial is specified in Appendix~\ref{app:critical-poly}. Its Sturm count on $[u_-,U]$ is one. The ordering of the roots reverses between the two endpoints: $\zeta_F<\zeta_G$ at $u_-$ and $\zeta_F>\zeta_G$ at $U$. There is consequently a unique crossing $u_*$ in this interval, defined exactly by the isolated zero of $P_{19}$. For $u_*<u\le U$ the surface constraints are incompatible; all higher compactnesses are excluded by the global argument.

To certify sharpness, choose the symmetric factors $\eta_1=\eta_2=\zeta-1$ and $w_1=w_2=1$. In the above rational box of $(\zeta,u)$, exact polynomial Bernstein bounds certify the four nonactive angular functions (the three first-sector tests and positivity of the second-sector tangential pressure) on $[0,1]$. If $f_5$ denotes the second-sector density minus tangential pressure and $f_6$ its negative tangential-pressure derivative, the same method proves positivity of the rational functions
\begin{equation}
 \frac{f_j(x)-f_j(1)}{1-x},\quad j=5,6,
\end{equation}
with removable endpoint singularities canceled. Hence the last two inequalities are attained first at the surface throughout this box. For $u<u_*$ in the isolated interval we may take any $\zeta_F<\zeta<\zeta_G$. Both inequalities are then strict at the surface and the preceding bounds extend them to the whole interior. At $u_*$ the two roots coincide at $\zeta_*$. The two functions in question now vanish only at the surface and remain positive inside the star. The remaining four inequalities are strict everywhere. Thus $u_*$ is the exact supremum of strict angular admissibility and the maximum when the weak surface inequalities are permitted.
\begin{align}
 u_*&\simeq0.666450445182895135,\\
 \zeta_*&\simeq1.121894159620360403,\\
 a_*&\simeq0.777164572363253.
\end{align}
Strict convexity in Eq.~\eqref{eq:secant-constraints} implies that equality at the maximum forces $l=\sqrt L$. The last derivative inequality then forces both slope deficits to vanish, since $\mathsf C(L)>\mathsf C(l)>0$. The weak extremizer is therefore unique in the dimensionless parameter space, apart from operator relabeling: $\eta_1=\eta_2=\zeta_*-1$, $w_1=w_2=1$. Interchanging the two sources therefore leaves the geometry unchanged at the maximum. As we approach $u_*$ from below within the certified interval, all the inequalities remain strict. By continuity we may choose two unequal slopes sufficiently close to unity at each of these compactnesses. If we require the two orders to give different geometries, we thus obtain the same supremum, although no member of this restricted class attains it.

In Appendix~\ref{app:methods} we give the algebraic sign tests and the interval procedure used in the interior. To determine the global maximum we did not need to classify the lower critical branches. Their topology and uniqueness for arbitrary fixed mimic factors remain undetermined. In particular $u_*<2/3$ implies $R>3M$ for every simultaneously admissible sphere in this two-step family, so the Schwarzschild exterior contains no photon sphere. The interior optical structure is addressed separately in Sec.~\ref{sec:optical}. No claim concerning microscopic matter or dynamics is made.

\paragraph{Sign of the optical potential derivative.}
In this calculation $H(x)$ denotes the quantity $H(r)$ of Sec.~\ref{sec:optical} evaluated at $r=R\sqrt{x}$. Hence $H(x)=3E_L-1-xP_W$.
In order to determine the sign of $H$ throughout the configuration, we use the explicit form of the Tolman IV solution. Set $L_c=(a+3)/3$ and $K=(a+2)(a+3)(a+2x)^2$. Direct substitution of the Tolman IV functions yields
\begin{align}
 H(x)={}&\frac{2a(1-x)A_o}{K}
 +\frac{6x(L_c-L)B_o}{K}\nonumber\\
 &+x(L-1-W)(\mathcal R-\mathcal R_s),\label{eq:optical-gap}\\
 A_o={}&a^3+5a^2+6a+2ax(4-x)+12x,\\
 B_o={}&a^3+6a^2+6a+2ax(4-x)+8x.
\end{align}
Both polynomials are positive for $a>0$ and $0\leq x\leq1$, as is $K$. The density difference is nonnegative, vanishing only at the boundary. If $u<2/3$, then $L<L_c$: the first term in Eq.~\eqref{eq:optical-gap} is strictly positive for $x<1$, and the second is strictly positive at $x=1$. It follows that $H>0$ from the center to the surface. For $u=2/3$ the first term still gives $H>0$ for $x<1$, whereas $H(1)=0$. The circular null orbit therefore lies at the stellar surface. Finally, for a regular solution with $u>2/3$, the values $H(0)=2$ and $H(1)=2-3u<0$ have opposite signs. By continuity there is at least one circular null orbit inside the star, besides the Schwarzschild photon sphere in the exterior. The latter case is a statement about the regular geometry, not a claim of sectorwise admissibility.

\subsection{Analytical exclusion of the optical threshold}\label{ap:optical-exclusion}
At $u=2/3$ set $\zeta=\sqrt L=1+y$, so $a=3\zeta^2-3$ and $y>0$. Substituting into the relaxed surface secants of Appendix~\ref{sec:global-bound} gives
\begin{align}
 F&=\frac{P(y)}{\zeta^2(3\zeta-2)(3\zeta^2-1)^2},\\
 G&=\frac{J(y)}{\zeta^3(3\zeta-2)^2(3\zeta^2-1)^3},
\end{align}
where
\begin{align*}
 P(y)&=2-6y-69y^2-108y^3-90y^4-27y^5,\\
 J(y)&=-10-28y+363y^2+2649y^3\\
 &\quad+10899y^4+27513y^5+34182y^6\\
 &\quad+21141y^7+6318y^8+729y^9.
\end{align*}
Both denominators are positive. The polynomial $P$ decreases strictly for $y\ge0$. The polynomial $J$ has exactly one positive root by Descartes' rule of signs and the opposite signs at zero and positive infinity. Take the exact rational separator $y_s=61/500$. Direct substitution gives
\begin{align*}
 P(y_s)&=\frac{757021054873}{31250000000000}>0,\\
 J(y_s)&=\frac{149784915116365327017789}{1953125000000000000000000}>0.
\end{align*}
For $0<y\le y_s$, $P(y)>0$; for $y\ge y_s$, $J(y)>0$. Thus $F\le0$ and $G\le0$ are incompatible at the optical threshold. Strict increase of the secants at fixed seed excludes all larger compactnesses. Merging extends the exclusion to every $N\ge2$. This proof uses neither a root approximation nor a finite-length table.

\subsection{Radial tests for the prescribed order}\label{ap:ordered}
Set $a=3/4$ in the profiles of this appendix and write $T(v)=\mathcal T(v,v-1;x)$. Since $2m_0/r$ increases outwards, $E_v\ge1-17/25>0$ for $1\le v\le51/40$. The seed pressure is $\mathcal P$, with $\mathcal P(1)=0$, $\mathcal P_x<0$ and $\mathcal R-\mathcal P>0$. Define
\begin{align*}
 B(v)&=\partial_v T(v),\qquad 1\le v\le51/50,\\
 Z&=\frac{T(51/40)-T(51/50)}{51/40-51/50}.
\end{align*}
For $f=B(v),Z$ check $f$, $\mathcal R-f$ and $-\partial_x f$ on $0\le x\le1$. Cancel each fraction and orient its denominator positively at the center. The numerator and denominator degrees in $(x,v)$ for the first three tests are
\begin{gather*}
 (7,2)/(7,2),\quad(7,2)/(7,2),\quad(8,3)/(10,3).
\end{gather*}
For $Z$ the corresponding radial degrees are $7/7$, $7/7$ and $10/12$. The transformation of Appendix~\ref{app:methods} gives strictly positive coefficients throughout, with $176$ entries for $B$ and $56$ for $Z$, including denominators and without subdivision. Every earlier normalized pressure is an average of $B$ over a subinterval of $[1,51/50]$. All three signs survive averaging. The last pressure per unit increment is $Z$. The radial tests follow from $\mathcal R-\mathcal R_s$.

Finally the optical function is
\begin{equation*}
 H(x)=\frac{96x^3-1216x^2+549x+450}{1600x^2+1200x+225}.
\end{equation*}
The numerator is strictly concave on $[0,1]$, positive at zero and negative at unity. Its unique interior zero lies between $92/100$ and $93/100$ by substitution.

\subsection{Sign tests for the two identical additions}\label{ap:monotonicity}
For Sec.~\ref{sec:monotonicity} take $a=2121/2668$, $z=9/8$ and $T(v)=\mathcal T(v,v-1;x)$. Write $D_j=T(z^j)-T(z^{j-1})$ and $d_j=z^j-z^{j-1}$. After cancellation, the numerators and denominators of
\begin{gather*}
 E_{z^j},\quad -\partial_x T(z^j)\quad (j=0,1,2),\\
 D_j,\quad d_j\mathcal R-D_j\quad (j=1,2),\qquad
 -\partial_x D_1
\end{gather*}
have no roots on $[0,1]$ by Sturm counting. All these functions are positive at $x=0$. For $\partial_xD_2$ the denominator has no zero, the numerator has one, and the endpoint signs are negative and positive, respectively. In particular,
\begin{equation*}
 \partial_x D_2(1)=
 \frac{6130689750833769049649}{2411303413608137466657000}.
\end{equation*}
The same count gives one zero of $3E_{z^2}-1-xP_{z^2-1}$ with no pole. The respective roots of the pressure derivative and the optical function lie in $(0.98795278,0.98795280)$ and $(0.99793601,0.99793602)$, as follows by substitution at the rational endpoints.

\section{Sharp compactness bounds for finite sequences}\label{ap:finite}
\subsection{Crossings and tangencies}\label{sec:finite-exact}
For $3\le N\le20$ we use the dimensionless divided differences $\mathsf F_N,\mathsf G_N$ defined in Appendix~\ref{sec:global-bound}. For $3\le N\le17$ let $(\zeta_N,U_N)$ be the isolated solution of
\begin{equation}
 \mathsf F_N(\zeta_N,U_N)=\mathsf G_N(\zeta_N,U_N)=0.
 \label{eq:finite-cross}
\end{equation}
For $N=18,19,20$, the defining system is instead
\begin{align}
 \mathsf F_N(\zeta_N,U_N)&=0,&\partial_\zeta\mathsf F_N(\zeta_N,U_N)&=0,
 \label{eq:finite-tangency}
\end{align}
and $\mathsf G_N(\zeta_N,U_N)<0$. Here the derivative is taken at fixed $u$. We establish that $u_N=U_N$ for every one of these integers, with a unique weak extremizer, given by $a_N=2\zeta_N^N/U_N-3$, $\eta_i=\zeta_N-1$ and $w_i=1$. Thus the last added sector simultaneously saturates angular DEC and angular monotonicity at its surface for $2\le N\le17$, whereas only DEC saturates for $18\le N\le20$.

\paragraph{Isolation of the root.}
A numerical root supplies the center of a small box. We still have to prove that the box contains an exact root and that it contains only one. For this purpose we turn the root problem into a fixed-point problem. The Jacobian inverse is evaluated once at the center and held fixed throughout the box.

Table~\ref{tab:finite-exact} specifies rational centers of closed square isolation boxes in $(\zeta,u)$ of half-width $h=10^{-15}$. Use the following polynomial form in both regimes. First cancel the two rational secants in $(a,L,l)$, including the subtraction of $\mathcal R_s$ in the DEC test. For each numerator of degree $m$ in $a$, substitute $a=2\zeta^N/u-3$, $L=\zeta^N$, $l=\zeta^{N-1}$ and multiply by $u^m$. Remove the largest common monomial in $u,\zeta$ from its terms. Denote the resulting polynomials by $\mathscr P,\mathscr Q$, oriented to agree in sign with $\mathsf F_N,\mathsf G_N$. The removed factors are nonzero on the boxes. At a zero of $\mathscr P$, the tangency equation is unchanged by this rescaling. We accordingly take $\mathbf f=(\mathscr P,\mathscr Q)$ at a crossing and $\mathbf f=(\mathscr P,\partial_\zeta\mathscr P)$ at a tangency.

We denote the pair of unknowns by $z=(\zeta,u)$, the center given in the table by $z_0=(\zeta_0,\bar u)$ and the Jacobian by $\operatorname{Jac}\mathbf f$. We set $Y=[\operatorname{Jac}\mathbf f(z_0)]^{-1}$ and let $I$ be the identity matrix. We retain all the digits given in the table and use interval arithmetic to evaluate each term of the expanded polynomials and their derivatives. For a term $\alpha_{ij}\zeta^i u^j$ use the powers of the endpoints of each positive interval and reverse the bounds for $\alpha_{ij}<0$. Enclose the inverse at the center only, using the two-by-two adjugate formula. With outward rounding at 240 bits the 18 boxes give
\begin{align}
 \sup\|I-Y\operatorname{Jac}\mathbf f\|_\infty&<1.19\times10^{-10},\\
 \|Y\mathbf f(z_0)\|_\infty&<4.91\times10^{-25}.
\end{align}
The matrix norm is the maximum absolute row sum. The largest bounds occur at $N=17$ and $N=14$, respectively. Multiplying the first bound by $h$ and adding the second gives less than $h$. Hence $z\mapsto z-Y\mathbf f(z)$ maps the closed box into itself and is a contraction. Its unique fixed point solves the original system there. This local argument leaves open the possibility of other admissible seeds, which we examine next.

\paragraph{Uniqueness at fixed compactness.}
A unique root in a small box does not preclude another feasible component at a distant value of $\zeta$. Descartes' rule bounds the number of positive roots by the number of sign changes, with multiplicity. One variation and opposite endpoint signs give exactly one root. Two variations are exhausted by a known double root.

 For the crossing problem choose the rational cut $\zeta_+=\zeta_0+10^{-6}$, where $\zeta_0$ is the tabulated center. At every $u$ in the isolation interval, the numerator of $\mathsf G_N(1+y,u)$ has one Descartes sign variation for $y>0$, and the numerator of $\mathsf F_N$ transformed from $(1,\zeta_+)$ to $(0,\infty)$ has one variation. For the cleared numerator $\mathscr P$ of degree $d$ in $\zeta$, expand $(1+y)^d \mathscr P((1+\zeta_+ y)/(1+y),u)$ in powers of $y$. To check uniformity, collect each coefficient as a polynomial in $u$ and sum the rational monomial intervals on $[\bar u-h,\bar u+h]$. Every nonzero coefficient has a fixed nonzero sign. The endpoint signs are $\mathsf F_N(1,u)>0$, $\mathsf F_N(\zeta_+,u)<0$, $\mathsf G_N(1,u)<0$ and $\mathsf G_N(\zeta_+,u)>0$. Thus at $u=U_N$ the two roots coincide at $\zeta_N$; the DEC constraint fails for $1\le \zeta<\zeta_N$, and the derivative constraint fails for $\zeta>\zeta_N$.

\paragraph{Multiplicity of the root at a tangency.}
For the three tangency rows the same test on the numerator of $\mathsf G_N(1+y,u)$ gives one sign variation, with $\mathsf G_N(1,u)<0$ and $\mathsf G_N(\zeta_+,u)>0$. The cut values are given separately in Table~\ref{tab:finite-cuts}. The transformed DEC numerator on $(1,\zeta_+)$ has exactly two variations, uniformly on the isolation interval. Its double root $\zeta_N$ exhausts the possible positive roots in the transformed domain, counted with multiplicity. Since $\mathsf F_N(1,U_N)>0$, it is positive everywhere on $[1,\zeta_+]$ except at $\zeta_N$; the constraint $\mathsf G_N\le0$ excludes $\zeta\ge \zeta_+$. At the root itself the derivative margin is strict. The fixed-$a$ strict increase of the relaxed secants with $L$, established in Appendix~\ref{sec:global-bound}, excludes every $u>U_N$ in either regime. If $U_N(a+3)/2<1$, then $0<a<2/U_N-3$ and the positive limiting first DEC constraint $\mathsf S'(1)-\mathcal R_s$ excludes that region; the cubic in Appendix~\ref{sec:global-bound} has negative sign throughout this interval for each of the tabulated $U_N$. These tests establish global upper bounds over arbitrary positive factors and slopes.

For clarity, the comparison at fixed $a$ is between the relaxed last-sector secants, not between the individual stresses of two arbitrary decompositions. For either strictly convex surface function $K=\mathsf S,\mathsf D$, write
\begin{equation}
 J_K(L)=\int_0^1 K'\big((1-s)L^{1-1/N}+sL\big)\,\dd s.
\end{equation}
At fixed seed its derivative is
\begin{align}
 J_K'(L)&=\int_0^1 K''\big((1-s)L^{1-1/N}+sL\big)\nonumber\\
 &\quad\times\big[(1-s)(1-1/N)L^{-1/N}+s\big]\,\dd s>0.
\end{align}
The formula extends to $L=1$ by continuity. This proves the strict comparison used in Sec.~\ref{sec:main-bound} whenever $\bar L=U_N(a+3)/2>1$. Decreasing $L$ increases the radial metric coefficient, so the comparison stays regular. For $\bar L\le1$ the first-step DEC exclusion in the same section applies.

\begin{table*}[!htbp]
\caption{Rational centers of the isolated algebraic extrema. Each center is an exact terminating decimal; the half-width in both coordinates is $10^{-15}$. Equations~\eqref{eq:finite-cross} and \eqref{eq:finite-tangency} distinguish the two active-constraint regimes.}\label{tab:finite-exact}
\begin{ruledtabular}
\begin{tabular}{rlll}
$N$ & $\zeta_0$ & $\bar u$ & Active surface constraints\\\hline
3 & 1.07410123028926731010852 & 0.6538254531028979158848739 & DEC and monotonicity\\
4 & 1.052953473921633506650477 & 0.647874044877228330553963 & DEC and monotonicity\\
5 & 1.041134471009926125853186 & 0.6444459912257673739329518 & DEC and monotonicity\\
6 & 1.033609131010634341624067 & 0.6422243760043515411738522 & DEC and monotonicity\\
7 & 1.028403745953704300476617 & 0.640669704503730430425616 & DEC and monotonicity\\
8 & 1.024591057796406168600369 & 0.6395215908102941706581156 & DEC and monotonicity\\
9 & 1.021679039527334035644148 & 0.638639312442756539996095 & DEC and monotonicity\\
10 & 1.019382700000966850060992 & 0.6379402682138867264158197 & DEC and monotonicity\\
11 & 1.017525675606267157351659 & 0.6373728209528392889092904 & DEC and monotonicity\\
12 & 1.015993026659839799410236 & 0.6369030482040405668151897 & DEC and monotonicity\\
13 & 1.01470666020286008695332 & 0.6365077530657769935355238 & DEC and monotonicity\\
14 & 1.01361167084567878413107 & 0.6361705392347504990310092 & DEC and monotonicity\\
15 & 1.012668334651212701058119 & 0.6358794908280261408459451 & DEC and monotonicity\\
16 & 1.011847204131973949838622 & 0.6356257408209201315558039 & DEC and monotonicity\\
17 & 1.011125988622297434216331 & 0.6354025550941084678563044 & DEC and monotonicity\\
18 & 1.010361949353892196655089 & 0.6352053524536440653880298 & DEC\\
19 & 1.009605325951583156589066 & 0.6350325771760136921029665 & DEC\\
20 & 1.008948694233714491354281 & 0.6348803055085779153950354 & DEC\\
\end{tabular}
\end{ruledtabular}
\end{table*}
\begin{table}[t]
\caption{Rational cuts and last-sector derivative secants at the tangency extrema. The intervals for $\mathsf G_N$ are rounded outward.}\label{tab:finite-cuts}
\setlength{\tabcolsep}{3pt}
\begin{ruledtabular}
\begin{tabular}{rll}
$N$ & $\zeta_+$ & $\mathsf G_N(\zeta_N,U_N)$\\\hline
18 & 1.0104884710113669023 & $(-.008674,-.008673)$\\
19 & 1.0099190669177351689 & $(-.022952,-.022951)$\\
20 & 1.0094081446182602871 & $(-.035610,-.035609)$\\
\end{tabular}
\end{ruledtabular}
\end{table}

The change of regime can be seen by following the DEC tangency on either side of the transition. At $N=17$ this candidate gives $u\simeq0.635403026$, only $4.71\times10^{-7}$ above the admissible crossing, but $\mathsf G_{17}\simeq0.007559>0$. The last tangential pressure would increase near the surface. At $N=18$ the tangency gives $\mathsf G_{18}\simeq-0.00867346$, so the surface monotonicity condition holds strictly. The sign of the pressure gradient distinguishes these nearby candidates.

\paragraph{Interior sufficiency and uniqueness.}
For each algebraic root choose equal factors $\zeta_N$ and unit slopes. All permutations then coincide. An interval certificate for every added sector can be expressed entirely in polynomials without high-degree elimination in the radial variable. The following formula also provides a simple reconstruction of the finite increments. Put
\begin{align}
 \mathcal D_n&=(a+2)(a+3)(a+2x)^2,\\
 R_n&=3(a+2)(2a^2+3ax+3a+2x^2+2x),\\
 P_n&=3(a+2)(1-x)(a+2x),\\
 d_n&=R_n-6(a+1)(a+2x)^2,\\
 B_n&=(a+2)(2a+3+x)(a+2x),\\
 A_n&=P_n-d_n,\quad b_n=B_n+d_n,\\
 t_n&=R_n+d_n,\quad k_n=xB_n.
\end{align}
For consecutive factors $l=\zeta_N^{j-1}$ and $L=\zeta_N^j$, define $e_L=\mathcal D_n-k_n L$ and $e_l=\mathcal D_n-k_n l$. The angular pressure divided by its density multiplier $L-l$ is $Z_j=n/q$, where
\begin{align}
 q&=4\mathcal D_n^2e_Le_l,\\
 n&=4[d_n\mathcal D_n+x(d_n'\mathcal D_n-d_n\mathcal D_n')]e_Le_l\nonumber\\
 &\quad+x\mathcal D_n\{[A_n(b_n+t_n)+b_nt_n(L+l)]\mathcal D_n\nonumber\\
 &\hspace{22mm}+k_n(A_n^2-b_nt_nLl)\}.
 \label{eq:finite-Z}
\end{align}
Primes in this polynomial formula denote $x$ derivatives. To obtain it, use $P_W=P-d+Ld$ for unit slopes and take the divided difference of the quadratic numerator of the angular equation divided by $E_L=1-LxB$. All denominators $\mathcal D_n,q,e_L,e_l$ are positive by regularity. The two other angular tests have numerator-denominator pairs
\begin{align}
 (n_d,q_d)&=(R_nq-Hn,Hq),\\
 (n_m,q_m)&=(nq'-n'q,q^2).
\end{align}
The indices $d,m$ refer to the DEC and negative derivative, respectively. In all sectors before the last, the Bernstein coefficients of $n,n_d,n_m$ are strictly positive. In the last sector replace the DEC and derivative numerators by
\begin{equation}
 \frac{n_i(x)q_i(1)-q_i(x)n_i(1)}{1-x},\quad i=d,m.
 \label{eq:finite-quotients}
\end{equation}
The denominators $q_i(x)q_i(1)$ are positive. If $v_k$ are the coefficients before division by $1-x$, then $\sum_k v_k=0$. Use $-\sum_{k>j}v_k$ for the coefficient of degree $j$ after division, with interval arithmetic over the isolation box for $a_N,\zeta_N^{j-1},\zeta_N^j$. The Bernstein conversion in Appendix~\ref{app:methods} gives strictly positive lower endpoints for all three polynomials in all $207$ sectors without subdivision. For the last source the surface signs follow directly from the defining equations. In the rows corresponding to a tangency the monotonicity inequality is strict.

We now keep $a=a_N$ fixed and reduce the total density factor to $L(\delta)=\zeta_N^N-\delta$. We take $\zeta(\delta)=L(\delta)^{1/N}$, with all slopes equal to unity and $0<\delta<\zeta_N^N-1$. By the monotonicity of the secants established above, both surface margins of the last source become positive for sufficiently small $\delta$. For each of these margins $m_i=n_i/q_i$ we evaluate the polynomials at this value of $\delta$ and write
\begin{equation*}
 b_i(x)=\frac{n_i(x)q_i(1)-q_i(x)n_i(1)}{1-x},
\end{equation*}
with polynomial continuation at $x=1$. Then
\begin{equation}
 m_i(x;\delta)=m_i(1;\delta)+(1-x)\frac{b_i(x)}{q_i(x)q_i(1)}.
\end{equation}
At $\delta=0$ the certified Bernstein coefficients have positive lower bounds. There are finitely many coefficients for each fixed $N$, and each depends continuously on $\delta$. Hence a common $\delta_0>0$ preserves their positivity, as well as that of the earlier-sector and pressure certificates. The radial margins follow from the unchanged seed and the unit-slope closure. Taking any sequence $0<\delta_k<\delta_0$ tending to zero gives strictly admissible models with $u_k=U_N-2\delta_k/(a_N+3)\to U_N$. Together with the global upper bound this proves equality of the strict supremum and the weak maximum; no density assumption on the strict admissible set is needed.

Equality forces the largest prefix to be $L^{1-1/N}$ by strict convexity of $\mathsf S$ and saturation of the DEC. Thus all factors coincide. Placing each source last then forces every slope to be one.

\section{Uniform compactness bound and asymptotic limit}\label{ap:uniform}
\subsection{Surface minimum from 21 additions onwards}\label{sec:all-N}
The finite calculation ends at $N=20$. We treat every remaining length by allowing $1/N$ to vary continuously over a single interval. Put $\epsilon=1/N$, $v=1-u$, $L=u(a+3)/2$ and $r_\epsilon=L^{-\epsilon}$. Direct cancellation of the surface DEC secant gives
\begin{align}
 \mathcal H_{\rm s}(a)&=\frac{(a+1)(a+2)}{5a^2+25a+14},\\
 Q(a,u,\epsilon)&=\mathcal H_{\rm s}(a)-v(1-ur_\epsilon),\\
 F(a,u,\epsilon)&=\frac{3(5a^2+25a+14)Q}
 {2(a+2)^2(a+3)v(1-ur_\epsilon)}.
 \label{eq:Q-uniform}
\end{align}
The denominator is positive for $L\ge1$ in the regular domain, and hence $Q\le0$ is necessary. This simplification permits a one-dimensional global minimization at each compactness. The derivative is
\begin{align}
 (a+3)Q_a&=\mathcal A(a)-\epsilon uv r_\epsilon,\\
 \mathcal A(a)&=\frac{2(a+3)(5a^2+4a-4)}{(5a^2+25a+14)^2}.
\end{align}
\paragraph{Upper bound on the seed parameter.}
For $u\ge0.63$ and $N\ge2$, we claim that admissibility requires $a<10$. Indeed, merging adjacent additions reduces the list to two sources at the same $a$ and $u$. Hence the relaxed two-step derivative test $G(a,L)\le0$ of Appendix~\ref{sec:global-bound} is necessary. Suppose $a\ge10$. Reduce $u$ to $63/100$ at fixed $a$, so that
\begin{equation*}
 \bar L=\frac{63(a+3)}{200}\ge\frac{819}{200}>4 .
\end{equation*}
Strict convexity of $\mathsf D$ gives $G(a,\bar L)\le G(a,L)\le0$. Yet $G(a,\bar L)>0$ throughout this range. To check the sign, put $\zeta=\sqrt{\bar L}=2+y$ and $a=200\zeta^2/63-3$ in $[\mathsf D(\zeta^2)-\mathsf D(\zeta)]/(\zeta^2-\zeta)$. After cancellation the denominator is a positive multiple of
\begin{equation*}
 \zeta^3(\zeta-63/100)^2(2\zeta^2-63/100)^3 .
\end{equation*}
The primitive numerator, oriented with positive denominator, has degree nine in $y$. All ten coefficients are positive. For example, its constant and leading coefficients are $279857879066666$ and $2000000000000$, respectively. Thus no $y\ge0$ passes the derivative test. This proves the claim independently of the large-$N$ DEC analysis.

\paragraph{Minimum with respect to the seed parameter.}
The sign of $Q_a$ is fixed by the difference of the two terms on the right of the derivative equation. A single change from negative to positive identifies the minimum. Here $\mathcal A(a)$ vanishes at $a_\infty=2(\sqrt6-1)/5$. Consider $0<\epsilon\le1/21$ and $u_\infty\le u\le U_b=0.634746$ (the latter number is exact). On $L\ge1$, the right-hand term $\epsilon uv r_\epsilon$ decreases in $a$ and is positive. For $a<a_\infty$ the derivative of $Q$ is negative. On $[a_\infty,0.76]$, $\mathcal A$ strictly increases, whereas ${\mathcal A}>0.011069$ on $[0.76,10]$. The latter constant exceeds $0.63249(1-0.63249)/21$, an upper bound for $\epsilon uv r_\epsilon$. To establish these inequalities, write $\mathcal A'=P/(5a^2+25a+14)^3$, where
\begin{align*}
 P={}&-50a^4-130a^3+180a^2\\
 &+1144a+1424.
\end{align*}
For $0<a\le1$, $P\ge1144a+1424>0$. Moreover, the descending coefficients of $P$ have exactly one sign change, so Descartes' rule and the opposite signs at zero and infinity imply that $\mathcal A$ has a unique positive stationary point, a maximum. Hence its minimum on $[19/25,10]$ is attained at an endpoint. Direct evaluation gives $\mathcal A(19/25)=56635/5031049$ and $\mathcal A(10)=871/36481$, both strictly greater than $11069/10^6$. The preceding two-step argument applies since $u_\infty>0.63$. The interval $[a_\infty,0.76]$ is contained in the regular range $1<L<(a+3)/2$ throughout this compactness band. Therefore $Q$ has a unique minimum with respect to $a$ in that interval, strictly between the endpoints, and $Q_{aa}>0$ there at its stationary point. At fixed $a$ in this interval,
\begin{equation}
 Q_u=1-ur_\epsilon+(1-u)(1-\epsilon)r_\epsilon>0.
\end{equation}
Consequently the minimized value of $Q$ is strictly increasing in $u$. At $u=u_\infty$ the value at $a_\infty$ is negative because $L_\infty>1$ and $\epsilon>0$.

\paragraph{Bounds on the compactness.}
At $u=U_b$, for $\epsilon=1/21$, the stationary point is isolated in the rational interval $(0.753903239555,0.753903241555)$. To reproduce the sign test, bound $r_{1/21}$ at each rational endpoint of the interval for $L$ by 80 bisection steps on $[0,1]$, comparing $Lr^{21}$ with unity in exact rational arithmetic. Substitution in $\mathcal A(a)-\epsilon U_b(1-U_b)r_\epsilon$ gives opposite strict signs at the two stated endpoints (negative, positive); interval evaluation of $Q$ on the whole isolation interval gives the outward enclosure $(6.3297,6.3349)\times10^{-7}$. As we decrease $\epsilon$, $r_\epsilon$ increases and so does $Q$ at fixed $a,u$. The minimum at $U_b$ is already positive, which excludes all the remaining lengths.

\paragraph{Exclusion of larger values of the compactness.}
For $u>U_b$ the fixed-$a$ secant monotonicity excludes a model whenever $\bar L=U_b(a+3)/2\ge1$: for any putative admissible model $a<10$, and the same positive minimum at $U_b$ applies. If $\bar L<1$, then $0<a<2/U_b-3<0.151$, and the positive first DEC limit $\mathsf S'(1)-\mathcal R_s$ of Appendix~\ref{sec:global-bound} excludes the model. Thus for every $0<\epsilon\le1/21$ there is a unique pair in the specified compactness and seed-parameter intervals satisfying
\begin{equation}
 Q(a,u,\epsilon)=0,\qquad Q_a(a,u,\epsilon)=0.
 \label{eq:all-N-root}
\end{equation}
It is a global upper bound on the compactness of all-permutation-admissible configurations. Smooth dependence on $\epsilon$ follows from $Q_u>0$ and $Q_{aa}>0$ at the root.

\paragraph{Uniform radial sufficiency.}
For the radial tests let $\chi=2m_0(r)/r$ with $\chi(0)=0$, $d=\mathcal R-\mathcal R_s$ and $A_0=\mathcal P-d$. For the multiplier $\ell$ the radial pressure in Appendix~\ref{sec:global-bound} is $P_{\ell-1}=A_0+\ell d$. Write $B_\ell=\partial_\ell\mathcal T(\ell,\ell-1;x)$, and define
\begin{equation}
 V_\ell=\frac{(\mathcal R-B_\ell)(x)-(\mathcal R-B_\ell)(1)}{1-x}.
\end{equation}
We first establish two of the required signs without a polynomial certificate. Differentiating $\mathcal T(\ell,\ell-1;x)$ twice with respect to $\ell$ gives
\begin{align*}
 \partial_\ell B_\ell
 &=\frac{x(\chi/x+d+\chi A_0)}{2(1-\ell\chi)^3}
 (\mathcal R+d+\chi A_0).
\end{align*}
Since $d+\chi A_0=(1-\chi)d+\chi\mathcal P\ge0$, we have $\partial_\ell B_\ell>0$ for $x>0$ and a strictly positive continuous limit of $(\partial_\ell B_\ell)/x$ at the center. Thus $B_\ell\ge B_1$. To prove positivity of the latter, put $z=x/(1-x)$. Direct substitution of the Tolman IV profiles gives
\begin{equation}
 B_1=\frac{3\sum_{i=0}^5 \sigma_i z^i}{(1+z)^5(a+2)(a+3)(a+x)(a+2x)^3(a+3-x)},
\end{equation}
where
\begin{align*}
 \sigma_0&=a^3(a+3)(5a+6),\\
 \sigma_1&=a^2(17a^3+87a^2+129a+48),\\
 \sigma_2&=2a(a+2)(9a^3+41a^2+53a+24),\\
 \sigma_3&=(a+2)(2a^4+38a^3+125a^2+138a+36),\\
 \sigma_4&=(a+2)^2(28+42a+a^2-7a^3),\\
 \sigma_5&=(a+2)^3(6+a-3a^2).
\end{align*}
Every coefficient is positive for $0<a\le1$: in particular $7a^3\le7a$ and $3a^2\le3a$. The surface value follows by taking $z\to\infty$. Hence $B_\ell>0$ throughout the regular domain for $0<a\le1$ and $\ell\ge1$. These two signs require neither sampling nor a computational certificate.

For the remaining signs consider $0.579\le a\le0.76$, $0\le x\le1$ and $1\le\ell\le b_a=U_b(a+3)/2$. Since $\chi$ increases radially, $1-\ell\chi\ge1-U_b>0$. Write $C(x)=(1-\ell\chi)^3\partial_\ell B_\ell$, which is independent of $\ell$ by the preceding factorization. Then
\begin{equation}
 \partial_x\partial_\ell B_\ell=\frac{C'(1-\ell\chi)+3\ell C\chi'}{(1-\ell\chi)^4}.
\end{equation}
If $C'\ge0$, the numerator is positive in the interior. If $C'<0$, the numerator increases with $\ell$ and attains its smallest value at $\ell=1$. It suffices to check its sign there. Once this sign is established, integration gives
\begin{align}
 -\partial_x B_\ell&\ge-\partial_x B_{b_a},\\
 \partial_\ell V_\ell&=\frac{1}{1-x}\int_x^1\partial_s\partial_\ell B_\ell(s)\,\dd s>0.
\end{align}
It remains to prove three signs at the endpoints of the multiplier interval.

For $V_1$, direct cancellation gives
\begin{equation}
 V_1=\frac{3\sum_{i=0}^4 h_i z^i}{(1+z)^4 D_1(a,x)},
\end{equation}
\begin{align}
 D_1(a,x)={}&(a+1)(a+2)^2(a+3)\notag\\
 &\times(a+x)(a+2x)^3(a+3-x).
\end{align}
\begin{equation*}
 z=\frac{x}{1-x}.
\end{equation*}
where
\begin{align*}
 h_0&=a^4(a+3)(6+a-3a^2),\\
 h_1&=a^2(36+224a+257a^2+55a^3-36a^4-12a^5),\\
 h_2&=a(a+2)(-24+162a+337a^2\\ &\qquad+151a^3-24a^4-18a^5),\\
 h_3&=(a+2)^2(-24+4a+123a^2\\ &\qquad+109a^3+4a^4-12a^5),\\
 h_4&=(a+2)^3(-6+7a+20a^2+6a^3-3a^4).
\end{align*}
All five are positive for $1/2\le a\le1$, using $a^5\le a^4\le a^3\le a^2\le a$ to bound the negative terms. The surface follows by continuity.

The other two signs can be checked by a univariate root argument. Let $M$ and $P$ be the canceled numerators of $\partial_x[C/(1-\chi)^3]$ and $-\partial_x B_{b_a}$, respectively, oriented with positive denominators. The denominators have only positive factors on the stated domain. Both numerators have radial degree eight. For $F=M$ use $m=2$, and for $F=P$ use $m=1$. Define the coefficient polynomials by the exact identity
\begin{equation}
 \sum_{i=0}^8 f_{ji}(a)z^i=[m(1+z)]^8 F\left(a,\frac{j+(j+1)z}{m(1+z)}\right).
\end{equation}
Here $0\le j<m$. These coefficients can be obtained directly from $\mathcal T(\ell,\ell-1;x)$ and the Tolman IV profiles, without radial sampling. We arrange the coefficients in descending powers of $a$ and omit the zeros. Using rational arithmetic we find no sign change in four of the lists for $M$ and one in each of the remaining fourteen. Each of the nine lists for $P$ has one sign change. Thus, by Descartes' rule, each $f_{ji}$ has at most one positive root, counted with multiplicity. Since its values at $a=579/1000$ and $a=19/25$ are both positive, a simple root between these endpoints is excluded. Thus every coefficient is positive on the interval, including the leading radial coefficient which controls the surface limit. This establishes both remaining signs. The finite polynomial sign checks here are exact, rather than numerical estimates of the radial profiles.

Take $\epsilon=1/N$ at the root of Eq.~\eqref{eq:all-N-root} and choose $N$ equal factors $\zeta=L^{1/N}$ with unit slopes. Each normalized added angular pressure is the average of $B_\ell$ over the corresponding interval $[\zeta^{j-1},\zeta^j]$. Its positivity and negative derivative follow from the first two signs. The last interval has surface DEC equality by $Q=0$. Its DEC margin at $x<1$ is $(1-x)$ times the strictly positive average of $V_\ell$. Earlier intervals have strictly smaller surface average of $B_\ell$, because $\partial_\ell B_\ell(1)>0$; their interior margins are their positive surface margins plus $(1-x)$ times the corresponding averages of $V_\ell$. Hence the complete weak tests hold in every sector and permutation. The angular monotonicity is strict even at the surface. A small decrease of $u$ at fixed $a$ preserves the strict uniform signs and makes $Q<0$, giving a strictly admissible sequence approaching the upper bound. The equality conditions of the last-sector secant argument force every factor to be equal and every slope to be one, as before. Thus Eq.~\eqref{eq:all-N-root} gives the unique weak extremizer and sharp supremum for every $N\ge21$.

For $18\le N\le20$ the finite certificates give the same tangency conditions because $a=2\zeta^N/u-3$ increases strictly with $\zeta$ at fixed $u$. Together with the crossings for $2\le N\le17$, the uniform argument therefore excludes a second change of active constraint. The strict decrease now follows from the merging argument in Sec.~\ref{sec:main-bound}.

\subsection{Rate of convergence}
The rate of convergence can be obtained from the system $Q=Q_a=0$ in Eq.~\eqref{eq:all-N-root}, where $a=A^2/R^2$. Write $a_\infty=A_\infty^2/R^2$, $v_\infty=1-u_\infty$, $\Lambda=\log L_\infty$ and $h=\mathcal H_{\rm s}''(a_\infty)$, where the primes on $\mathcal H_{\rm s}$ denote differentiation with respect to $a$. At $\epsilon=0$ the Jacobian of $(Q,Q_a)$ with respect to $(u,a)$ is diagonal, with entries $2v_\infty$ and $h$, both positive. The implicit function theorem therefore gives a local analytic branch, which coincides with the certified extremizers for sufficiently large $N$. Expanding the two equations in $\epsilon=1/N$ gives
\begin{align}
 u_N&=u_\infty+\frac{q_\infty}{N}+\frac{q_2}{N^2}+\mathcal O(N^{-3}),\\
 a_N&=a_\infty+\frac{b_1}{N}+\mathcal O(N^{-2}),\\
 q_\infty&=\frac{u_\infty\Lambda}{2},\qquad
 b_1=\frac{u_\infty v_\infty}{(a_\infty+3)h},\\
 2v_\infty q_2&=q_\infty^2+[(1-2u_\infty)\Lambda+v_\infty]q_\infty\nonumber\\
 &\quad-\frac{u_\infty v_\infty\Lambda^2}{2}+\frac{hb_1^2}{2}.
\end{align}
Numerically, $q_\infty\simeq0.0392380714$, $q_2\simeq0.150799813$ and $b_1\simeq3.01725525$. In particular, analyticity of the branch implies
\begin{equation}
 u_N-u_{N+1}=\frac{q_\infty}{N^2}+\mathcal O(N^{-3}).
\end{equation}

\section{General seeds and anisotropic configurations}\label{ap:seeds}
\subsection{Proof of the sufficient criterion for a fixed seed}
The scaled density and pressure in this appendix refer to the seed, which may now be anisotropic. The correspondence with Sec.~\ref{sec:strict-seeds} is $\mathcal T_v=k^2R^2p_{t,v}$ and $Z(l,L;x)=k^2R^2\overline p_t(r;l,L)$. Division by $1-x$ in the surface test is equivalent to multiplication by $R^2/(R^2-r^2)$.
Use $x=r^2/R^2$, $\mathcal R=k^2R^2\rho$, $\mathcal P=k^2R^2p_r$ and $\chi=2m_0(r)/r$, with $\chi(0)=0$. Take a regular, admissible seed with $\mathcal R,\mathcal P\in C^2[0,1]$, $\mathcal R>0$, $\mathcal R_x\le0$, $\mathcal P\ge0$, $\mathcal P(1)=0$ and $\gamma>0$. The density determines the radial potential through
\begin{equation}
 \frac{\chi(x)}{x}=\frac12\int_0^1\sqrt{s}\,\mathcal R(sx)\,\dd s.
\end{equation}
For unit slopes put $d=\mathcal R-\mathcal R(1)$ and $P_v=\mathcal P+(v-1)d$. At cumulative factor $v$ the scaled total tangential pressure is
\begin{align}
 \mathcal T_v&=P_v+x\partial_xP_v
 +\frac{v\chi+xP_v}{4(1-v\chi)}(v\mathcal R+P_v).
 \label{eq:seed-T}
\end{align}
We use $B_v=\partial_v\mathcal T_v$ and denote the angular pressure per unit added density factor by
\begin{equation}
 Z(l,L;x)=\int_0^1 B_{l+s(L-l)}(x)\,\dd s.
\end{equation}
This is the secant of $\mathcal T_v$ between $l$ and $L$, including its continuous extension to $l=L$.

The next criterion uses three auxiliary endpoints. The number $b$ is an upper bound on all density multipliers. The numbers $a_1$ and $a_2$ are lower bounds on the mass multipliers immediately before and after the last addition. They are independent of the Tolman IV parameter $a$.

Assume $0<u_0<\widehat U_\infty$. Choose constants $a_1,a_2,b$ such that
\begin{align}
 1<a_1<\sqrt{\widehat U_2/u_0},\qquad
 1<a_2<\widehat U_\infty/u_0,\nonumber\\
 \widehat U_2/u_0<b,\qquad b\max_{[0,1]}\chi<1.
 \label{eq:seed-box}
\end{align}

\paragraph{Strict decrease criterion.}
Suppose that, throughout $0\le x\le1$,
\begin{align}
 B_v>0,\qquad -\partial_x B_v>0
 \quad (1\le v\le b).
 \label{eq:seed-pos}
\end{align}
For $a_1\le l\le b$ and $a_2\le L\le b$, assume also that
\begin{equation}
 \frac{d(x)-Z(l,L;x)+Z(l,L;1)}{1-x}>0,
 \label{eq:seed-V}
\end{equation}
with the limit taken at $x=1$. Then for every $N\ge2$ the weak maximum and the strict supremum both equal $\widehat U_N$. The unique maximizing list of operators for this seed has equal factors and unit slopes. In particular,
\begin{align}
 \widehat U_N-\widehat U_{N+1}
 &\ge\frac{(1-\widehat U_2)u_0\ln(\widehat U_\infty/u_0)}
 {2N(N+1)}>0.
 \label{eq:seed-gap}
\end{align}

\paragraph{Step 1. Comparison of the normalized tangential pressures.}
First, convexity of the angular stress in $v$ follows from the field equations. With $\mathcal A_0=\mathcal P-d$, write $P_v=\mathcal A_0+vd$. The first two terms of Eq.~\eqref{eq:seed-T} are affine in $v$. Its remaining term is $n(v)/[4(1-v\chi)]$, where
\begin{align*}
 n(v)&=[x\mathcal A_0+v(\chi+xd)]\,[\mathcal A_0+v(\mathcal R+d)].
\end{align*}
Writing $n(v)=n_0+n_1v+n_2v^2$, the second derivative of this quotient is
\begin{equation*}
 \frac{n_2+\chi n_1+\chi^2n_0}{2(1-v\chi)^3}.
\end{equation*}
Factoring the numerator gives
\begin{align}
 \partial_v^2\mathcal T_v
 &=\frac{x}{2(1-v\chi)^3}
 \left(\frac{\chi}{x}+d+\chi \mathcal A_0\right)
 \left(\mathcal R+d+\chi \mathcal A_0\right).
 \label{eq:seed-convex}
\end{align}
Indeed, $d+\chi \mathcal A_0=(1-\chi)d+\chi\mathcal P\ge0$. Both factors in parentheses are strictly positive. Thus the last sector has the largest normalized tangential pressure at every $x>0$ on the equal-factor, unit-slope sequence. At the center $\chi=0$ and $x=0$, so $\mathcal T_v(0)=P_v(0)$ is affine in $v$; all normalized added pressures agree there.

\paragraph{Step 2. Common range of the density factors.} Set $L_N=\widehat U_N/u_0$, $\zeta=L_N^{1/N}$ and $l_N=L_N/\zeta$. The last endpoint pair fits the same rectangle at every length. To see this, rewrite the surface equality as
\begin{equation}
 l_N=\frac{1}{u_0}\left[1-\frac{1}{(5+4\gamma)(1-\widehat U_N)}\right].
\end{equation}
Since the equality roots decrease, $l_N$ increases from $l_2=\sqrt{\widehat U_2/u_0}$, while $L_N$ decreases to $\widehat U_\infty/u_0$. This proves the required inclusion using Eq.~\eqref{eq:seed-box}.

\paragraph{Step 3. Physical acceptability throughout the interior.}
On averaging $B_v$ between the endpoints of any step, we obtain from Eq.~\eqref{eq:seed-pos} a positive pressure whose derivative with respect to $x$ is negative. For the final step write $Z(x)=Z(l_N,L_N;x)$. Since $Z(1)=\mathcal R(1)$, its DEC margin is
\begin{equation*}
 \mathcal R(x)-Z(x)=d(x)-Z(x)+Z(1).
\end{equation*}
Equation~\eqref{eq:seed-V} makes this expression positive for $x<1$. Step 1 orders the earlier pressures below the last for $x>0$. At $x=0$ the normalized pressures coincide and the same positive central margin applies. The normalized radial pressure is $d$, with $0\le d<\mathcal R$.

The configuration thus satisfies the weak inequalities. If we decrease $\zeta$ slightly, the endpoints remain inside the rectangle and the last source satisfies the DEC strictly at the surface. The same quotient then bounds the interior margin from below by this positive surface margin. Thus strictly admissible models approach $\widehat U_N$. The equality conditions of Eq.~\eqref{eq:general-necessary} give uniqueness.

\paragraph{Step 4. Difference between consecutive maxima.} For the quantitative estimate, replace $1/N$ by $\epsilon\in[0,1/2]$ and write $q=(u_0/u)^\epsilon$. Implicit differentiation of $(1-u)(1-uq)=1/(5+4\gamma)$ gives
\begin{equation}
 \frac{\dd u}{\dd\epsilon}
 =\frac{u(1-u)q\ln(u/u_0)}
 {1-uq+(1-u)(1-\epsilon)q}.
\end{equation}
To see how this derivative controls successive maxima, note that adjacent lengths correspond to $\epsilon=1/N$ and $\epsilon=1/(N+1)$. Their separation is exactly $1/[N(N+1)]$.

The denominator is positive and at most two, $uq\ge u_0$ and $\widehat U_\infty\le u\le \widehat U_2$. Integration from $1/(N+1)$ to $1/N$ proves Eq.~\eqref{eq:seed-gap}. In fact, smoothness at $\epsilon=0$ gives
\begin{equation}
 \lim_{N\to\infty} N(N+1)(\widehat U_N-\widehat U_{N+1})
 =\frac{\widehat U_\infty}{2}\ln\frac{\widehat U_\infty}{u_0}.
 \label{eq:seed-gap-limit}
\end{equation}

\paragraph{Variation of the seed.}
The criterion persists under sufficiently small $C^2$ changes of $\mathcal R$ and $\mathcal P$ within the class of admissible seeds. Indeed, $\chi/x$ depends continuously on $\mathcal R$ by its integral formula. The metric denominators have a positive lower bound, and $B_v$ and $\partial_x B_v$ depend continuously on the profiles in this norm. The quotient in Eq.~\eqref{eq:seed-V} is the average of $-\partial_x(\mathcal R-Z)$ from $x$ to $1$, so the same continuity holds at the surface. The strict inequalities on compact domains have positive margins. Finally, the two roots entering Eq.~\eqref{eq:seed-box} vary continuously with $u_0$ and $\gamma$. Thus the same boxes work in a relative neighborhood of each qualifying seed.

For any nonempty compact family of such seeds the numerator of the bound in Eq.~\eqref{eq:seed-gap} has a strictly positive minimum. Taking suprema over the same family at both lengths therefore preserves strict decrease, even if different seeds maximize the compactness at successive lengths. Note that the sign tests are sufficient. They need not hold in regimes where the surface pressure derivative also saturates.
\subsection{Surface density and limiting cases}
The following checks complement Eq.~\eqref{eq:general-necessary}.

If the bound is attained at length $N$, then the true supremum at length $N+1$ is strictly smaller for that seed. For a varying seed, the limit in Eq.~\eqref{eq:seed-limiting-bound} is pointwise. Interchanging the limit with optimization over seeds requires a separate argument. For Tolman IV,
\begin{equation}
 \gamma=\frac{5a+2}{2(a+1)(a+2)},\qquad
 \frac{1}{5+4\gamma}=\frac{(a+1)(a+2)}{5a^2+25a+14}.
\end{equation}
Thus Eq.~\eqref{eq:general-necessary} recovers $Q\le0$ in Eq.~\eqref{eq:Q-uniform}. The surface derivative becomes an additional active constraint for the Tolman IV extrema with $2\le N\le17$.

\paragraph{Vanishing surface density.}
The division by $\rho_s$ is essential. If $\rho(R)=0$, $\rho>0$ just inside the surface and $\rho'(R)<0$, the first added source has $p_{t,\mathrm{add}}(R)=\eta wR\rho'(R)/2<0$ for $w>0$. For $w=0$ its central pressure vanishes, so nonnegativity and monotonicity require its tangential pressure to vanish identically. This is impossible for a positive-mass seed with positive interior density and nonnegative radial pressure. Indeed, the first deformation increases $\nu'$ at fixed $p_r$ and the difference of the angular equations gives
\begin{equation}
 p_{t,\mathrm{add}}=\frac r4\left[
 (\nu_1'-\xi')(\rho+p_r)+\eta\nu_1'\rho\right]>0
\end{equation}
in the open interior. This excludes, for example, the profile $\rho=\rho_c(1-r^2/R^2)$ with central density $\rho_c=\rho(0)$ under the stated closure and tests. It does not exclude that profile with other prescriptions for the added stresses.

\subsection{Polynomial tests for the first anisotropic family}
The seed parameters and the three endpoints $a_1,a_2,b$ are those of Sec.~\ref{sec:second-seed}.

\paragraph{Exact sign checks.}
Table~\ref{tab:seed-family} lists the polynomial degrees for the following tests. For the seed itself check $\mathcal T_1$, $\mathcal R-\mathcal T_1$ and $-\partial_x\mathcal T_1$. For the additions check $B_v$, $-\partial_x B_v$ and the quotient in Eq.~\eqref{eq:seed-V}. Cancel the rational expressions, including the factors $L-l$ and $1-x$ in the final test, and choose a common sign making the denominator positive at the midpoint. Apply the tensor-product Bernstein conversion of Appendix~\ref{app:methods} in every coordinate. For the first five tests use four equal $x$ intervals, $x=(j+z)/4$ for $j=0,1,2,3$, and $1\le v\le1.235$. Use the whole rectangle of Eq.~\eqref{eq:seed-V} without subdivision for the last test. Include the full ranges of $w_0$ and $u_0$ in every test. For each interval $[a,b]$ the affine substitution is $a+(b-a)y$ with an independent $y\in[0,1]$.

\begin{table*}[!htbp]
\caption{Polynomial degrees for the sign tests of the anisotropic family. The first five rows use $(x,v,w_0,u_0)$, and the last uses $(x,l,L,w_0,u_0)$. Every Bernstein coefficient of each numerator and denominator is strictly positive after sign normalization.}\label{tab:seed-family}
\begin{ruledtabular}
\begin{tabular}{lll}
Quantity & Numerator & Denominator\\\hline
$\mathcal T_1$ & $(5,0,2,2)$ & $(4,0,0,1)$\\
$\mathcal R-\mathcal T_1$ & $(5,0,2,2)$ & $(4,0,0,1)$\\
$-\partial_x\mathcal T_1$ & $(6,0,2,3)$ & $(6,0,0,2)$\\
$B_v$ & $(6,2,2,3)$ & $(5,2,0,2)$\\
$-\partial_xB_v$ & $(7,3,2,4)$ & $(7,3,0,3)$\\
Eq.~\eqref{eq:seed-V} & $(5,2,2,2,5)$ & $(5,2,2,0,4)$
\end{tabular}
\end{ruledtabular}
\end{table*}
The four radial subintervals for the first five tests give $4588$ coefficients, counting both numerators and denominators. The last quotient gives $1242$ more. Table~\ref{tab:seed-family} supplies the degrees for reproducing the finite sign tests. These checks establish strict decrease throughout the two-parameter family. The root of Eq.~\eqref{eq:second-root} is independent of $w_0$ and decreases with $u_0$ at fixed $N$, since the left-hand side decreases with either $u_0$ or $\widehat U_N$ separately. Hence the family supremum is attained at $u_0=0.55$ for every allowed $w_0$. Uniqueness of the maximizing operators for a given seed does not imply uniqueness of the maximizing seed.

\subsection{Equality for a fixed seed and for a varying family}
We first prove the fixed-seed obstruction of Sec.~\ref{sec:equality}. We then check the radial inequalities for Eq.~\eqref{eq:boundary-family}.

\paragraph{A fixed seed and a common limiting slope.}
Assume the regularity and seed inequalities of Sec.~\ref{sec:strict-seeds}, with $\chi_x>0$ on $[0,1]$. Equivalently, the seed density exceeds one third of its mean interior density at every positive radius, since $2x\chi_x=x\mathcal R-\chi$. The radial sign conditions in Eqs.~\eqref{eq:seed-pos} and \eqref{eq:seed-V} are not assumed.

Fix $N\ge2$. Suppose a sequence of admissible lists of length $N+1$ for this seed tends to its compactness supremum, with the spread $\max_i w_i-\min_i w_i$ tending to zero. Then the strict supremum at length $N$ exceeds that limiting compactness. This result holds whether the original sequence satisfies the weak or the strict tests.

To prove this, pass to a convergent subsequence of the factors and slopes. The total factor is bounded since $u=u_0L<1$, and Eq.~\eqref{eq:general-necessary} keeps $u$ away from unity. Denote the limiting product by $L>1$, the smallest limiting factor by $h\ge1$, and the common limiting slope by $w$. All metric denominators stay positive by $\chi_x>0$. Write $\mathcal T_v$ as in Eq.~\eqref{eq:seed-T} with $P_v=\mathcal P+w(v-1)d$. For each fixed $x$, set $\mathcal D_x(v)=\partial_x\mathcal T_v(x)$.

Placing the smallest factor first and last gives the two limiting intervals $[1,h]$ and $[L/h,L]$. On both, the secants of $\mathcal T_v$ lie in $[0,\mathcal R]$ and those of $\mathcal D_x$ are nonpositive. This remains true for $h=1$. Indeed a step of size $\Delta v$ starting at $(v,W)$ ends at $(v+\Delta v,W+w_i\Delta v)$ in the notation of Sec.~\ref{sec:order}. Its normalized stress is the integral of $(\partial_v+w_i\partial_W)\mathcal T$ along the straight segment, parametrized on $[0,1]$. This expression and its $x$ derivative are continuous as $\Delta v\to0$. A collapsed interval therefore gives the corresponding derivative in $v$.

Put $\mathcal A_0=\mathcal P-wd$. Differentiating twice yields
\begin{align}
 \partial_v^2\mathcal T_v&=\frac{K(x)}{(1-v\chi)^3},\nonumber\\
 K(x)&=\tfrac12[\chi+x(wd+\chi \mathcal A_0)]
 [\mathcal R+wd+\chi \mathcal A_0].
\end{align}
For $x>0$, $K>0$ since $wd+\chi \mathcal A_0=(1-\chi)wd+\chi\mathcal P\ge0$. At the center $K(0)=0$ and $K_x(0)>0$. The limiting slope cannot vanish. Otherwise the normalized central pressure would vanish and the first angular stress would have to be identically zero by monotonicity and nonnegativity. For fixed seed pressure, the radial equation gives a strictly positive first stress for $x>0$, also in the derivative limit $h=1$, as in the zero-slope argument above.

Now replace the list by $N$ identical factors $\zeta=L^{1/N}$ with slope $w$. Since $h\le L^{1/(N+1)}<\zeta$, the first secant of $\mathcal T_v$ strictly increases and the last strictly decreases for $x>0$. Convexity places all the new secants between them. At $x=0$ each equals $wd(0)$, strictly between zero and $\mathcal R(0)$.

For the derivative test, differentiation in $x$ gives
\begin{equation}
 (1-v\chi)^3\mathcal D_x''(v)
 =K_x+\frac{3v\chi_xK}{1-v\chi}.
 \label{eq:derivative-shape}
\end{equation}
For $x>0$ the right-hand side increases strictly with $v$. Hence $\mathcal D_x'$ either is monotone or decreases and then increases, with no constant interval. At $x=0$, $\mathcal D_x''>0$. In either case, if $\mathcal D_x'$ is nonpositive at two distinct points, it is strictly negative between them.

Apply the mean value theorem to the first and last limiting intervals. There are points $p\in[1,h]$ and $q\in[L/h,L]$ with $\mathcal D_x'(p),\mathcal D_x'(q)\le0$, using the endpoints for collapsed intervals. Since
\begin{equation*}
 p\le h<\zeta\le L/\zeta<L/h\le q,
\end{equation*}
$\mathcal D_x'$ is negative on the interiors of both added intervals $[h,\zeta]$ and $[L/\zeta,L/h]$. Integrating gives
\begin{align*}
 \mathcal D_x(\zeta)-\mathcal D_x(1)&<\mathcal D_x(h)-\mathcal D_x(1)\le0,\\
 \mathcal D_x(L)-\mathcal D_x(L/\zeta)&<\mathcal D_x(L)-\mathcal D_x(L/h)\le0.
\end{align*}
Since the endpoints of each intermediate step lie in $(p,q)$, the corresponding derivative secant is also negative.

The strict margins are continuous on the closed radial interval and hence have positive minima there. We may therefore increase $\zeta$ slightly and obtain a larger compactness while preserving all the inequalities. This completes the proof. In particular, equality for this fixed seed would require a strictly positive lower bound on the slope spread for all sufficiently near-optimal lists of length $N+1$. Otherwise one could select a maximizing sequence with vanishing spread. Note that the proof does not compare lists with persistent slope differences.

\paragraph{Uniform verification for the limiting family.}
Take the profiles of Eq.~\eqref{eq:boundary-family} and the surface comparison of Eq.~\eqref{eq:boundary-squeeze}.

In order to complete the proof, the surface roots are attainable at every fixed $\delta$. Use unit slopes and define $\mathcal T_v,B_v$ as in Sec.~\ref{sec:strict-seeds}. On the entire box
\begin{align}
 0\le x\le1,\quad 1\le v\le1.001,\quad
 0.999\le b\le1,\nonumber\\
 0.6464\le u_0\le0.6465
\end{align}
the following six functions are strictly positive:
\begin{align}
 &\mathcal T_1,\quad \mathcal R-\mathcal T_1,\quad
 -\partial_x\mathcal T_1,\quad B_v,\quad -\partial_xB_v,\nonumber\\
 &\frac{d(x)-B_v(x)+B_v(1)}{1-x}.
 \label{eq:boundary-signs}
\end{align}
For the last quotient $B_v(1)$ denotes evaluation at the surface. Cancel the removable factor $1-x$. With the affine substitutions and sign normalization of Table~\ref{tab:seed-family}, the numerator and denominator degrees in $(x,v,b,u_0)$ are, respectively,
\begin{align}
 &(5,0,6,2)/(4,0,6,1),\nonumber\\
 &(5,0,6,2)/(4,0,6,1),\nonumber\\
 &(6,0,8,3)/(6,0,8,2),\nonumber\\
 &(6,2,7,3)/(5,2,7,2),\nonumber\\
 &(7,3,9,4)/(7,3,9,3),\nonumber\\
 &(5,4,7,5)/(5,4,7,4).
\end{align}
All $7457$ tensor-product Bernstein coefficients, including those of the denominators, are strictly positive after normalization, with no subdivision. The seed radial pressure satisfies $0\le\mathcal P<\mathcal R$. The box covers every required factor since $U/(U-1/25000)<1.001$. Averaging the last expression in Eq.~\eqref{eq:boundary-signs} over any step gives Eq.~\eqref{eq:seed-V}. The strict decrease criterion applies for each $\delta>0$.

\section{Algebraic and interval certification methods}\label{app:methods}
\subsection{Polynomial for the two-source bound}\label{app:critical-poly}
The primitive degree-19 factor of the surface resultant can be written as $P_{19}(u)=\sum_{j=0}^{19}p_j u^j$. Its coefficients are listed below, with the overall sign chosen so that $p_{19}>0$. The physical root is uniquely isolated in $(0.666450445,0.666450446)$; other roots of the resultant are not identified with admissible extrema.
\begin{equation*}
\begin{array}{r|r}
j & p_j\\ \hline
19 & 27709696000000 \\
18 & -411488985600000 \\
17 & 2829808486400000 \\
16 & -11982742625820000 \\
15 & 35068276251547000 \\
14 & -75475339538615000 \\
13 & 123719348698659550 \\
12 & -155771122819660790 \\
11 & 143753058035317744 \\
10 & -73480113546889291 \\
9 & -39633546060395262 \\
8 & 148878742407088668 \\
7 & -202333597972561056 \\
6 & 182851601398489696 \\
5 & -119693190981645888 \\
4 & 57387557528780096 \\
3 & -19745468542267776 \\
2 & 4630712091100928 \\
1 & -664238196237312 \\
0 & 44034676310016 \\
\end{array}
\end{equation*}
\subsection{Polynomial sign tests}
The Bernstein basis is nonnegative and sums to unity. Thus strictly positive coefficients guarantee positivity on the entire interval.
For a polynomial $p(x)=\sum_{j=0}^n p_jx^j$ on $[0,1]$, its Bernstein coefficients are
\begin{equation}
 b_k=\sum_{j=0}^{k}\frac{\binom{k}{j}}{\binom{n}{j}}p_j,
 \qquad 0\le k\le n.
\end{equation}
We can bound the polynomial by the minimum and maximum coefficients. To subdivide, start with $b^{(0)}_i=b_i$ and form $b_i^{(r+1)}=(b_i^{(r)}+b_{i+1}^{(r)})/2$. The first entries of successive rows give the left coefficients, and the last entries in reverse row order give the right coefficients. For interval-valued coefficients these operations use rational interval addition. A strict sign is established only when all coefficient intervals lie strictly on the same side of zero, or when both children pass the sign test. For each parameter box we may also translate the origin to its center and scale each variable by the corresponding half-width. The rescaled variables have absolute value at most unity. Hence the polynomial differs from its constant term by at most the sum of the absolute values of the remaining coefficients. A second possibility is to evaluate the monomials directly by interval arithmetic. For $I=[a,b]$, $J=[e,f]$ use $I+J=[a+e,b+f]$, $IJ=[\min(ae,af,be,bf),\max(ae,af,be,bf)]$, and $1/I=[1/b,1/a]$ when $0\notin I$. All terminating decimals defining the algebraic tests are exact rationals.

\paragraph{Several variables.}
For an interval $[r_i,t_i]$ and polynomial degree $d_i$ in coordinate $i$, substitute $y_i=(r_i+t_i z_i)/(1+z_i)$ and multiply by $(1+z_i)^{d_i}$. Applied to a power $y_i^k$, the coefficient of $z_i^j$ is
\begin{equation*}
 \sum_{h=\max(0,j-d_i+k)}^{\min(k,j)}
 \binom{k}{h}\binom{d_i-k}{j-h}r_i^{k-h}t_i^h .
\end{equation*}
Apply this linear transformation along each coordinate of the coefficient array. The entry at index $\mathbf j$ is the corresponding Bernstein coefficient times $\prod_i\binom{d_i}{j_i}>0$. Thus sign checks require only rational operations. The constant and highest powers include the two faces of each interval. Count $\prod_i(d_i+1)$ entries per polynomial per box, retaining repeated faces.

\paragraph{Root counts.}
For a polynomial $p$ first remove repeated factors by dividing by $\gcd(p,p')$. Starting with the resulting polynomial and its derivative, append the negative Euclidean remainder of the last two entries until the next remainder vanishes. At endpoints which are not roots, subtract the number of sign variations at the right endpoint from that at the left, omitting zero entries. This gives the number of distinct interior roots by Sturm's theorem. At positive infinity use leading coefficients. Check finite endpoints separately.

For the sharp compactness bound, construct the numerator polynomials of $F(a,L)$ and $G(a,L)$ of Appendix~\ref{sec:global-bound} by substituting $L=\zeta^2$, $a=2\zeta^2/u-3$ and canceling common factors. Take their primitive parts with signs chosen to agree with the rational functions on the regular domain. At $u=0.666450446$, count numerator and denominator roots for $1<\zeta<\infty$ and use $\zeta=1$ and $\zeta=1.1218941608$ for the sign tests. For $u\in[0.666450445,0.666450446]$, expand each numerator at $\zeta=1+y$ and transform each coefficient polynomial in $u$ to Bernstein form after mapping this $u$ interval linearly to $[0,1]$. Count the sign variations and test the two endpoint values $\zeta=1.12189415$ and $1.12189417$ throughout the same interval. The degree-19 factor in Appendix~\ref{app:critical-poly} is obtained from the determinant of the Sylvester matrix of the two primitive numerator polynomials in $\zeta$, factoring over the rationals. The Sturm procedure above isolates its relevant root; the other factors have no zero in this interval.

For the interior test at this crossing use $L_1=\zeta$, $L_2=\zeta^2$, $W_j=L_j-1$, and the exact box
\begin{align}
 1.12189415\le \zeta&\le1.12189417,\\
 0.666450445\le u&\le0.666450446.
\end{align}
For each sector take the margins $Z_j$, $\mathcal R-Z_j$ and $-\partial_x Z_j$ in that order, with $Z_j$ as in Appendix~\ref{sec:global-bound}. Denote the resulting list by $f_1,\ldots,f_6$ in order of addition. Use these six functions, replacing the fifth and sixth by $[f_j(x)-f_j(1)]/(1-x)$ after cancellation. For each numerator and denominator, convert the $x$ powers to Bernstein coefficients and bound each coefficient over the $(\zeta,u)$ box by centered expansion as above. Both numerator and denominator are strictly of the same sign on each radial interval; midpoint subdivision to depth at most 15 suffices. This yields the full-radius certificate without approximating the algebraic extremizer by a decimal.
\section{Derivations of the equilibrium bounds and composition rules}\label{ap:main-derivations}
\subsection{Order of the radial slopes}
Equivalently, the matrix commutator $[\mathsf M_2,\mathsf M_1]=\mathsf M_2\mathsf M_1-\mathsf M_1\mathsf M_2$ has only one possibly nonzero entry, namely its lower-left entry $\eta_1\eta_2(w_2-w_1)$. This gives a closed algebraic criterion for the order dependence within our class of closures, rather than a general commutation theorem for EGD.

For an adjacent pair $i,j$ preceded by a density multiplier $L_b$, the difference between the final coefficients in the orders $ij$ and $ji$ is $L_b\eta_i\eta_j(w_j-w_i)$. Later additions contribute equally in both orders because the multiplier after the pair is the same. Swapping a pair with $w_i>w_j$ therefore increases $W_N$. Repeating this operation orders the slopes from smallest to largest. For a decreasing seed density this ordering maximizes the radial pressure and minimizes the normalized interior potential $\nu_N$. Reversing it gives the opposite extrema. Individual tangential stresses need not follow either ordering.

\subsection{Continuous composition}
A continuous parametrization of the composition is also possible. For infinitesimal additions $\eta=\sigma(s)\dd s$, with $\sigma\ge0$ and $0\le w(s)\le1$, the product law gives
\begin{align}
 \frac{\dd L}{\dd s}&=\sigma(s)L, &
 \frac{\dd W}{\dd s}&=w(s)\sigma(s)L.
\end{align}
For integrable $\sigma$ and measurable $w$, the solution with $L(0)=1$, $W(0)=0$ is $L(s)=\exp[\int_0^s\sigma(t)\dd t]$ and $W(s)=\int_0^s w(t)\sigma(t)L(t)\dd t$. In particular, a constant slope gives $W=w(L-1)$. The parameter $s$ labels the deformation, not physical time. These equations describe the effective composition only; the admissibility of its infinitesimal constituents is a separate question.

\subsection{Effective compactness}
By the effective equivalence established in Sec.~\ref{sec:order}, any such sequence can be replaced by one addition with $\eta_{\rm eff}=L_N-1$ and $w_{\rm eff}=W_N/(L_N-1)\in[0,1]$. Conversely, consider a single addition with density ratio $\eta>0$ and slope $w\in[0,1]$. Choose $N$ additions with
\begin{equation}
 \eta_j=(1+\eta)^{1/N}-1,\qquad w_j=w.
\end{equation}
After the last addition we recover $L_N=1+\eta$ and $W_N=\eta w$. Consequently both the metric and the tangential pressure coincide with those obtained in a single step. At each radius the intermediate mass functions are bounded above by the final one. Regularity is preserved and no horizon develops. Moreover, the radial pressure vanishes at $R$ at every step, so each interior can be matched to Schwarzschild. Thus
\begin{equation}
 \mathcal U_N^{\rm eff}=\mathcal U_1^{\rm eff},\qquad
 u_N^{\rm eff}=u_1^{\rm eff}.
\end{equation}

\subsection{Combining adjacent sources}
\textit{Claim.} Every value in $\mathcal U_{N+1}$ belongs to $\mathcal U_N$.

\textit{Proof.} Pick two named additions $A,B$ and place them next to one another in that order. If the density immediately before the pair is $\rho_b$, the added densities are $\eta_A\rho_b$ and $(1+\eta_A)\eta_B\rho_b$. Their sum is $\eta_{AB}\rho_b$, with
\begin{equation}
 \eta_{AB}=\eta_A+(1+\eta_A)\eta_B .
\end{equation}
The radial pressures add with the same coefficients. The combined slope is therefore
\begin{equation}
 w_{AB}=\frac{\eta_Aw_A+(1+\eta_A)\eta_Bw_B}{\eta_{AB}}.
\end{equation}
The weighted slope lies in $[0,1]$. The merged step preserves the mass and radial pressure after the pair. On adding the two successive differences of the total tangential pressure, the pressure of the intermediate configuration cancels out. We thus obtain $p_{t,AB}=p_{t,A}+p_{t,B}$. The same addition law holds for each of $p_t$, $\rho-p_t$ and $-p_t'/r$, so that both the weak and the strict inequalities are preserved.

In any permutation of the shorter list, expand the merged source into $A$ followed by $B$. This longer order passes by hypothesis. All other sectors retain their stresses because the states before and after the pair agree. Hence
\begin{equation}
 \mathcal U_{N+1}\subseteq\mathcal U_N,\qquad
 u_{N+1}\le u_N .
\end{equation}
The second inequality assumes nonempty sets and follows by taking suprema. Merging adjacent steps in a prescribed sequence also gives $\mathcal U_{N+1}^{\rm ord}\subseteq\mathcal U_N^{\rm ord}$. These inclusions permit equality. To establish a strict gap we need information about the stresses at the optimum.

\subsection{Surface tests for unequal additions}
In this subsection and the next two, $S,D$ denote the dimensional surface functions of Sec.~\ref{sec:main-bound}, rather than $\mathsf S,\mathsf D$ in Appendix~\ref{sec:global-bound}.
\textit{Sources with different density ratios and slopes.}
For the first test this follows from Eq.~\eqref{eq:general-necessary}. For the second, let $l'$ be the actual prefix factor when the smallest factor is last. Write $W_b$ for its radial coefficient, and put $\mathcal C(v)=-\partial_W p_t'(R;v,W)$, where the prime on $p_t$ denotes the radial derivative. In the notation of Appendix~\ref{sec:global-bound}, $\mathsf C(v)=k^2R^3\mathcal C(v)/2$. The surface derivative is affine in $W$. Subtracting its values at the two stages gives $p_{tN}^\prime(R)$ as
\begin{align*}
 D(L)-D(l')&+[\mathcal C(L)-\mathcal C(l')](l'-1-W_b)\\
 &+\mathcal C(L)(L-l')(1-w).
\end{align*}
For Tolman IV, $\mathcal C>0$, $\mathcal C'>0$ and $D''>0$ throughout the regular domain. The first two signs make the correction terms nonnegative since $W_b\le l'-1$ and $w\le1$. The third makes the secant slope of $D$ increase with its lower endpoint. Indeed, its derivative with respect to that endpoint is
\begin{equation*}
 \int_0^1(1-s)D''(l'+s(L-l'))\,\dd s>0.
\end{equation*}
Using $l'\ge l$ gives the necessary test $G_N\le0$. Thus both tests apply to unequal factors and slopes. If $F_N=0$, only equal factors and unit slopes are compatible with admissibility in every order. Whether this choice satisfies the inequalities away from the surface still has to be established.

\subsection{Stationarity at the surface bound}
To see why the derivative must vanish, suppose $G_N<0$ at an interior optimum with $\zeta>1$ and $A>0$. If $\partial_\zeta F_N\ne0$, a small change of $\zeta$ at fixed $u$ would make $F_N<0$ while keeping $G_N<0$. Continuity would then allow a further increase of $u$, contradicting maximality for the relaxed problem. The derivative includes the change of seed, since $(\partial A^2/\partial \zeta)_u=2NR^2\zeta^{N-1}/u$. In contrast, $G_N$ tests the radial variation within a single star.

\subsection{Global exclusion and interior attainment}
\paragraph{Excluding larger masses.}
For $2\le N\le20$, let $U_N$ be the candidate compactness. At $u=U_N$, Appendices~\ref{sec:global-bound} and~\ref{ap:finite} isolate a single feasible $\zeta_N$. At a crossing, smaller factors violate the DEC and larger ones violate monotonicity. At a tangency, the DEC polynomial has a double root and is positive elsewhere in the allowed interval. In neither case can both surface tests be strict.

Suppose a configuration with $u>U_N$ passes both tests. Keep its own seed fixed and reduce $L$ to $\bar L=U_N(A^2+3R^2)/(2R^2)$. For $\bar L>1$ both endpoints of each secant decrease. Strict convexity of $S$ and $D$ then makes both tests strict at $U_N$, a contradiction.

If $\bar L\le1$, the comparison would leave the range of positive additions. The isolation intervals in Appendices~\ref{sec:global-bound} and~\ref{ap:finite} give $U_N>63/100$ for $2\le N\le20$. Hence $A^2\le R^2(2/U_N-3)<11R^2/63$. Since the following polynomial increases with $A^2$, evaluation at this upper bound gives
\begin{equation*}
 2A^6+11A^4R^2+9A^2R^4-2R^6
 <-\frac{20648}{250047}R^6.
\end{equation*}
From Appendix~\ref{sec:global-bound} we have $S'(1)>\rho_s$. By convexity, the secant corresponding to any positive first increment exceeds this derivative. A slope smaller than unity increases the surface pressure further. The first addition already violates the DEC.

\paragraph{The remaining lengths.} For $N\ge21$ we use the same surface test for all lengths.
Put $\epsilon=1/N$. Substituting the Tolman IV expression for $\gamma$ into Eq.~\eqref{eq:general-necessary} gives $Q\le0$, where
\begin{align}
 Q&=\frac{(A^2+R^2)(A^2+2R^2)}{5A^4+25A^2R^2+14R^4}
 -(1-u)(1-uL^{-\epsilon}),\nonumber\\
 L&=u(A^2+3R^2)/(2R^2).
\end{align}
At fixed $u$ a seed passes this relaxed DEC test exactly when its $Q$ is nonpositive. Thus the last possible compactness occurs when the minimum over $A$ reaches zero.

Appendix~\ref{ap:uniform} first restricts the seed range, then proves that the minimum is unique, lies in $0.579R^2<A^2<0.76R^2$ and increases through zero as $u$ increases. At the root $Q=Q_A=0$ and $Q_{AA}>0$. The radial tests below give $G_N<0$ at this root. Together with the finite checks for $N=18,19,20$, this establishes strict surface monotonicity for every $N\ge18$.

\paragraph{Attainment at every radius.}
For the equal factors and unit slopes selected by the surface tests, the last sector must satisfy
\begin{equation*}
 p_t^{(N)}(r)-p_t^{(N-1)}(r)\le \zeta^{N-1}(\zeta-1)\rho(r)
\end{equation*}
throughout the star. Evaluate Eq.~\eqref{eq:ptmass} at each stage with $m_j=\zeta^j m_0$ and $p_r^{(j)}=p+(\zeta^j-1)(\rho-\rho_s)$.

Consider any of the three quantities $p_{tj}$, $\rho_j-p_{tj}$ and $-p_{tj}'/r$, denoted here by $f(r)$. Whenever $f(R)=0$, we test the sign of
\begin{equation*}
 \frac{f(r)-f(R)}{R^2-r^2},
 \qquad \lim_{r\to R}\frac{f(r)-f(R)}{R^2-r^2}
 =-\frac{f'(R)}{2R}.
\end{equation*}
Positivity of the quotient gives $f(r)>f(R)$ for $r<R$. For $2\le N\le20$ we apply this procedure to the last density minus tangential pressure and to the last pressure gradient, checking the surface values separately. The remaining inequalities are verified directly over the whole star in Appendices~\ref{sec:global-bound} and \ref{ap:finite}.

For $N\ge21$, Appendix~\ref{ap:uniform} bounds the change of the tangential pressure with the density multiplier. Integrating that change between $\zeta^{j-1}$ and $\zeta^j$ gives $p_{tj}$. The resulting pressures are positive and decrease outwards. The last source has the largest tangential pressure per unit added density factor at every positive radius. Its DEC margin vanishes at the surface and is positive everywhere inside, which establishes the DEC for the preceding sources as well.

Reducing the common factor slightly at fixed seed makes the surface tests strict. The interior signs persist by continuity of the polynomial bounds (Appendices~\ref{ap:finite} and~\ref{ap:uniform}). Thus the strict supremum equals the weak maximum.

\paragraph{Strict decrease of the maximum compactness.} Equality at the bound forces all factors to coincide and all slopes to equal one. Suppose the maxima for $N+1$ and $N$ coincided. Combining two additions of the longer maximizer would give an $N$-step maximizer with factors $\zeta^2,\zeta,\ldots,\zeta$. For $N\ge2$ and $\zeta>1$ these factors are unequal, contradicting the equality condition. Thus $u_{N+1}<u_N$ for Tolman IV.

\subsection{Uniform limiting argument}
The limit must hold uniformly as the seed varies. For $u\ge63/100$, Appendix~\ref{ap:uniform} gives $A^2<10R^2$, hence $1<L<13/2$. Applying $1-e^{-t}\le t$ for $t\ge0$ to Eq.~\eqref{eq:general-necessary} yields
\begin{align*}
 \mathcal H_{\rm s}(A)&\le(1-u)^2+u(1-u)(1-L^{-1/N})\\
 &\le(1-u)^2+\frac{\ln(13/2)}{4N}.
\end{align*}
Thus the limiting supremum cannot exceed $1-\sqrt{\min \mathcal H_{\rm s}}$. Conversely, at the minimizing seed and this compactness the last DEC margin is positive for every finite $N\ge21$ since $L^{-1/N}<1$. Appendix~\ref{ap:uniform} establishes the remaining radial signs there. Differentiation gives
\begin{equation*}
 \mathcal H_{\rm s}'(A)=\frac{4AR^2(5A^4+4A^2R^2-4R^4)}{(5A^4+25A^2R^2+14R^4)^2}.
\end{equation*}
The only positive stationary point is $A_\infty^2=2(\sqrt6-1)R^2/5$. The derivative changes from negative to positive there. Substitution yields

\subsection{Endpoint ranges for the anisotropic seed}
To apply the criterion, take $a_1=1.11$, $a_2=1.17$ and $b=1.235$. At $N=2$ the product $(1-u_0\zeta^2)(1-u_0\zeta)$ exceeds $1/8$ at $\zeta=1.11$ even for $u_0=0.5502$, and is below $1/8$ at $\zeta=\sqrt{1.235}$ even for $u_0=0.55$. These comparisons follow by squaring positive quantities. Also $1.17(0.5502)<1-1/\sqrt8$ and $1.235(0.5502)<1$. Thus the three endpoints satisfy the restrictions in Sec.~\ref{sec:strict-seeds} throughout the family.

\subsection{Uniform gap for the anisotropic family}
We can also obtain a uniform estimate for the gap. Substitution of $u_0=0.55$ and $u=0.679$ in the left-hand side of Eq.~\eqref{eq:second-root} at $N=2$ gives a value below $1/8$. Hence $\widehat U_2<0.679$ throughout the family. The surface equality yields the estimate derived in Appendix~\ref{ap:seeds},
\begin{equation*}
 N(N+1)(\widehat U_N-\widehat U_{N+1})
 \ge \frac{(1-\widehat U_2)u_0}{2}\ln\frac{\widehat U_\infty}{u_0}.
\end{equation*}
Using $1-1/\sqrt8>0.646$ and $\ln z\ge 2(z-1)/(z+1)$ for $z\ge1$, the right-hand side exceeds
\begin{equation}
 (1-0.679)\,0.55\,\frac{0.646-0.5502}{0.646+0.5502}>0.014.
\end{equation}
Thus $\widehat U_N-\widehat U_{N+1}>0.014/[N(N+1)]$ for every member and for the family supremum.

\subsection{Surface bounds for the limiting seed family}
Here $\mathcal H_{\rm b}(0)=1/8=(1-U)^2$. Differentiating with $b=1-25\delta$ gives
\begin{equation}
 \mathcal H_{\rm b}'(\delta)=\frac{100}{(5+4\gamma)^2}
 \left[\frac{2}{(1+b)^2}-\frac{3}{(3+b)^2}\right].
\end{equation}
Bounding each rational term and $\gamma$ at the endpoints of $0.999\le b\le1$ yields $0.48<\mathcal H_{\rm b}'(\delta)<0.50$. Since $1-U<0.48$ and $2(1-U)>0.50$, integration yields
\begin{equation}
 (1-U)(1-u_0)<\mathcal H_{\rm b}(\delta)<(1-u_0)^2.
 \label{eq:boundary-squeeze}
\end{equation}

\section{Additional material and surface tests}\label{ap:additional-details}
\subsection{Certification of the order-dependent examples}
For the models in Table~\ref{tab:order_examples}, the three quantities $p_{tj}$, $\rho_j-p_{tj}$ and $-p_{tj}'/r$ are rational functions of $r^2$ after cancellation. Positivity at the center and the absence of zeros of their numerators and denominators over $0\le r^2\le R^2$ suffice to establish the strict conditions. Sturm counts confirm that all direct orderings in the table pass.

For Model I in the reverse order, the first source has slope $9/10$ and $k^2R^2p_{t1}(R)=-20193/8843740$. Its tangential pressure changes sign once, at $r/R\simeq0.86791534$. The second source has $p_{t2}'/r>0$ throughout the interior, as follows from the positive central limit and the absence of zeros. This example is acceptable in the prescribed direct order only.

\subsection{Necessary surface condition for arbitrary orders}
The DEC requires the left side of Eq.~\eqref{eq:general-surface} to be at most one. Rearranging gives
\begin{equation}
 (1-u)(1-u_0l)\ge\frac{1}{5+4w\gamma}
 \ge\frac{1}{5+4\gamma}.
\end{equation}
After the slope has been eliminated, the most restrictive ordering is the one with the largest $l$. Put the smallest factor last. This factor cannot exceed the geometric mean $L^{1/N}$, so
\begin{equation}
 l=\frac{L}{\min_i(1+\eta_i)}\ge L^{1-1/N}.
\end{equation}
Replacing $l$ by its lower bound increases the left side of the preceding inequality. Since $L=u/u_0$, every admissible configuration must satisfy
\begin{equation*}
 (1-u)\left[1-u\left(\frac{u_0}{u}\right)^{1/N}\right]
 \ge\frac{1}{5+4\gamma}.
\end{equation*}

\textit{Equality.} If one factor were smaller than the geometric mean, the replacement of $l$ would be strict. All factors must therefore coincide at equality. Now any source can occupy the last position with the same $l$. For $\gamma>0$, the first inequality then requires $w_i=1$ for every source.

\textit{Scope.} Equation~\eqref{eq:general-necessary} tests one component of one source at one radius. Its equality root is a candidate maximum. We must still check that every angular pressure decreases and satisfies the DEC at every interior radius. For $\rho_s=0$ the division in Eq.~\eqref{eq:general-surface} is unavailable.

\subsection{Uniform sufficient conditions for a fixed seed}
Let $\rho(r)$, $p_r(r)$ and $m_0(r)$ correspond to a physically acceptable seed, with $\rho>0$, $\rho'\le0$, $p_r\ge0$, $p_r(R)=0$ and $\gamma>0$. We assume that both matter profiles are twice continuously differentiable as functions of $r^2$ up to the center. For unit slopes and a density multiplier $v$, we have
\begin{align}
 m_v(r)&=vm_0(r),\qquad \rho_v(r)=v\rho(r),\\
 p_{r,v}(r)&=p_r(r)+(v-1)[\rho(r)-\rho_s].
\end{align}
Let $p_{t,v}$ be the corresponding total tangential pressure obtained from Eq.~\eqref{eq:ptmass}. For a step from $l$ to $L$ the added source has density $(L-l)\rho$ and tangential pressure $p_{t,L}-p_{t,l}$. Hence the DEC amounts to comparing the seed density with
\begin{equation}
 \overline p_t(r;l,L)=\frac{p_{t,L}(r)-p_{t,l}(r)}{L-l}.
\end{equation}
For $l=L$ we use the derivative with respect to $v$ at $v=L$. The quotient is symmetric in its two endpoints.

Assume $0<u_0<\widehat U_\infty$. Take $b>\widehat U_2/u_0$ such that $2b m_0(r)<r$ for $0<r\le R$. A sufficient condition for positivity and radial decrease of every added pressure is
\begin{equation}
 \partial_v p_{t,v}>0,\qquad
 \frac{1}{r}\frac{\partial}{\partial r}
 \left(\partial_v p_{t,v}\right)<0
 \quad(1\le v\le b).
\end{equation}
Indeed, integration in $v$ gives both inequalities for the difference between consecutive pressures. At the center the second test is understood in the limiting sense of Sec.~\ref{sec:order}.

For the DEC, choose $1<a_1<\sqrt{\widehat U_2/u_0}$ and $1<a_2<\widehat U_\infty/u_0$. Require, for $a_1\le l\le b$ and $a_2\le L\le b$,
\begin{equation}
 \frac{\rho(r)-\rho_s-\overline p_t(r;l,L)
       +\overline p_t(R;l,L)}{R^2-r^2}>0,
\end{equation}
including the continuous limit at $R$. This means that the difference $\rho-\overline p_t$ is smallest at the surface.

For the equal factors at $\widehat U_N$, the last step has $L=\widehat U_N/u_0$ and $l=L^{1-1/N}$. These endpoints lie in the above ranges for every $N\ge2$. For this step $\overline p_t(R;l,L)=\rho_s$, so the inequality guarantees the DEC at every interior point. The preceding steps have smaller normalized tangential pressures for $r>0$ by convexity of $p_{t,v}$ in $v$. At the center they all give $\rho(0)-\rho_s$.

It follows that $u_N=\widehat U_N$ for this seed. Equality requires equal factors and unit slopes. Slightly decreasing the common factor makes the surface DEC strict and gives strictly admissible configurations arbitrarily close to $\widehat U_N$. The proof of convexity, the ranges of the endpoints and the quantitative lower bound on $\widehat U_N-\widehat U_{N+1}$ are given in Appendix~\ref{ap:seeds}. For a compact family satisfying these hypotheses the gap has a positive lower bound at each fixed $N$.

\subsection{Radial tests for the anisotropic example}
For each ordering we use $m_j=\zeta^jm_0$ and $p_r^{(j)}=(3/8+W_j)(\rho-\rho_s)$ in Eq.~\eqref{eq:ptmass}. For both sources, $p_{tj}$, $\rho_j-p_{tj}$ and $-p_{tj}'/r$ have positive central limits. After cancellation, Sturm counts give no zeros of the numerators or denominators on $0\le r^2\le R^2$. 

\subsection{Attainment for the limiting seed family}
At $u=U$ the left-hand side of Eq.~\eqref{eq:general-necessary} is at most $(1-U)(1-u_0)$. At $u=u_0$ it is $(1-u_0)^2$. Thus every equality root $\widehat U_N(\delta)$ lies strictly between $u_0$ and $U$.

The radial checks for this family hold throughout $1\le v\le1.001$, which suffices because $U/(U-1/25000)<1.001$. The equality root is therefore attainable at each fixed $\delta>0$. The distinction between a maximum and a supremum now matters.

\section{Parameters and reproduction of the figures}\label{ap:figure-inputs}
The local distribution of interaction is most directly represented by the outward orthonormal radial force on each sector. Define its dimensionless value and a nonnegative magnitude diagnostic,
\begin{align}
\widehat F_i(r)&=-k^2R^3e^{-\lambda(r)/2}\,Q_r^{(i)}(r),\label{eq:mapforce}\\
\mathcal I(r)&=\frac12\sum_{i=0}^2|\widehat F_i(r)|.\label{eq:mapstrength}
\end{align}
Since $\sum_i\widehat F_i=0$, the factor $1/2$ counts the outward force once. The magnitude $\mathcal I$ measures the net radial interaction without assigning microscopic pairwise forces.
For Fig.~\ref{fig:frontiersurface}, use the union of $\{0.01+0.98j/16:0\le j\le16\}$ with
\begin{gather*}
 \{0.05,0.10,1/9,0.12189415962036,0.125,\\
 0.20,0.25,1/3,0.50,0.75,0.90,0.95\}.
\end{gather*}
For each unordered pair set $a=2(1+\eta_1)(1+\eta_2)/u-3$. The largest slope consistent with first-step surface positivity and $w_i\le1$ is
\begin{equation*}
 \bar w_i=\min\left\{1,\frac{(a+2)(av+a+v+3)}{(5a+2)(a+3-2v)}\right\},
 \quad v=1+\eta_i .
\end{equation*}
Convexity of $\mathsf S$ makes the second-step surface pressure per unit added density factor at least as large as in the first step for the same operator. The DEC and negative derivative margins increase with the corresponding slopes by $\mathcal R'(1)<0$, $C>0$ and $C'>0$. Hence test both orders at $(\bar w_1,\bar w_2)$. Scan 601 evenly spaced values from $10^{-4}$ to $0.6664504451828952+10^{-10}$ and refine the last feasible crossing by 22 bisections. Retain the feasible endpoint.

For Fig.~\ref{fig:transitionprofiles}, define $g_x(x)=k^2R^2g(R\sqrt{x})$, where $g(r)$ is the physical margin defined in the main text. Start the three-equation solve at $(u,\eta,x)=(0.64187,0.03445,0.763)$. For $\eta=0.030,\eta_c,0.040$ solve $g_x(1)=0$ near $u=0.64$ and evaluate $k^2R^2g(r)/[\eta(1+\eta)]$ at 1500 equally spaced radii in $0.55\le r/R\le1$.

For Fig.~\ref{fig:frontiermap} use the 406 unordered pairs from the surface scan. For Fig.~\ref{fig:transitionmap} take $\eta_i=0.01+0.002j$, $0\le j\le25$, and use steps of $0.0005$ on the diagonal in panel (c). At each trial $u$ recompute both slope caps. For each addition divide the increments of $\mathcal T$ by the corresponding increment in $v$ to obtain $Z$. Test $Z$, $\mathcal R-Z$ and $-\partial_xZ$ in both orders with tolerance $10^{-10}$, at $x=1$ for the surface scan and at $x=j/512$, $0\le j\le512$, for the interior. Compare the smaller of the two last-sector DEC margins with the smaller of the two last-sector gradient margins for the surface label. Starting at the retained surface endpoint, we reduce $u$ in steps of $0.001$ until the inequalities hold at every sampled radius. Whenever a reduction is necessary, we perform 18 bisections between the last rejected value and the first accepted one and keep the endpoint satisfying the tests. The radius in panel (b) minimizes $\mathcal R-Z$ for the last sector over both orders and all radial samples. This procedure gives a candidate at the specified slopes without assuming global optimality.

For the optical curves B, D and E, the respective tuples $(u,\eta_1,\eta_2,w_1,w_2)$ are $(0.85,0.15,0.15,1,1)$, $(0.75,2,2,1,1)$ and $(0.69,0.01,0.30,0.98,0.99)$. These examples relax the simultaneous sectorwise tests. For the redshift curve N the tuple is $(0.535590,0.197968,0.165481,0.732574,1)$. In each case $a=2(1+\eta_1)(1+\eta_2)/u-3$. We obtain the quantities shown in the figures from the composition and conservation equations.

\normalsize
\section*{Declarations}

\subsection*{Funding}
The authors received no specific funding for this work.

\subsection*{Competing interests}
The authors declare no competing interests.

\subsection*{Data availability}
No observational or experimental data were used in this work. The analytical definitions, numerical inputs and certificate procedures are provided in the article and its appendices. The sharpness results rely on the algebraic and interval certificates described therein. The sampled maps illustrate the role of the interior conditions.

\subsection*{Authors' contributions}
J. Andrade conceived the original idea, developed the theoretical framework, and prepared the initial draft of the manuscript. D. Santana and S. S. Chicaiza-Medina contributed to the analytical development, physical analysis, and discussion of the results. All authors participated in the revision of the manuscript and approved its final version.

\subsection*{Ethics approval}
Not applicable.

\subsection*{Consent to participate}
Not applicable.

\subsection*{Consent for publication}
Not applicable.

\subsection*{Declaration of generative AI use}
During the preparation of this manuscript, the authors used ChatGPT (OpenAI) to assist with language editing, \LaTeX{} preparation, symbolic checks, numerical implementation, computational verification, and figure preparation. The theoretical development, mathematical derivations, physical analysis, interpretation of the results, and scientific conclusions are the responsibility of the authors. All AI-assisted content was reviewed by the authors, who take full responsibility for the scientific accuracy, originality, and final content of the manuscript.

\end{document}